\documentclass[twocolumn,twocolappendix,resetfootnote, ]{aastex701}

\usepackage{comment}

\usepackage{amsmath}
\usepackage{bookmark}
\usepackage{float}
\usepackage{booktabs}
\usepackage{lipsum}
\usepackage{enumitem}
\usepackage{multirow}

\begin{document}

\title{The DREAMS Mass-Varied Suite:\\ Reconstructing Full-Box Scaling Relations Using only Zoom-in Simulations}

\correspondingauthor{Alex M. Garcia}

\author[0000-0002-8111-9884]{Alex M. Garcia}
\email[show]{alex.garcia@cfa.harvard.edu}
\affiliation{Harvard-Smithsonian Center for Astrophysics, 60 Garden Street, Cambridge, MA 02138, USA}
% \affiliation{Department of Astronomy, University of Virginia, 530 McCormick Road, Charlottesville, VA 22904}
% \affiliation{Virginia Institute for Theoretical Astronomy, University of Virginia, Charlottesville, VA 22904, USA}
\affiliation{The NSF-Simons AI Institute for Cosmic Origins, USA}

\author[0000-0002-5653-0786]{Paul Torrey}
\email{ygn5rz@virginia.edu}
\affiliation{Department of Astronomy, University of Virginia, 530 McCormick Road, Charlottesville, VA 22904}
\affiliation{Virginia Institute for Theoretical Astronomy, University of Virginia, Charlottesville, VA 22904, USA}
\affiliation{The NSF-Simons AI Institute for Cosmic Origins, USA}

\author[0000-0002-2628-0237]{Jonah C. Rose}
\email{jr8952@princeton.edu}
\affiliation{Department of Physics, Princeton University, Princeton, NJ 08544, USA}
\affiliation{Center for Computational Astrophysics, Flatiron Institute, 162 5th Avenue, New York, NY 10010, USA}

\author[0000-0002-8495-8659]{Mariangela Lisanti}
\email{mlisanti@princeton.edu}
\affiliation{Department of Physics, Princeton University, Princeton, NJ 08544, USA}

% \collaboration{all}{The DREAMS Collaboration}
% \noaffiliation

%%%%%%%%%%%%%%%%%%%%%%%%%%%%%%%%%
% From here 1/seniority with ties
% sorted alphabetically by last 
% name
%%%%%%%%%%%%%%%%%%%%%%%%%%%%%%%%%

%%% Students
\author[0009-0000-7531-6999]{Ethan Fahimi} % PhD Student
\email{fahimi@virginia.edu}
\affiliation{Department of Astronomy, University of Virginia, 530 McCormick Road, Charlottesville, VA 22904}
\affiliation{Virginia Institute for Theoretical Astronomy, University of Virginia, Charlottesville, VA 22904, USA}
\affiliation{The NSF-Simons AI Institute for Cosmic Origins, USA}

\author[0000-0002-0275-3001]{Jonathan Kho} % PhD Student
\email{yja6qa@virginia.edu}
\affiliation{Department of Astronomy, University of Virginia, 530 McCormick Road, Charlottesville, VA 22904}
\affiliation{Virginia Institute for Theoretical Astronomy, University of Virginia, Charlottesville, VA 22904, USA}
\affiliation{The NSF-Simons AI Institute for Cosmic Origins, USA}

\author[0000-0003-4004-2451]{Kassidy E. Kollmann}
\email{kk5254@princeton.edu}
\affiliation{Department of Physics, Princeton University, Princeton, NJ 08544, USA}

\author[0009-0000-8180-9044]{Ethan Lilie} % PhD student
\email{elilie@princeton.edu}
\affiliation{Department of Physics, Princeton University, Princeton, NJ 08544, USA}

\author[0000-0002-4858-0396]{Lucas S. Mandacar{\'u} Guerra}
\email{lm4604@princeton.edu}
\affiliation{Department of Physics, Princeton University, Princeton, NJ 08544, USA}

\author[0009-0005-8832-6033]{Davis Robinson} % Undergrad
\email{nwf3nn@virginia.edu}
\affiliation{Department of Astronomy, University of Virginia, 530 McCormick Road, Charlottesville, VA 22904}

\author[0009-0008-7017-5742]{Dhruv T. Zimmerman} % PhD student
\email{d.zimmerman@ufl.edu}
\affiliation{Department of Astronomy, University of Florida, 211 Bryant Space Sciences Center, Gainesville, FL 32611 USA}

%%% Postdocs
\author[0009-0002-1233-2013]{Niusha Ahvazi} % Post-doc
\email{nahvazi@virginia.edu}
\affiliation{Department of Astronomy, University of Virginia, 530 McCormick Road, Charlottesville, VA 22904}
\affiliation{Virginia Institute for Theoretical Astronomy, University of Virginia, Charlottesville, VA 22904, USA}
\affiliation{The NSF-Simons AI Institute for Cosmic Origins, USA}

\author[0000-0002-8354-7356]{Arpit Arora} % Post-doc
\email{arora125@uw.edu}
\affiliation{Department of Astronomy and DiRAC Institute, University of Washington, Seattle, WA 98195, USA}

\author[0000-0002-7080-2864]{Aklant Bhowmick} % Post-doc
\email{whm4dg@virginia.edu}
\affiliation{Department of Astronomy, University of Virginia, 530 McCormick Road, Charlottesville, VA 22904}
\affiliation{Virginia Institute for Theoretical Astronomy, University of Virginia, Charlottesville, VA 22904, USA}
\affiliation{The NSF-Simons AI Institute for Cosmic Origins, USA}

\author[0000-0001-7831-4892]{Akaxia Cruz} % Post-doc
\email{akaxia@princeton.edu}
\affiliation{Department of Physics, Princeton University, Princeton, NJ 08544, USA}
\affiliation{Department of Astrophysical Sciences, Princeton University, Princeton, NJ 08544, USA}
\affiliation{Center for Computational Astrophysics, Flatiron Institute, 162 5th Avenue, New York, NY 10010, USA}

\author[0000-0002-2951-4182]{Hyunsu Kong} % Post-doc
\email{kongh@rpi.edu}
\affiliation{Department of Physics, Applied Physics, and Astronomy, Rensselaer Polytechnic Institute, Troy, NY 12180, USA}

\author[0000-0001-9592-4190]{Jiaxuan Li} % Post-doc
\email{jiaxuanl@stanford.edu}
\affiliation{Kavli Institute for Particle Astrophysics and Cosmology, Stanford University, Stanford, CA 94305, USA}

\author[0000-0001-7964-5933]{Christopher C. Lovell} % Post-doc
\email{chris.lovell.astro@gmail.com}
\affiliation{Kavli Institute for Cosmology, University of Cambridge, Madingley Road, Cambridge CB3 0HA, UK}
\affiliation{Institute of Astronomy, University of Cambridge, Madingley Road, Cambridge CB3 0HA, UK}

\author[0000-0002-5024-0075]{Ryan Low} % Post-doc
\email{rtlow@ku.edu}
\affiliation{Department of Physics and Astronomy, University of Kansas, Lawrence, KS 66045, USA}

\author[0000-0002-6021-8760]{Andrew B. Pace} % Post-doc
\email{apace@virginia.edu}
\affiliation{Department of Astronomy, University of Virginia, 
530 McCormick Road, 
Charlottesville, VA 22904}

\author[0000-0002-6196-823X]{Xuejian Shen} % Post-doc
\email{jacob.shen@cfa.harvard.edu}
\affiliation{Harvard-Smithsonian Center for Astrophysics, 60 Garden Street, Cambridge, MA 02138, USA}

%%% Faculty
\author[0000-0002-7939-2988]{Francis-Yan Cyr-Racine} % Professor
\email{fycr@unm.edu}
\affiliation{Department of Physics and Astronomy, University of New Mexico, 210 Yale Blvd NE, Albuquerque, NM 87106, USA}

\author[0000-0003-0777-4618]{Arya Farahi} % Professor
\email{arya.farahi@austin.utexas.edu}
\affiliation{Departments of Statistics and Data Science, University of Texas at Austin, Austin, TX 78757, USA}
\affiliation{The NSF-Simons AI Institute for Cosmic Origins, USA}

\author[0000-0001-6950-1629]{Lars Hernquist}
\email{lhernquist@cfa.harvard.edu} % Professor
\affiliation{Harvard-Smithsonian Center for Astrophysics, 60 Garden Street, Cambridge, MA 02138, USA}

\author[0000-0002-3204-1742]{Nitya Kallivayalil}
\email{njk3r@virginia.edu}
\affil{Department of Astronomy, University of Virginia, 530 McCormick Road, Charlottesville, VA 22904}
\affil{The NSF-Simons AI Institute for Cosmic Origins, USA}

\author[0000-0001-8152-3943]{Lisa J. Kewley}
\email{lisa.kewley@cfa.harvard.edu}
\affiliation{Harvard-Smithsonian Center for Astrophysics, 60 Garden Street, Cambridge, MA 02138, USA}

\author[orcid=0000-0001-9543-9910]{Zachary Lubberts} % Professor
\email{zlubberts@virginia.edu}
\affiliation{Department of Statistics, University of Virginia, Charlottesville, VA}

\author[0000-0002-4816-0455]{Francisco Villaescusa-Navarro} % Professor-equivalent
\email{fvillaescusa@flatironinstitute.org}
\affiliation{Center for Computational Astrophysics, Flatiron Institute, 162 5th Avenue, New York, NY 10010, USA}

\author[0000-0001-8593-7692]{Mark Vogelsberger} % Professor
\email{mvogelsb@mit.edu}
\affil{Department of Physics and Kavli Institute for Astrophysics and Space Research, Massachusetts Institute of Technology, Cambridge, MA 02139, USA}
\affil{Fachbereich Physik, Philipps Universit\"at Marburg, D-35032 Marburg, Germany}

\begin{abstract}
Hydrodynamic simulations have become a crucial part of modern galaxy evolutionary theory.
Yet, the computational cost of high-resolution simulations limits our ability to systematically explore the (multi-dimensional) parameter space governing galaxy evolution.
In this work, we present the DREAMS Mass-Varied suite of $1,580$ high-resolution hydrodynamic and dark matter-only zoom-in simulations created with our new initial conditions generation pipeline: the Running Every Model~(REM) Cycle.
These zoom-in simulations span the halo mass range of $\sim10^9~{\rm M}_\odot$ to $10^{13}~{\rm M}_\odot$ in addition to having variations in their underlying cosmology~($\Omega_{\rm M}$ and $\sigma_8$) and astrophysics with the IllustrisTNG feedback physics model~(supernova and Active Galactic Nuclei, or AGN, feedback).
We employ a normalizing flow emulator to learn the dependence of the galaxy-halo relationship on the astrophysics and halo mass variations.
We apply this emulator and successfully reconstruct multiple scaling relations of the large-volume TNG50 simulation.
% We then validate the emulator's ability to reproduce the physics variations of the TNG model using the small, low-resolution TNG calibration boxes.
We then show what the TNG50 simulation would look like under continuously varied alternative astrophysical feedback scenarios.
In all, the DREAMS Mass-Varied suite, and emulation thereof, represents a novel methodology for exploring the full range of cosmological simulation parameter space without the need to run expensive hydrodynamic boxes, saving orders of magnitude in compute without sacrificing resolution.
\end{abstract}

~~\vspace{1em}

% \keywords{\uat{Galaxies}{573} --- \uat{Cosmology}{343}}

\section{Introduction}

Numerical simulations have emerged as a cornerstone of modern galaxy formation theory, enabling predictions of observed galaxy properties from dark matter evolution to complex baryonic physics~\citep[e.g.,][for reviews]{Vogelsberger_2020,Crain_2023,Feldmann_2026}. 
Yet, the scientific exploitation of these simulations overwhelmingly relies on a single realization of a galaxy formation model and assumed cosmology.
The extent to which {\it any} results from simulations depend on {\it any} variation of the models is therefore virtually impossible to address in a quantitative manner, raising fundamental questions about the trustworthiness of the findings.

The difficulty of systematically exploring model variation becomes apparent when considering the two standard, complementary approaches to cosmological simulations.
{Large-volume simulations}, such as Illustris~\citep{Vogelsberger2014a,Vogelsberger2014b,Genel_2014}, EAGLE~\citep{Schaye2015}, SIMBA~\citep{Dave2019}, IllustrisTNG~\citep{Springel2018,Pillepich2018b,Nelson2018,Marinacci2018,Naiman2018}, MillenniumTNG~\citep{Pakmor_2023}, and Lumina~\citep{Zier_2026}, produce diverse populations of galaxies as well as recreate many observed population-level scaling relations.
However, the large volumes being considered necessitate that these simulations be at lower resolution, making the internal dynamics of the galaxies less reliably resolved.
{Zoom-in simulations}, on the other hand, concentrate computational resources on individual halos, achieving the mass, spatial, and temporal resolution required to resolve internal galaxy structure, as exemplified by, e.g., FIRE~\citep{Hopkins2014,Hopkins2018}, NIHAO~\citep{Wang2015}, and AURIGA~\citep{Grand_2017}.
With gains in resolution come trade-offs.
Many flagship efforts in the zoom-in regime are on the order of a handful of simulations~\citep[e.g.,][]{Grand_2024,Wetzel_2025} owing to both the computational cost of an individual halo as well as the additional infrastructure required to set up zooms~\citep[see the discussion in][]{Onorbe_2014}.
A central challenge of modern cosmological simulation efforts is therefore finding a method to bridge the gap between the low-resolution, large statistical samples of boxes and the high-resolution, individual systems in zoom-ins, while enabling systematic exploration of variations in galaxy formation physics.

The uncertainty in galaxy formation models is encoded in the tunable parameters that govern their subgrid physics.
These tunable parameters are necessary due to the finite resolution of all simulations; there will inevitably be scales we cannot simulate and thus must be treated with subgrid models.
These subgrid models have a large number of tunable parameters that are calibrated to recover a small subset of scaling relations~\citep[see, e.g.,][]{Schaye2015,Pillepich2018a}.
While recent work has begun to incorporate more careful parameter calibration for new models~\citep[e.g., the FLAMINGO and COLIBRE simulations;][]{Kugel_2023,Chaikin_2026}, earlier suites generally relied on more empirical, hand-tuned calibrations.
This leaves the fundamental question: ``What key results from the last decade are actually dependent on our arbitrary modeling choices?''
Recent work has begun to address the uncertainty in modeling assumptions by building simulation ensembles with explicit parameter variations.
A prominent example is the CAMELS (Cosmology and Astrophysics with MachinE Learning Simulations; \citealt{Villaescusa-Navarro2021}) project, which demonstrates that combining large suites of simulations with machine-learning emulators enables systematic explorations of astrophysical and cosmological parameter space.
CAMELS has established an important proof of concept: rather than treating simulations as fixed predictions, one can learn mappings from model parameters to observables and propagate uncertainties forward.
Analogous to CAMELS in the zoom-in regime is the DREAMS (DaRk mattEr and Astrophysics with Machine learning and Simulations;~\citeauthor{Rose2025}~\citeyear{Rose2025}) Project~(see also recent work within the MillenniumTNG model by~\citeauthor{Maion_2026}~\citeyear{Maion_2026}).
Early DREAMS studies have extended the CAMELS frontier with high-resolution Milky Way-mass halos containing an ensemble of zoom-in simulations with systematic variations in dark matter models, feedback prescriptions, and cosmology~\citep{Rose2025,Rose_2025_CDM_centrals}.
DREAMS has enabled a direct quantification of the relative roles of halo-to-halo variance and baryonic physics in shaping satellite populations and internal galaxy properties of Milky Way-mass systems~\citep[][]{Rose_2026_CDM_satellites,Lilie_2026,Garcia_2026}.
These results are extremely challenging with a CAMELS approach because of the increased compute associated with increased resolution.
Having a method to translate the results from the zoom-in halos back into the wider cosmological context of the large volumes is a non-trivial, but necessary, step to gain a more complete picture of the galaxy evolution in its context.

This work extends the DREAMS approach beyond a single halo mass scale. We introduce a new \emph{mass-varied} DREAMS zoom-in suite that spans a broad and continuous range of halo masses, from dwarf-galaxy hosts to group-scale systems.
By distributing targeted zoom-in simulations uniformly across halo mass, we construct a training set that captures how galaxies of different masses respond to variations in input physics and cosmology.
This design enables us to learn mass-dependent trends and covariances that are inaccessible to traditional zoom-in campaigns focused on narrow mass ranges.
Using this framework, we demonstrate that a modest ensemble of high-resolution zoom-in simulations is sufficient to reproduce the galaxy scaling relations measured in the flagship TNG50 simulation within the same mass range.
At the same time, since our emulators explicitly encode dependence on astrophysical and cosmological parameters, they can predict how these scaling relations shift under alternative assumptions without rerunning a full-volume simulation. 
The result is a hybrid approach that combines the physical fidelity of zoom-ins with the statistical power of emulation, enabling population-level predictions and uncertainty quantification from deliberately targeted simulation campaigns~(with the added benefit of our suite being substantially cheaper than large volume equivalents).

The remainder of this paper is organized as follows. 
Section~\ref{sec:methods} describes the Mass-Varied DREAMS simulation suite and the emulator framework. 
Section~\ref{sec:results} presents emulator validation against IllustrisTNG50 and demonstrates the power of our emulation framework to do one-at-a-time physics variations with the stellar mass--halo mass and stellar mass-gas-phase metallicity relations. 
In Section~\ref{sec:discussion}, we investigate how our emulation scales with the number of simulations, and discuss the broader implications of this approach and avenues for future work. 
We summarize our conclusions in Section~\ref{sec:conclusions}.
Finally, in the Appendices, we discuss more details on the simulations~(Appendix~\ref{appendix:additional_sim_information}), show more scaling tests with the emulators~(Appendix~\ref{appendix:nf_full_section}), and present a few other key galaxy scaling relations and their sensitivity to input physics~(Appendix~\ref{appendix:other_scaling_relations}).

\section{Methods}
\label{sec:methods}

\begin{figure*}
    \centering
    \includegraphics[clip,trim={0cm 1.5cm 0cm 0cm}, width=\linewidth]{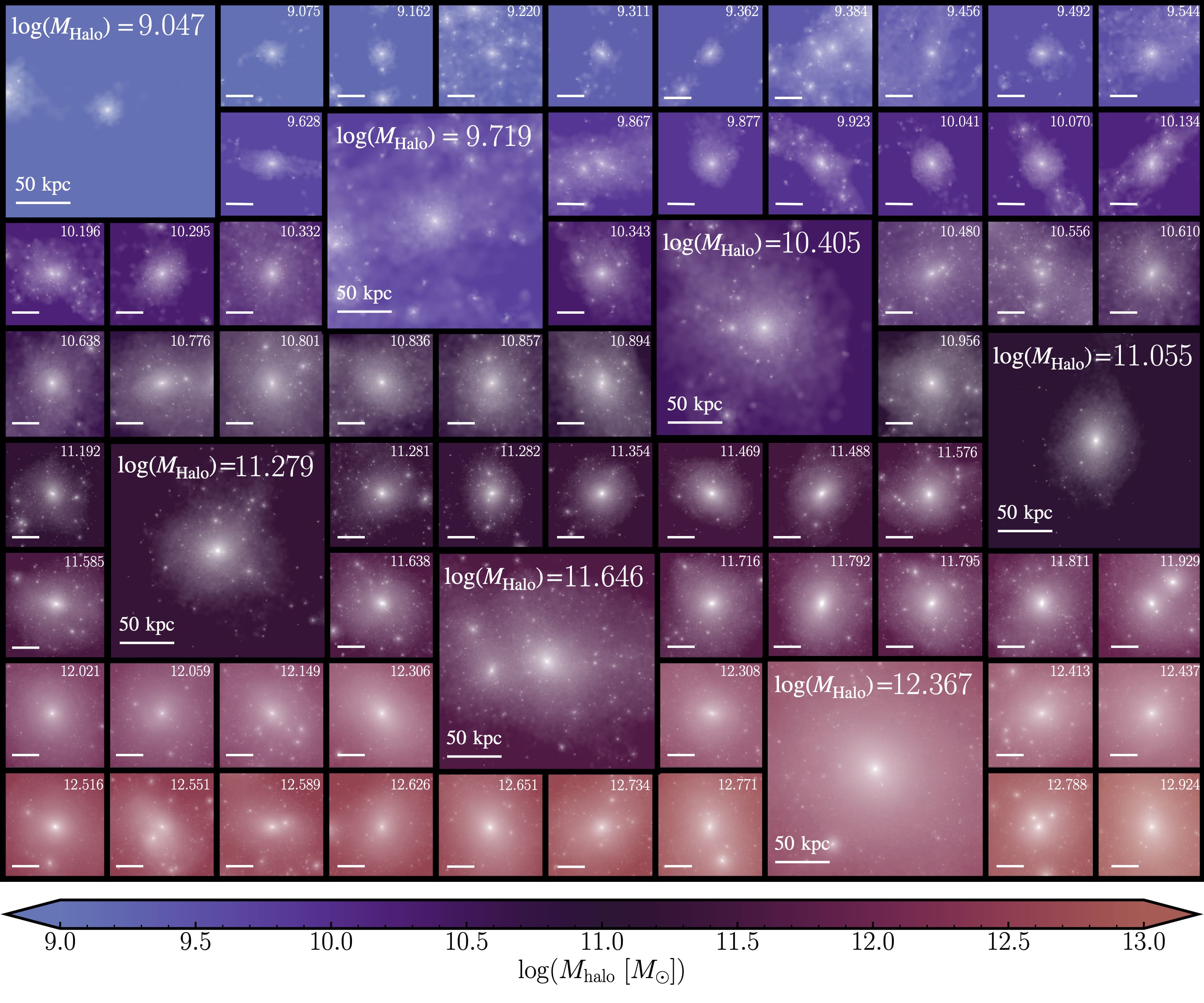}
    \caption{{\bf Example Dark Matter Halos from the DREAMS Mass-Varied Suite.}
    Dark matter density projections for $67$ of the $790$ halos~($\sim8.5\%$ of the total) in the DREAMS Mass-Varied suite.
    Each panel shows a $200~{\rm kpc}\times200~{\rm kpc}$ cutout of the high-resolution region of the target halo. The scalebar in each panel is $50~{\rm kpc}$ wide.
    Each halo is a unique initial condition realization with the simulated halo mass in the upper right-hand corner~(in units of $\log({\rm M}_\odot)$).
    The color of the panel represents the total halo mass of the system, which increases from left-to-right and top-to-bottom.
    These figures show the wide variety of halo masses and environments that we draw our simulations from.
    The larger panels highlight individual systems for aesthetic purposes and are otherwise identical to the other smaller panels.
    }
    \label{fig:pretty}
\end{figure*}

\begin{table*}
    \centering
    \begin{tabular}{p{0.15\linewidth}p{0.3\linewidth}p{0.24\linewidth}p{0.08\linewidth}p{0.06\linewidth}}
    \toprule
    \multirow{2}{*}{\textbf{Parameter}} & \multirow{2}{*}{\textbf{Description}} & \multirow{2}{*}{\textbf{Fiducial TNG Value}} & \multicolumn{2}{c}{\textbf{DREAMS Variations}} \\
     & & & min & max \\[-1em]
    \midrule
    $\bar{e}_w$ & Supernova Wind Energy & $3.6$ & $0.9$ & $14.4$\\
    $\kappa_w$ & Supernova Wind Speed & $7.4$ & $3.7$ & $14.8$\\
    $\epsilon_{f,\,{\rm high}}$ & Thermal AGN Feedback Energy & $0.1$ & $0.025$ & $0.4$ \\
    $\Omega_{\rm M}$ & Matter Density & $0.31$ & $0.274$ & $0.354$ \\
    $\sigma_8$ & Fluctuation Amplitude & $0.8159$ & $0.780$ & $0.888$ \\
    $M_{\rm Halo}$ & Halo Mass $(\log[M_\odot])$ & -- & $\sim9.0$ & $\sim13.0$ \\
    \bottomrule
    \end{tabular}
    \caption{\textbf{Mass Varied Suite Parameter Variations (SB6).}
    We vary six parameters in this simulation suite.
    Three are associated with the IllustrisTNG galaxy formation model: $\bar{e}_w$, the strength of supernova winds, $\kappa_w$, the speed at which the winds are injected, and $\epsilon_{f,\,{\rm high}}$, the thermal energy associated with high-accretion-rate AGN feedback.
    The parameter variations follow previous DREAMS simulations~\protect\citep{Rose2025,Rose_2025_CDM_centrals}.
    Two parameters are cosmological: $\Omega_{\rm M}$ and $\sigma_8$ and are varied within $2\sigma$ of the~\protect\cite{Planck2018} values.
    The most novel aspect of this suite is the variation on the target halo mass, which we vary from $10^9~{\rm M}_\odot$ to $10^{13}~{\rm M}_\odot$~(noting that exact halo mass is approximate; \S\ref{subsec:iterative_zoom_procedure}).
    Notably, each of these halos has different initial conditions~(see Section~\ref{subsec:iterative_zoom_procedure}) and the conditioning parameters are drawn from a~\protect\cite{sobol} sequence.
    }
    \label{tab:SB6}
\end{table*}

This work introduces a new zoom-in simulation suite developed with the DREAMS~framework.\ignorespaces
\footnote{\ignorespaces
\href{https://www.dreams-project.org/}{dreams-project.org}
}
As with previous DREAMS simulation suites, the dataset presented here consists of a large number~({790}) of cosmological zoom-in simulations, each executed with a unique combination of astrophysical and cosmological parameters. 
As an illustrative overview of the suite, Figure~\ref{fig:pretty} provides a gallery of dark matter mass projections for a subsample of its halos.
This section describes the design and properties of the zoom-in simulation suite~(\S\ref{sec:methods:dreams_suite}), the validation datasets that we compare against~(\S\ref{sec:tng50}), and the methods for constructing, training, and evaluating our emulators~(\S\ref{sec:methods:emulator}).

\subsection{DREAMS Mass-Varied Suite}
\label{sec:methods:dreams_suite}

\subsubsection{Setup and Parameter Variations}

All simulations are carried out using the moving-mesh hydrodynamics code \textsc{arepo}~\citep{Springel2010,Weinberger2020}.
For the hydrodynamic runs, we use the IllustrisTNG galaxy formation model~\citep[hereafter simply TNG;][]{Weinberger2017,Pillepich2018a}.
The TNG model includes prescriptions for radiative gas cooling~\citep{Katz1992}, star formation~\citep{Springel2003}, stellar evolution and chemical enrichment~\citep{Vogelsberger2013,Torrey2014}, stellar-driven winds~\citep{Pillepich2018a}, supermassive black hole growth~\citep{Sijacki2015,Weinberger2017}, and AGN feedback~\citep{Weinberger2017}.
Throughout this work, we adopt the default TNG physics model, with a small number of parameters deliberately varied~(listed in Table~\ref{tab:SB6} for ease of reference).\ignorespaces
\footnote{\ignorespaces
In addition to the three physics and two cosmology variations, there is one inadvertent difference between the DREAMS simulation set-up and that of TNG50 in the black hole mass accretion.
We discuss this further in Appendix~\ref{appendix:bh_masses}.
\label{footnote:BH_masses}
}
For all simulations in this work, we adopt Cold Dark Matter~(CDM), noting that future DREAMS efforts across these wide mass ranges will relax this assumption.

The first two parameter variations are associated with the implementation of supernova feedback in the TNG model.
Supernovae are modeled through a mass-loading factor of the winds given by
\begin{equation}
    \label{eqn:mass_loading}
    \eta_w = \frac{2}{v^2}e_w~(1-\tau_w)~,
\end{equation}
where $v_w$ is the speed of the winds, $e_w$ is the specific energy of the winds~(in units of $10^{51}~{\rm erg}$), and $\tau_w$ is the fraction of thermal energy released~(set to $0.1$ in the fiducial TNG model).
The wind speeds are determined by 
\begin{equation}
    \label{eqn:sn2}
    v_w = \operatorname{max}\left[\kappa_w\,\sigma_{\scriptscriptstyle{\rm DM}}\left(\frac{H_0}{H(z)}\right)^{1/3}, v_{w,\,{\rm min}}\right]~,
\end{equation}
where $\kappa_w$ is a dimensionless scaling, $\sigma_{\scriptscriptstyle{\rm DM}}$ is the velocity dispersion of the nearest $64$ dark matter particles, $H_0$ is the Hubble constant, $H(z)$ is the Hubble parameter at redshift $z$, and $v_{w,\,{\rm min}}$ is an effective wind floor~(set to $350~{\rm km\,s}^{-1}$).
The fiducial value for $\kappa_w$ is set to $7.4$; here, we vary it logarithmically from $3.7$ to $14.8$~(factors of two).
The wind energies are determined by
\begin{align}
    e_w =&~ \bar{e}_w\cdot f(Z)\cdot N_{\rm SN}\,\left[10^{51}\frac{\rm erg}{{\rm M}_\odot}\right]~,
\end{align}
where $\bar{e}_w$ is a dimensionless scaling, $f(Z)$ is a function that scales the available supernova energy with the gas-phase metallicity, and $N_{\rm SN}$ is the number of Type II supernovae~(which depend on the assumed~\citeauthor{Chabrier_2003}~\citeyear{Chabrier_2003} initial mass function).
The fiducial value of $\bar{e}_w$ is $3.6$; here, we vary it logarithmically from $0.9$ to $14.4$~(factors of four).

We also vary the thermal feedback mode of AGN in the TNG model.
Thermal energy is dumped into the surrounding interstellar medium of supermassive black holes according to 
\begin{equation}
    \label{eqn:agn}
    \dot{E}_{\rm AGN,\,thermal} = \epsilon_r\epsilon_{f,\,\mathrm{high}}\dot{M}_{\rm BH}c^2~,
\end{equation}
where $\epsilon_r$ is the radiative efficiency, $\epsilon_{f,\,{\rm high}}$ is a dimensionless scaling parameter, $\dot{M}_{\rm BH}$ is the accretion rate onto the black hole, and $c$ is the speed of light.
The fiducial value of $\epsilon_{f,\,{\rm high}}$ is $0.1$; here, we vary it logarithmically from $0.025$ to $0.4$~(factors of four).
This suite does {\it not} include variations to the kinetic-feedback mode of the TNG black holes.
The kinetic mode is typically dominant in the TNG model for systems with~$M_{\rm Halo}\gtrsim10^{12}~{\rm M}_\odot$ and plays an active role in galaxy quenching~\citep{Weinberger2017}.
For this initial Mass-Varied Suite, we opted to not vary this parameter to more directly link to existing DREAMS simulations~\citep{Rose2025,Rose_2025_CDM_centrals}, noting that future efforts that include such massive halos could easily add in the kinetic-feedback mode as an additional parameter.

Finally, we vary the input cosmology of our simulations.
We vary both $\Omega_{\rm M}$~(the matter density of the Universe) and $\sigma_8$~(the amplitude of power fluctuations on $8~{\rm Mpc}$ scales) consistent with $2\sigma$ variations from~\cite{Planck_2014}: $0.274$ to $0.354$ for $\Omega_{\rm M}$ and $0.780$ to $0.888$ for $\sigma_8$.
The fiducial TNG values are consistent with this range~($\Omega_{\rm M}=0.31$ and $\sigma_8=0.8159$).
All non-varied cosmology is consistent with~\cite{Planck_2016}: $H_0=100h~{\rm km\,s^{-1}\,Mpc^{-1}}$, where $h=0.6909$ and $\Omega_{\rm b}=0.046$~(noting that these are both slightly different than TNG; however, we empirically find that these values do not play a dominant role in the agreement between our models and TNG). 

% Each simulation is assigned a unique set of values for the matter density  $\Omega_{\rm M} \in [0.274, 0.354]$, the fluctuation amplitude $\sigma_8 \in [0.780, 0.888]$, the normalization of the supernova feedback energy $\bar{e}_w \in [0.25, 4.0]$ sampled logarithmically, the normalization of the galactic wind speed $\kappa_w \in [0.5, 2.0]$ sampled logarithmically, and the normalization of the AGN radio-mode feedback $\epsilon_{f,\,{\rm high}} \in [0.25, 4.0]$ sampled logarithmically.
Each of the varied parameters is selected according to a Sobol sequence, a quasi-random sampling method~\citep{sobol}.
The choices made here for the physics variations are only a small subset of the parameters that constitute the TNG model.
The feedback parameters, and ranges we vary them, are identical to those in the DREAMS CDM~\citep{Rose_2025_CDM_centrals} and Warm Dark Matter~\citep{Rose2025} Milky Way-mass suites, and the cosmological parameters are identical to the CDM Milky Way-mass suite~\citep{Rose_2025_CDM_centrals}.
We refer the reader to those papers~(as well as~\citeauthor{Pillepich2018a}~\citeyear{Pillepich2018a}) for detailed justifications for the parameter variations and note that, with the validation that the emulation can learn the physics variations~(see below), future DREAMS suites will aim to expand this parameter range.
% All non-varied cosmology is consistent with~\cite{Planck_2016}: $H_0=100h~{\rm km\,s^{-1}\,Mpc^{-1}}$, where $h=0.6909$ and $\Omega_{\rm b}=0.046$. 

The defining feature of the Mass-Varied DREAMS suite is its deliberate sampling across halo mass.
Target halos are selected to span masses~(the total bound mass of a friends-of-friends group) from $10^{9}\,{\rm M}_{\odot}$ to $10^{13}\,{\rm M}_{\odot}$, with approximately uniform sampling in $\log M_{\rm Halo} $.
To achieve this, target halo mass is treated as an additional sampled parameter, alongside the five astrophysical and cosmological parameters described above. 
Each simulation therefore represents a single realization from this joint distribution, with halo mass treated on equal footing with the other model parameters.
We discuss the target selection process in the following section and in Appendix~\ref{appendix:additional_sim_information}.

The use of zoom-in simulations for model exploration is qualitatively similar to that of~\cite{Maion_2026}, who use a ``multi-zoom'' technique to resample halos from the MillenniumTNG volume.
The two major distinctions between these approaches are: (i) our unique initial conditions generation and (ii) our one-per-simulation sampling.
The former allows us to sample a wide range of halo environments, distinct from the TNG50 volume. 
The~\cite{Maion_2026} approach enforces that each physics variation is drawn from the same set of halos, which makes it difficult to assess the co-variation with halo-to-halo sampling.
While the multi-zoom approach, by definition, includes multiple host halos, sampling the same halos from the same uniform volume limits the statistical sample that we obtain with our single zoom approach.
In all, the one galaxy-per-parent-volume sampling of DREAMS is a fundamentally different design than the multi-zoom approach of~\cite{Maion_2026}.
Our approach allows us to run more simulations at different cosmologies, but as shown in~\citeauthor{Maion_2026}~(\citeyear{Maion_2026}, their Figure 6), it comes with slightly worse computational efficiency.

\subsubsection{REM Cycle: Initial Conditions Generation}
\label{subsec:iterative_zoom_procedure}

\begin{figure*}
    \centering
    \includegraphics[width=\linewidth]{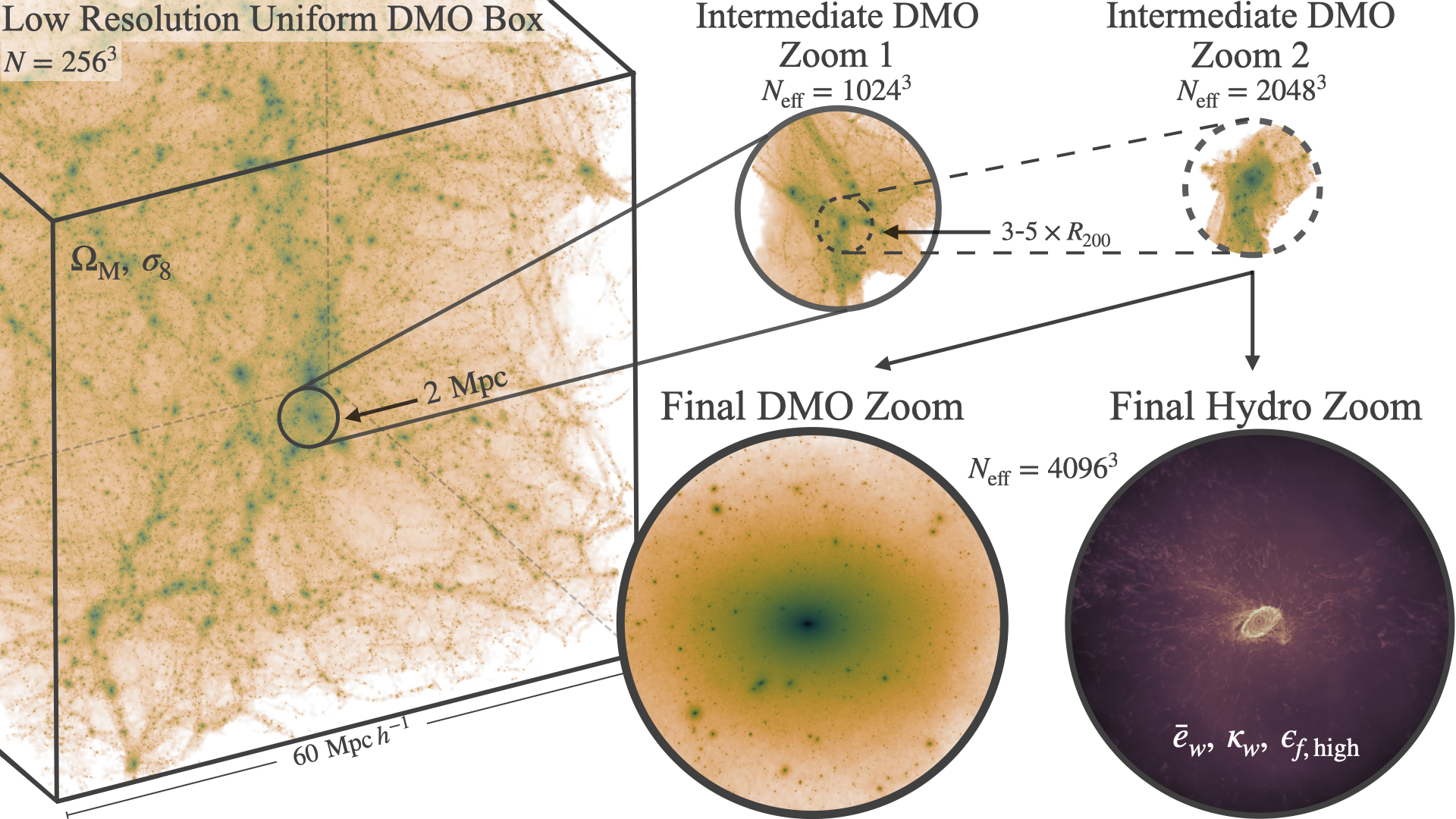}
    \caption{{\bf Summary of Running Every Model~(REM) Cycle Initial Condition Generation.}
    The REM Cycle is our DREAMS initial conditions generation pipeline and consists of five simulations: (i)~an initial low-resolution DMO box~(left), (ii)~a first intermediate-resolution zoom~(top center), (iii)~a second intermediate-resolution zoom~(top right), (iv)~a high-resolution DMO zoom~(bottom center), and (v)~a high-resolution hydrodynamic zoom~(bottom right).
    This pipeline directly incorporates the cosmology variations in each step and applies the IllustrisTNG physics variations to the final hydrodynamic zoom.
    As such, we run a total of $5\times790$ simulations for this work, with the final $2\times790$~(labeled `Final DMO Zoom' and `Final Hydro Zoom' in the figure) being the publicly released data products.
    Section~\ref{subsec:iterative_zoom_procedure} includes complete details on the REM Cycle.
    }
    \label{fig:pipeline}
\end{figure*}

Our zoom-in procedure is similar to that of previous DREAMS suites~\citep[in particular, see Appendix A of][]{Rose2025} with updates and overhauls to accommodate the wider range of halo mass targets.
We call this updated zoom-in procedure the Running Every Model~(REM) Cycle.
Briefly summarized, the REM Cycle involves one low-resolution dark-matter-only~(DMO) uniform box, two increasing resolution DMO zoom-in simulations, and final target resolution hydrodynamic and DMO simulations~(see also Figure~\ref{fig:pipeline} for a visual illustration of this process).
All initial conditions are generated using \mbox{\sc music}~\citep{Hahn_2011}.

We first execute a uniform-box DMO cosmological simulation with side length $L = 60\,h^{-1}\,\mathrm{Mpc}$ and $N=256^3$ particles.
Each uniform box is a unique draw of $\Omega_{\rm M}$ and $\sigma_8$ and is also initialized with a unique random seed.
From the low-resolution volume, we select a spherical $2~{\rm Mpc}$ region for an initial DMO zoom-in simulation centered on the halo whose mass most closely matches the target value.  
The high-resolution region of the first DMO zoom-in has an effective resolution of a uniform volume with $N_{\rm eff}=1024^3$ particles.  
Not all target halos are resolved in the initial box, however.
The zoom-in region is therefore centered on a randomly selected location for target halo masses below $5\times10^{11}~\mathrm{M_\odot}$.\ignorespaces
\footnote{\ignorespaces
This approach potentially introduces a distinction in environmental selection, in that lower-mass halos are drawn approximately uniformly from the simulation volume, while higher-mass systems are sampled according to their natural abundance within the cosmic web. 
{Appendix~\ref{appendix:masses_and_environment} examines the resulting environment distribution of target systems and Section~\ref{sec:discussion} discusses methods of mitigating this bias in future simulations.}
\label{footnote:environment_selection}
}

After execution of the first DMO zoom-in, we search its high-resolution region for a candidate halo that lies within $0.1~{\rm dex}$ of the desired halo mass.
We further require that this high-resolution region have less than $10\%$ of low-resolution dark matter particles by mass within the friends-of-friends halo~(which we define as the ``contamination'' of the halo).
% and has a contamination fraction below 10\%. 
If no such candidate is found, a new target region is selected from the uniform box and the procedure is repeated. 
If a suitable candidate is identified, all particles within $(3\text{--}5)\times R_{200}$ are extracted and traced back to $z=127$.\ignorespaces
\footnote{\ignorespaces
The size of the second region is determined by the halo mass of the system, with lower mass targets~($M_{\rm Halo}<10^{12}~{\rm M}_\odot$) having $5\times R_{\rm 200}$~(with a floor of $50~{\rm kpc}$), which shrinks to $3\times R_{200}$ between $10^{12}\text{--}10^{13}~{\rm M}_\odot$.
This shrinking is done to limit the number of high-resolution particles in the Lagrangian region in the massive halos.
}
We then use a minimum bounding ellipsoid of the $z=127$ particle distribution to generate new initial conditions for a second intermediate zoom-in.
New DMO zoom-in initial conditions are then generated and executed with an effective resolution of $2048^3$ particles.
This second DMO zoom-in is crucial for two reasons.
First, for the lower-mass halos, it ensures that the blind zoom-in simulations contain a suitable halo before executing the final zoom.
Second, for the higher-mass halos, it helps refine the Lagrangian region further, limiting large changes in resolution between intermediate zoom-ins, which can lead to highly inefficient final simulations or large amounts of contamination from the low-resolution background grid~\citep[see also][]{Onorbe_2014}.

Following the completion of the second intermediate DMO zoom-in, the contamination and mass-matching criteria are again applied. 
If successful, we trace all of the particles within the same radial cut as the first DMO zoom-in~(i.e., $3\text{--}5\times R_{200}$) to $z=127$ and construct another minimum bounding ellipse.
We then run both a high-resolution DMO zoom and hydrodynamic zoom with the IllustrisTNG model~(and physics variations thereof) with this final set of initial conditions.
These final simulations have an effective high-resolution region corresponding to $4096^3$ particles.
For the hydrodynamic simulations, this yields a dark matter particle mass of
\[
% M_{\rm DM,\,Hydro} \simeq 2.2 \times 10^{5} \left(\frac{\Omega_{\rm m}}{0.3}\right)\,h^{-1}\,{\rm M}_{\odot},
M_{\rm DM,\,Hydro} \simeq 2.3 \times 10^{5} \left(\frac{\Omega_{\rm M} - \Omega_{b}}{0.264}\right)\,h^{-1}\,{\rm M}_{\odot}~,
\]
and a corresponding initial baryonic mass resolution of~$M_{\rm baryon}=4\times10^4\,h^{-1}~{\rm M}_\odot$.\ignorespaces
\footnote{\ignorespaces
The baryon mass resolution is independent of the variations in $\Omega_{\rm M}$.
Every hydrodynamic simulation in this work therefore has the same initial baryon mass resolution.
}
% \[
% M_{\rm baryon} \simeq 2.2 \times 10^{5} \left(\frac{\Omega_{\rm M}}{0.3}\right)\left(\frac{\Omega_b}{\Omega_{\rm M}-\Omega_b}\right)\,h^{-1}\,{\rm M}_{\odot}~.
% \]
% Since these simulations are run with $\Omega_b=0.046$, the initial baryon mass resolution varies from \mbox{$\sim3.9\times10^4~h^{-1}\,{\rm M_\odot}$} to \mbox{$4.1\times10^4~h^{-1}\,{\rm M_\odot}$}.
The DMO simulations are run with $\Omega_b=0.0$, but with the same total $\Omega_{\rm M}$~(i.e., some fraction of the {\sc arepo} simulation particle is no longer being split into baryons).
As such, the particle mass slightly increases in the final DMO run, compared to the hydrodynamic simulation.
This corresponds to a dark matter particle mass of
\[
M_{\rm DM,\,DMO} \simeq 2.7 \times 10^{5} \left(\frac{\Omega_{\rm M}}{0.31}\right)\,h^{-1}\,{\rm M}_{\odot}~.
\]
The gravitational softening length is $\epsilon_{\rm soft} = 0.183\,h^{-1}\,{\rm kpc}$ in both the DMO and hydro simulations.
In all, we execute $5\times{790}$ simulations as part of this simulation suite.
Appendix~\ref{appendix:additional_sim_information} details simulation run time and initial condition size, while Appendix~\ref{appendix:nf_full_section} discusses the impact of sample size.

Finally, we note that the halo mass selection is imperfect in practice.
It is impossible to guarantee that a halo of a given mass exists in a simulation volume {\it a priori} within a certain tolerance.
Moreover, as the iterative zoom-in procedure selects targets, it does so from increasingly higher-resolution simulations.
The halo masses of systems are not necessarily converged with respect to increasing resolution.
% especially when filtered through structure finding algorithms such as {\sc Subfind}~\citep[][which is what we use in this process]{Dolag2009}. 
An additional complication is that the presence of baryons can contract the dark matter halo~\citep{Gnedin_2004,Garcia_2026} and/or rapidly reshape the potential~\citep{Mostow_2025}, potentially leading to discrepancies between halo masses in the DMO and hydrodynamic runs.
Nevertheless, we ensure that each final hydro simulation has a low contamination~($\lesssim5\%$) halo within $0.4~{\rm dex}$~(factor of $2.5$) of the target halo mass~(both illustrated in Appendix~\ref{appendix:additional_sim_information}).
We note that the choice of $5\%$ minimum contamination is slightly higher than previous DREAMS efforts~\citep[e.g.,][]{Rose2025,Rose_2025_CDM_centrals}.
This wider range of contamination allows from a more detailed examination of the impact of low-resolution contamination, which we present in Appendix~\ref{appendix:contamination}. 

\subsubsection{Data Products}
\label{subsubsec:data_products}

During each of the final hydrodynamic and DMO zooms, 91 snapshots are written from $z=15$ to $z=0$ and used to generate halo/galaxy catalogs and merger trees.
Halo and galaxy catalogs are constructed using both \textsc{Subfind}~\citep{Dolag2009} and \textsc{Rockstar}~\citep{Behroozi2013}, and merger trees are generated using both \textsc{SubLink}~\citep{RodriguezGomez2015} and \textsc{ConsistentTrees}~\citep{Behroozi2013b}.
Only the \textsc{Subfind}-based catalogs are used in the analysis presented in this paper, though the {\sc Rockstar} catalogs will be released along with the public data release of the simulations.

While we select our halos in the REM Cycle based on their total bound friends-of-friends mass, for the analysis of this work, we quote the properties of the {\it central} halo~(most massive {\sc subfind} subhalo and excluding satellites) from both TNG50 and DREAMS.
For each central, we extract a set of $z=0$ subhalo properties used as inputs to our emulators~(see also Section~\ref{sec:methods:emulator}). 
Specifically, we obtain the central stellar mass~($M_\star$), black hole mass~($M_{\rm BH}$), gas mass~($M_{\rm gas}$), stellar half-mass radius~($R_\star$), metallicity, and star formation rate~(SFR).
All of the mass quantities are defined as the total mass bound to the central subhalo.
The stellar half-mass radius contains half of the gravitationally bound stars in the subhalo.
Gas-phase metallicities are defined as mass-weighted averages over gas cells associated with the central subhalo~(\texttt{SubhaloGasMetallicity} in {\sc Subfind} converted to units of $\log[{\rm O/H}]+12$; following from~\citeauthor{Garcia_2024}~\citeyear{Garcia_2024},~\citeyear{Garcia_2025}). 
Star formation rates are computed as the total instantaneous star formation rate of the central subhalo.
These definitions are chosen to align closely with standard outputs/analysis of the IllustrisTNG model to facilitate direct comparison with existing large-volume simulations.

% \subsubsection{Computational Effort for Hydro Sims}

% The bottom panel of Figure~\ref{fig:halo_mass_distribution} shows the computational effort of the final hydrodynamic simulations~(measured in CPUh) as a function of halo mass. 
% In total, the final hydro sims take a total of $13.28$ Million CPUh~(red dashed line in bottom panel of Figure~\ref{fig:halo_mass_distribution}).
% We find that the compute time generally increases with halo mass, although there is a fair amount of scatter.
% In the mass range $10^{10}~{\rm M}_\odot$ to $10^{13}~{\rm M}_\odot$, a factor of $10$ increase in halo mass corresponds roughly to a factor of $10$ increase in compute.
% At halo masses $\lesssim10^{10}~{\rm M}_\odot$, there is an effective floor of $\sim2\times10^2$ CPUh for the simulations.
% The floor corresponds to the compute required to evolve the low-resolution background grid of the cosmological box.

\subsection{Comparison and Validation with TNG50}
\label{sec:tng50}

Throughout this work, we compare the results of the DREAMS Mass-Varied suite to \textsc{TNG50}~\citep{Pillepich_2019,Nelson2019}.
The advantage of TNG50 is that it is a contiguous \((35\,h^{-1}\,{\rm Mpc})^3\) volume run with the fiducial TNG model at comparable---though slightly worse---resolution~(initial baryonic mass resolution of \(5.7 \times 10^4~h^{-1}~{\rm M}_\odot\) and dark matter resolution of $3.1\times10^5~h^{-1}~{\rm M}_\odot$).
TNG50 therefore offers a well-posed test set for evaluating whether machine learning emulators can reproduce full-box scaling relations using only zoom-ins.
Moreover, because the TNG50 simulation is generated with feedback parameters that sit squarely in the center of the DREAMS range, it serves as an unseen test set for the emulators.

\begin{figure}
    \centering
    \includegraphics[width=\linewidth]{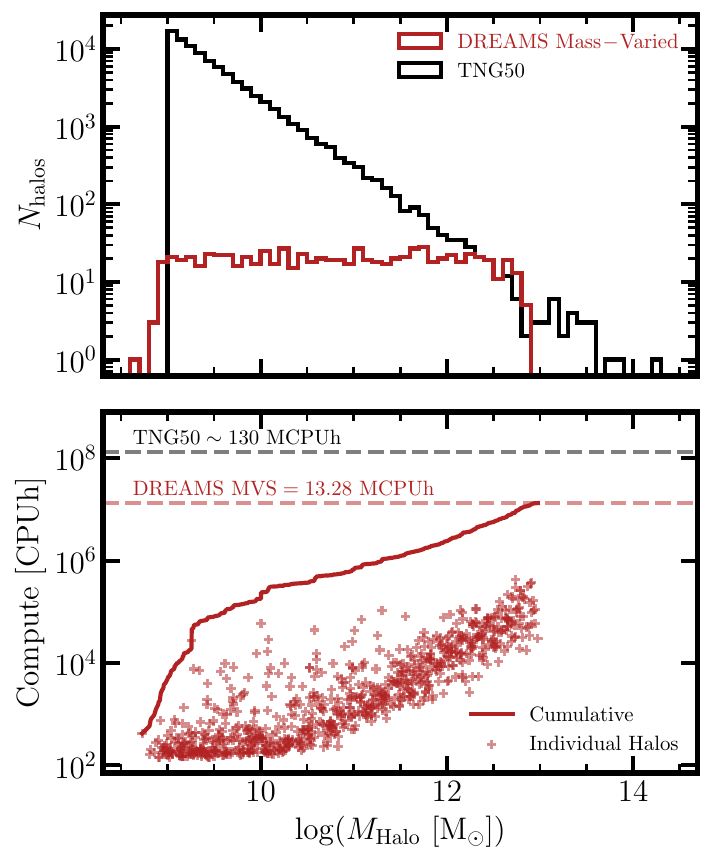}
    \caption{{\bf Halo Mass Distribution and Compute Time.}
    {\it Top:}
    The number of halos as a function of halo mass~(total mass bound to the most massive {\sc subfind} halo in the group) in the DREAMS Mass-Varied Suite~(red histogram) and the TNG50 volume~(black histogram).
    We do not extrapolate the emulators past $M_{\rm Halo}=10^{13}~{\rm M}_\odot$.
    {\it Bottom:}
    Compute for final hydro zoom as a function of halo mass.
    Each point represents an individual halo, with the solid line being a cumulative sum.
    The total compute time for the DREAMS Mass-Varied Suite is $13.28$ Million CPUh, compared to the $\sim130$ Million CPUh for TNG50~\protect\citep{Nelson_2019_TNG50}.
    % and the TNG calibration boxes~(dashed black histogram).
    % The TNG50 halo mass distribution is also what we use for our emulation framework~(\S\ref{sec:methods:emulator}).
    % We limit the TNG50 and TNG calibration box samples to halos with $10^{9.0}~{\rm M}_\odot<M_{\rm halo}<10^{13.0}~{\rm M}_\odot$.
    }
    \label{fig:halo_mass_distribution}
\end{figure}

We restrict our TNG analyses to central galaxies in halos strictly between $10^{9.0}~{\rm M}_\odot < M_{\rm Halo} < 10^{13.0}~{\rm M}_\odot$.
These selection criteria leave us with $88,237$ identified halos in the TNG50 {\sc subfind} catalogs at $z=0$.
Figure~\ref{fig:halo_mass_distribution} shows the distribution of (central) halo masses in the TNG50 volume and the raw DREAMS Mass-Varied suite simulations.

The bottom panel of Figure~\ref{fig:halo_mass_distribution} compares the computational effort of TNG50~($130$ Million CPUh; \citeauthor{Nelson_2019_TNG50}~\citeyear{Nelson_2019_TNG50}) to the DREAMS Mass-Varied Suite. %The bottom panel of Figure~\ref{fig:halo_mass_distribution} shows the computational effort of the final hydrodynamic simulations~(measured in CPUh) as a function of halo mass. 
The DREAMS hydro sims take a total of $13.28$ Million CPUh. For an individual halo, the compute time generally increases with mass (red crosses), although there is a fair amount of scatter.
In the mass range $10^{10}~{\rm M}_\odot$ to $10^{13}~{\rm M}_\odot$, a factor of $10$ increase in halo mass roughly corresponds to a factor of $10$ increase in compute.
At halo masses $\lesssim10^{10}~{\rm M}_\odot$, there is an effective floor of $\sim2\times10^2$ CPUh per simulation, 
corresponding to the compute required to evolve the low-resolution background grid of the cosmological box.

We caution against too strong an interpretation of the compute savings as the TNG50 volume has several $>10^{13}~{\rm M}_\odot$ halos; however, the total computational effort of the Mass-Varied Suite is around an order-of-magnitude less.
As we explore in this work, this computational savings is amplified by the enhancements of the dataset with the physics and cosmology variations.

\subsection{Normalizing Flows}
\label{sec:methods:emulator}

The central question of this investigation is whether or not a disparate set of zoom-in simulations can act as a foundation to connect back to the large-scale statistics of cosmological volumes.
We employ a normalizing flow model~\citep[as implemented in the NeHOD package;][]{Nguyen2024} trained on the outputs of the simulations~\citep[see also, e.g.,][]{Lovell_2023}.
For the sake of simplicity, we refer to our normalizing flow model as an ``emulator'' throughout this work.
This section describes the emulator in more detail, outlines the training and optimization strategy, and defines the evaluation metrics for the generated samples.

% \subsubsection{Normalizing Flow}
\label{sec:methods:flow}

Broadly speaking, a normalizing flow model learns a bijective mapping from a simple base distribution~(e.g., standard Gaussian) to a more complex target distribution~\citep{Papamakarios_2019}.
In our case, the flow models the conditional density $p(\boldsymbol{y}\,|\,\boldsymbol{\theta})$, where $\boldsymbol{y}$ are the simulation outputs~(e.g., stellar mass, star formation rate) and $\boldsymbol{\theta}$ are the simulation conditioning parameters~(halo mass, $\bar{e}_w$, $\kappa_w$, etc.).
The mapping is learned via a series of $T$ invertible transformations:
\begin{equation}
    \boldsymbol{u}_T = f_T^{-1}\circ f_{T-1}^{-1}\circ\cdots\circ f_1^{-1}~(\boldsymbol{y}\,|\,\boldsymbol{\theta})~,
\end{equation}
where each $f_i$ is an invertible transformation parameterized by a neural network and $\boldsymbol{u}$ is the base distribution.
The neural network transformations are optimized using the negative log-likelihood function
\begin{equation}
     {\cal L}(\boldsymbol{y}\, | \,\theta) = -\log p(\boldsymbol{u}_T) - \sum_{i=1}^T \log \left| \operatorname{det}\frac{\partial f_{i}^{-1}}{\partial \boldsymbol{u}_{i-1}} \right|~.
\end{equation}
Once the ``backwards'' mapping from the target to the base distribution is learned, the process can be inverted: new samples $\boldsymbol{y}$ can be generated using specific $\boldsymbol{\theta}$ vectors in the base distribution.
In other words, the normalizing flow gives a method by which we can emulate parts of the parameter space that were not explicitly simulated.
This allows for predictions of galaxy properties at fixed parameter points~(\S\ref{subsec:reconstruction_of_TNG}), co-varied parameter exploration~(\S\ref{subsec:non_fiducial}), and one-at-a-time parameter studies~(\S\ref{subsec:physics_variations}).

\subsubsection{Construction, Training, and Optimization}
\label{sec:methods:training}

Each emulator takes as input seven conditioning parameters~($\boldsymbol{\theta}$) and predicts seven simulation outputs~($\boldsymbol{y}$).
The seven conditioning parameters are the six Sobol-sequenced parameters listed in Table~\ref{tab:SB6}, as well as the low-resolution dark matter particle-mass contamination.
The seven outputs are the stellar mass~($M_\star$), gas mass~($M_{\rm gas}$), stellar half-mass radius~($R_{\star}$), gas-phase metallicity, star formation rate~(${\rm SFR}$), black hole mass~($M_{\rm BH}$), and contamination fraction of the central galaxies within DREAMS.
Each of the quantities is emulated in log space.
Note that a number of properties have ``zero'' values: e.g., a dark halo with no stellar mass or a passive galaxy with no star-forming gas cells in it.
We impose a floor on these values to not omit them from the sample entirely.
Specifically, we set a minimum mass of $10^3~{\rm M}_\odot$, size of $10^{-4}~{\rm kpc}$, metallicity of $Z=10^{-5}$~(in $\log[{\rm O/H}]$ units~$\sim5.5$), SFR of $10^{-4}~{\rm M}_\odot\,{\rm yr^{-1}}$, and contamination fraction of $10^{-5}$.
These values are smaller than those expected from the simulations.
Our key results are not very sensitive to deviations from these values~(Appendix~\ref{appendix:nf_floor}).

There are a large number of hyperparameters associated with the normalizing flow model.
In this work, we optimize over the number of 
(i)~transformations,
(ii)~hidden layers in each transform's neural network,
(iii)~nodes in each hidden layer,
(iv)~projection layers, and 
(v)~dimensions of each projection, as well as the 
(vi)~learning rate,
(vii)~dropout rate,
(viii)~batch size, and
(ix)~weight decay.
We use the python package~\textsc{optuna}~\citep{Optuna} to optimize these parameters during training.
We allow the number of transforms to vary from $1$--$12$, the number of hidden layers from $2$--$8$, the number of nodes in each layer from $32$--$128$, the number of projection layers from $1$--$3$, the number of nodes in each projection layer from $32$--$128$, the learning rate from $10^{-5}$--$10^{-1}$, the dropout rate from $10^{-4}$--$0.5$, the batch size from $32$--$512$, and the weight decay from $10^{-4}$--$0.5$.
We optimize the model using a $85\%$/$15\%$ train/validation split based on the minimum validation loss, letting {\sc optuna} run for $40$ trials.
Appendix~\ref{appendix:nf_validation} provides validation for the training of the normalizing flows emulator.

\subsubsection{Definition of Uncertainties}

%Following previous DREAMS papers that use normalizing flows emulators~\citep[e.g.,][]{Rose_2025_CDM_centrals,Rose_2026_CDM_satellites,Lilie_2026,Garcia_2026}, 
We consider two different uncertainties from the emulators: aleatoric and epistemic~\citep[following from][]{Haussman_2026}.
The aleatoric uncertainty is the ``halo-to-halo''~(or ``galaxy-to-galaxy'') variation in each of the scaling relations given by an individual emulator.
The epistemic uncertainty is the uncertainty associated with the training and hyperparameter optimization~(emulator-to-emulator variation) as well as the stochasticity of each emulator's generated samples~(sample-to-sample variation).
We train a total of nine emulators~(with an additional $27$ for the scaling tests in Section~\ref{appendix:nf_nsims} and five for the results presented in the Appendices).
Of the fiducial nine, we present the results for the one with the lowest validation loss in the main body.
Appendix~\ref{appendix:nf_epistemic} examines the uncertainty associated with stochastically sampling the single emulator and compares the result to the other eight emulators.

% In more detail, one could construct a more sophisticated model with a classification head for each galaxy property to determine whether the emulator should decide to predict a value; however, such an approach would likely require us to train separate models for each classification step, effectively cutting the size of our already modest training data.
% Moreover, owing to the already reasonable results of the emulator in this work, we leave that exercise to future work.
%Appendix~\ref{appendix:nf_epistemic} investigates these epistemic uncertainties in more detail. 
Briefly, both the emulator-to-emulator and sample-to-sample epistemic uncertainties are $\sim 0.1~{\rm dex}$.
The total epistemic uncertainties are substantially less than the predicted aleatoric halo-to-halo uncertainty~(see, e.g., Section~\ref{subsec:reconstruction_of_TNG}).
We therefore quote only the aleatoric uncertainties in the main body of this work for simplicity, noting a minimum uncertainty floor of $\sim0.1~{\rm dex}$ on all results associated with the construction of and sampling from the emulators.

\subsubsection{Reconstruction of TNG50 Relations with Emulation}

As mentioned in Section~\ref{sec:tng50}, TNG50 has cosmology and astrophysics parameters that fall within the range covered by the DREAMS suite.
We can therefore take the trained emulator and generate predictions conditioned at the fiducial TNG parameters~($\Omega_{\rm M}=0.31$, $\sigma_8=0.8159$, $\bar{e}_w=3.6$, $\kappa_w=7.4$, and $\epsilon_{f,\,{\rm high}}=0.1$).
We sample the emulator conditioned on the fiducial cosmology and astrophysics for $88,237$ halos with halo masses consistent with the TNG50 mass function~(Figure~\ref{fig:halo_mass_distribution}; noting that we limit ourself to strictly halos with $M_{\rm Halo}\leq10^{13}~{\rm M}_\odot$).
This sampling ensures that we have a consistent number of galaxies between the two samples and that they have the same input physics parameters.
In addition, we fix the contamination fraction of all of our emulators to $0\%$ for all results~(see Appendix~\ref{appendix:contamination} for the impact of low-resolution contamination on the results).
For results in Section~\ref{subsec:physics_variations}~and~\ref{subsubsec:baryon_scalings}~(see also~Appendix~\ref{appendix:other_scaling_relations}), we sample the same halo mass distribution and cosmology while doing one-at-a-time parameter variations of the three physics parameters.\ignorespaces
\footnote{We do not show the cosmology variations here for two reasons: 
(i) the baryon properties of the galaxies show only a weak dependence on the cosmology variations within the parameter ranges explored in DREAMS, and 
(ii) varying cosmology while sampling the halo masses from TNG50 is physically inconsistent; the halo mass function itself depends on $\Omega_{\rm M}$ and $\sigma_8$.
Evaluating these galaxy scaling relations under fixed halo masses while shifting background cosmology is therefore an ill-posed emulation task for our current simulation set.
% We discuss potential ways to alleviate this issue in Section~\ref{subsec:extensions} and, ultimately, leave this challenge to future work.
}

\section{Results}
\label{sec:results}

\subsection{Recovery of TNG50 Relations}
\label{subsec:reconstruction_of_TNG}

\begin{figure*}
    \centering
    \includegraphics[width=\linewidth]{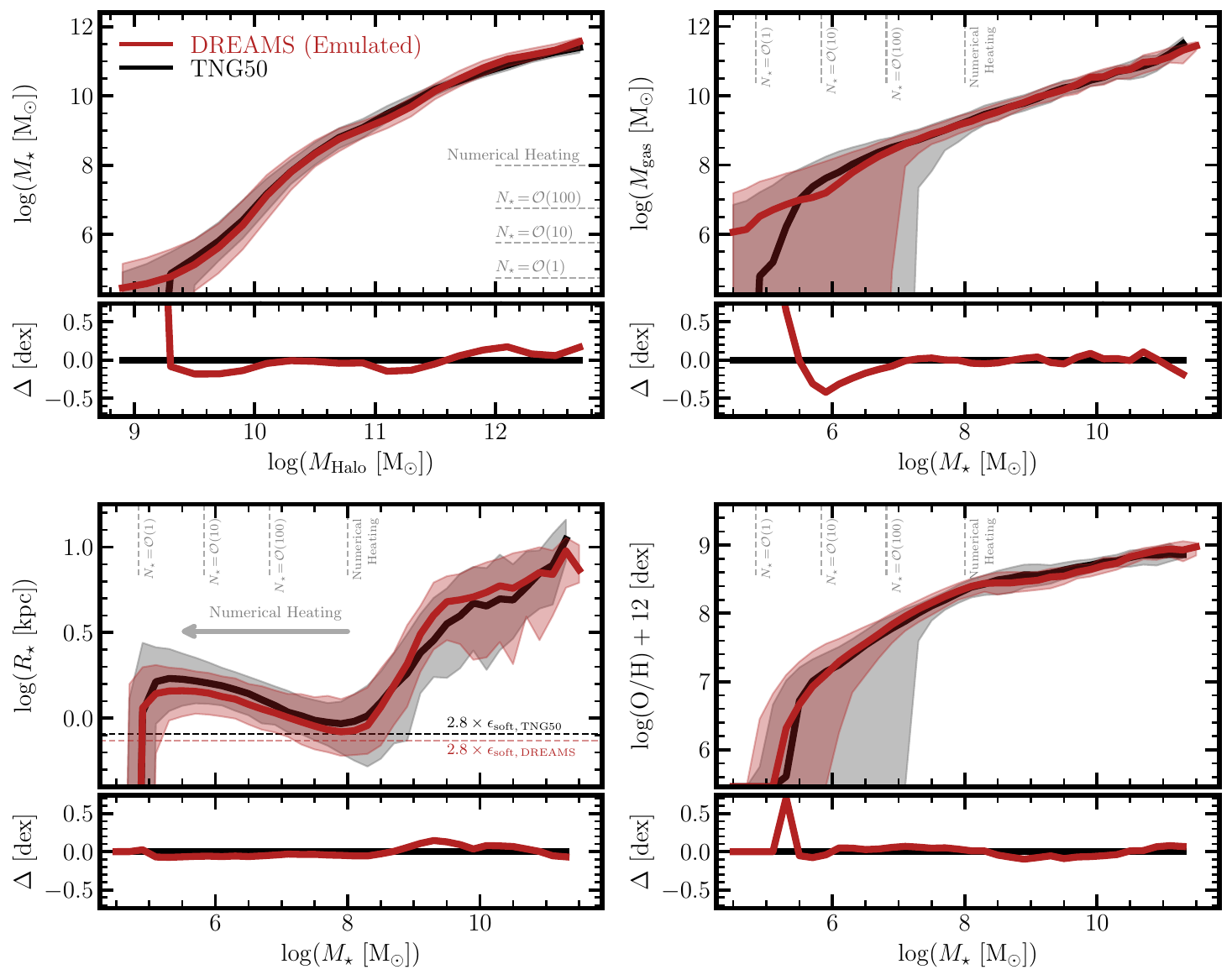}
    \caption{{\bf Comparison of TNG50 and Emulated DREAMS Scaling Relations.}
    The median~(solid line) and $16{\rm th}\text{--}84{\rm th}$ percentiles~(shaded regions) of the stellar mass--halo mass relation~(top left), gas mass--stellar mass relation~(top right), size-mass relation~(bottom left), mass-metallicity relation~(bottom right) in TNG50~(black) and DREAMS~(red).
    The DREAMS dataset is drawn from our machine learning emulators~(\S\ref{sec:methods:emulator}) conditioned on the fiducial TNG physics parameters, the same halo mass distribution as the TNG50 halos, and 0\% contamination.
    The bottom of each panel shows the difference, $\Delta$, between the TNG50 scaling relation and the emulated DREAMS scaling relation.
    Much of the galaxy property space may be considered ``unresolved'' in traditional TNG analyses due to, e.g., low star particle counts~(see gray dashed lines showing ${\mathcal O}(1),\,{\mathcal O(10)},\,{\mathcal O}(100)$ star particles).
    However, we report the full distributions from emulated DREAMS and TNG50 for the most difficult possible test in reconstructing the scaling relations.
    In the size-mass relation panel, we overplot $2.8\times$ the softening length from both DREAMS and TNG50 and note that the lowest-mass systems are likely subject to numerical heating effects~\protect\citep[see, e.g.,][]{Ludlow_2019}.
    }
    \label{fig:dreams_tng_matched}
\end{figure*}

% \alex{11/02 -- I updated the emulator to do 0\% contamination... numbers might slightly disagree in places here...}
We first compare the scaling relations inferred from the DREAMS Mass-Varied suite to those from the TNG50 volume.
We evaluate the performance of the emulators on four target scaling relations: the stellar mass--halo mass relation, the gas mass--stellar mass relation, the stellar half-mass radius--stellar mass relation~(henceforth simply size-mass), and gas-phase metallicity--stellar mass relation~(MZR).
Figure~\ref{fig:dreams_tng_matched} shows these four scaling relations for both TNG50~(solid black line and gray shaded region) as well as the emulated DREAMS sample~(red solid line and shaded region).
The solid lines in the larger panels represent the median of the scaling relations while the shaded regions represent the $16{\rm th}$ and $84{\rm th}$ percentiles of the distributions.
The smaller panels plot the difference between the two median relations as a function of halo mass.

Overall, there is qualitatively excellent agreement between the emulated DREAMS and the TNG50 scaling relations.
% We quantify the agreement with respect to both the median and scatter~(see also \S\ref{sec:methods:evaluation}).
For the stellar mass--halo mass relation, the medians agree within $\lesssim0.25~{\rm dex}$ at virtually all halo masses.
% The agreement is best at $M_{\rm halo}\sim10^{9.5}~{\rm M}_\odot$, $10^{10.5}~{\rm M}_\odot$, and $10^{11.5}~{\rm M}_\odot$ with slight deviations at the other masses.
At the lowest masses~($M_{\rm Halo}\sim10^{9}~{\rm M}_\odot$), there is a more substantial difference in the stellar masses, with the DREAMS emulator predicting masses much larger than in TNG50. 
However, the stellar masses of these galaxies are on the order of individual star particles.
It is therefore likely the disagreement here is in part driven by the resolution of the simulations~(with the Mass-Varied Suite being slightly higher resolution; see Section~\ref{sec:methods:dreams_suite}).
% Additionally, the scatter about the stellar mass--halo mass relation from the DREAMS emulator is larger than in TNG50~(an average of $0.55~{\rm dex}$ in DREAMS and $0.39~{\rm dex}$ in TNG50).

For the gas mass--stellar mass relation~(top-right panel of Figure~\ref{fig:dreams_tng_matched}), there is a similar level of agreement between the median relations~(within $0.1~{\rm dex}$ at all stellar masses~$M_\star\gtrsim10^7~{\rm M}_\odot$).
% However, there is a more systematic shift to lower gas masses in DREAMS than in TNG50, with the median DREAMS relation landing $\sim0.1~{\rm dex}$ below that of TNG50. 
The one exception is the lowest-mass~($10^5~{\rm M}_\odot$) galaxies, which have substantially higher gas masses in DREAMS than in TNG50.
Even so, we caution against a strong interpretation of galaxies in this mass range as they represent only a few star particles/gas cells and are therefore sensitive to the resolution of the simulations.
The one-sigma scatter is slightly underpredicted in DREAMS compared to TNG in the low-mass~($M_\star \lesssim10^8~{\rm M}_\odot$) regime, where the TNG50 distribution has a $16{\rm th}$ percentile which is consistent with a galaxy with zero gas mass.
In addition to the previously mentioned resolution discrepancies, this disagreement may be in part driven by the fairly limited sampling of DREAMS in these mass ranges~(see, e.g., Figure~\ref{fig:halo_mass_distribution}).
DREAMS simulates approximately two to three orders of magnitude fewer halos at $\lesssim10^{10}~{\rm M}_\odot$ than are available in TNG50.
It is possible that the raw simulations miss or underrepresent a specific population of galaxies inhabiting halos in this range~(see discussion on environment in Section~\ref{subsec:extensions} and Appendix~\ref{appendix:environments}).

The bottom-left panel of Figure~\ref{fig:dreams_tng_matched} shows the stellar half-mass radius versus stellar mass relation.
Note that the sizes of the lowest-mass galaxies are likely driven by numerical heating from unequal mass dark matter and baryon particles~\citep{Ludlow_2019}.
Moreover, the size of many of these systems also approaches $2.8$ times the softening length of the simulations~(marked with dashed lines in the panel for both DREAMS and TNG50), where the dynamics of the particles are impacted by the Plummer gravity.
We therefore caution that the size-mass relation in TNG and TNG-like models is not necessarily predictive for galaxies of these masses~\citep[see also discsussion in][]{Rose_2026_CDM_satellites}.
Nevertheless, there is good agreement between the median size-mass relations in DREAMS and TNG50~(within $\sim0.1~{\rm dex}$ at all masses).
% with a slight $\sim0.1~{\rm dex}$ decrease in sizes in the highest mass galaxies~($M_\star > 10^9~{\rm M}_\odot$).
% This disagreement in sizes is potentially a difference in the resolutions of the Mass-Varied suite and TNG50.
% \cite{Pillepich2018a} show in their Figure A2 that higher resolution TNG simulations tend to have more compact sizes than their lower resolution counterparts.
Moreover, the the one sigma scatter about the size-mass relation is very well captured by the emulators, with an average spread of $0.30~{\rm dex}$ in DREAMS and $0.29~{\rm dex}$ in TNG50.

Finally, the bottom-right panel of Figure~\ref{fig:dreams_tng_matched} shows the MZR.
There is remarkably good agreement in the median MZRs: within $\sim0.05~{\rm dex}$ at virtually all masses.
Similar to the gas mass--stellar mass relation, the scatter about the MZR is slightly underestimated in the emulated DREAMS sample in galaxies with $M_\star\sim10^7~{\rm M}_\odot$.
% , with $0.35~{\rm dex}$ in DREAMS and $0.41~{\rm dex}$ in TNG50.
% Similar to the gas mass--stellar mass relation, much of the disagreement in the scatter in the MZR is driven by systems with little-to-no metal content at $M_\star\sim10^6\text{--}10^7~{\rm M}_\odot$.
It is again possible that this represents a failure of the DREAMS training dataset to capture the full diversity of galaxies in this mass range.
However, we reiterate the caution against a strong interpretation of the galaxies in this mass range, as they represent only tens of star particles and are thus susceptible to resolution issues.

\subsection{Impact of Physics Variations on the TNG model}
\label{subsec:physics_variations}

\begin{figure}
    \centering
    \includegraphics[clip,trim={0cm 0cm 12cm 0cm},width=\linewidth]{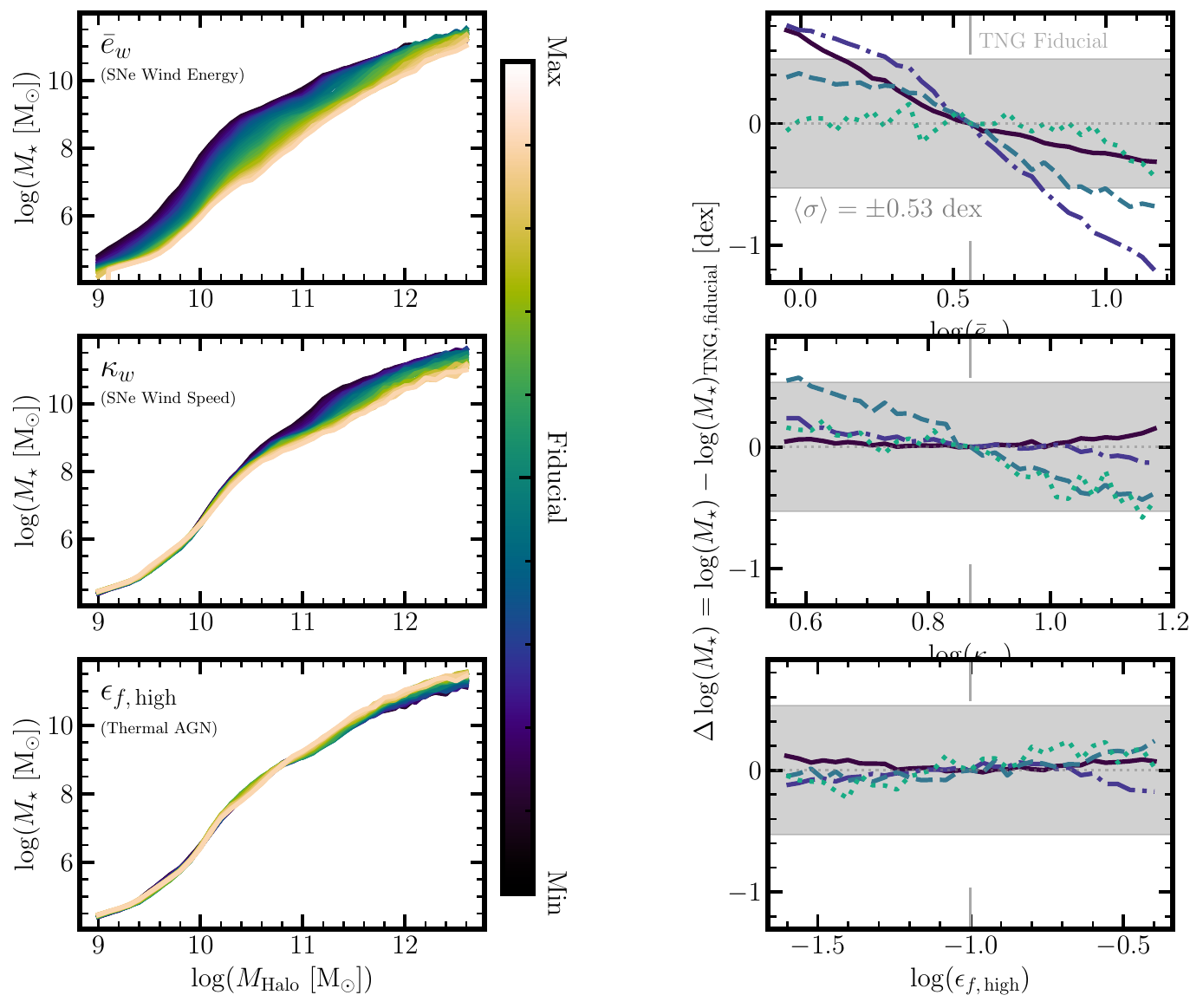}
    \caption{{\bf Astrophysics Dependence of the Stellar Mass--Halo Mass Relation in TNG50.}
    % {\it Left Column}:
    Emulated median distributions for the stellar mass--halo mass relation for supernova wind energy~($\bar{e}_w$; top), supernova wind speeds~($\kappa_w$; middle), and thermal AGN~($\epsilon_{f,\,{\rm high}}$; bottom).
    The different colored lines represent one of $31$ logarithmically spaced one-at-a-time physics variations for each parameter, with lighter lines being stronger feedback and darker being weaker feedback.
    For each variation, we sample the halo mass distribution consistent with TNG50~(see Figure~\ref{fig:halo_mass_distribution}).
    We keep all other parameters fixed to the fiducial TNG values while doing the one-parameter variations.
    % {\it Right Column:} The $\Delta\log(M_\star)$ difference between the median relations and the fiducial TNG relation as a function of each of the three parameters~(same relative order as left columns) in four halo mass bins~($10^{9.5}~{\rm M}_\odot$, dark solid line; $10^{10.5}~{\rm M}_\odot$, purple dot-dahsed line; $10^{11.5}~{\rm M}_\odot$, blue dashed line; and $10^{12.5}~{\rm M}_\odot$, light blue dotted line).
    % The gray shaded region represents the average $16{\rm th}-84{\rm th}$ percentile scatter of the fiducial TNG physics distribution.
    }
    \label{fig:stellar_mass_halo_mass}
\end{figure}

With the efficacy of the emulator established, we now explore the dependence of the model on variations in the astrophysics parameters.
% We first explore the stellar mass-halo mass relation with respect to the three feedback variations.
% \ignorespaces
% \footnote{\ignorespaces
% In more detail, the halo mass function is also somewhat sensitive to the feedback variations; however, upon inspection of the TNG calibration boxes, we find that it is only a weak dependence.
% } 
% We note that we fix $\Omega_{\rm M}$ and $\sigma_8$ to the fiducial TNG values of $\Omega_{\rm M}=0.31$ and $\sigma_8=0.8159$ for the purposes of comparison.
Figure~\ref{fig:stellar_mass_halo_mass} shows the median scaling of the stellar mass--halo mass relation with respect to the supernova wind energy~($\bar{e}_w$; top), supernova wind speed~($\kappa_w$; middle), and thermal AGN feedback~($\epsilon_{f,\,{\rm high}}$; bottom).
The lighter colors represent stronger feedback variations while the darker colors are weaker feedback.
We generate each of the feedback variations by doing one-at-a-time, incremental variations in each parameter, with a total of $31$ log-spaced variations per feedback parameter while sampling over the TNG50 halo mass function.
We calculate the median based on each generated sample in bins of $0.25~{\rm dex}$, requiring more than $10$ samples in each bin to plot it.

The stellar mass--halo mass relation is most sensitive to the normalization of supernova wind energy, with a minor dependence on supernova wind speed at $M_{\rm Halo} \gtrsim10^{11}~{\rm M}_\odot$, with virtually no dependence on thermal AGN feedback.
Larger $\bar{e}_w$ values tend to make the stellar mass of the central galaxy smaller at fixed halo mass.
The feedback variations are most impactful for halos with masses $\sim 10^{10.5}~{\rm M}_\odot$, where the stellar mass can vary by nearly $\pm1~{\rm dex}$ from the lowest to the highest feedback.
% These variations are substantially larger than the average scatter about the stellar mass halo mass relation of $\pm0.53~{\rm dex}$.
% The variations are not quite so strong for halos of mass $10^{9.5}~{\rm M}_\odot$ and $10^{11.5}~{\rm M}_\odot$, ranging from $\pm0.5~{\rm dex}$.
% The stellar masses of more massive halos~($10^{12.5}~{\rm M}_\odot$) do not have a strong dependence on supernova wind energy.
The impact of the supernova wind speed~($\kappa_w$) has a strong mass dependence: halos at $10^{11.5}~{\rm M}_\odot$ have the strongest dependence, ranging from $\pm0.5~{\rm dex}$ at the extreme feedback values with the lower-mass systems~($M_{\rm Halo}\lesssim10^{10.5}~{\rm M}_\odot$) having no dependence~(middle panel of Figure~\ref{fig:stellar_mass_halo_mass}).
% The most massive halos~($10^{12.5}~{\rm M}_\odot$) have a weaker dependence on $\kappa_w$, from $\pm0.2~{\rm dex}$.
% The lower mass systems~($10^{9.5}~{\rm M}_\odot$ and $10^{10.5}~{\rm M}_\odot$), on the other hand, have virtually no dependence on $\kappa_w$.
This mass-dependence of $\kappa_w$ at low halo masses is expected as the supernova wind speeds in the TNG model have an effective floor to prevent suppression of growth in low-mass and high-redshift systems~\citep[see Equation~\ref{eqn:sn2}][]{Pillepich2018a}. 
Below $M_{\rm Halo}\lesssim10^{11}~{\rm M}_\odot$, the variations in $\kappa_w$ therefore do not actually impact the supernova winds.
Finally, the stellar mass at fixed halo mass shows virtually no dependence on the thermal AGN feedback at any halo mass within the halo-to-halo variation~(bottom panel of Figure~\ref{fig:stellar_mass_halo_mass}).
This is consistent with previous results showing that the thermal AGN feedback does not strongly impact the stellar mass of galaxies~\citep{Ni_2023,Rose_2025_CDM_centrals,Garcia_2026}.

Overall, these emulator results represent a novel method for model exploration.
Current methods for quantifying the impact of parameter variations include running a full-box cosmological simulation~\citep[e.g.,][]{Pillepich2018a,Chaikin_2026}, necessitating that the model exploration is done at low resolution.
The mixed resolution makes the interpretation and extrapolation of results from the low resolution into high resolution complicated.
Our method side-steps this issue entirely by allowing the exploration to be done at the target resolution without paying the penalty of running an expansive suite of large boxes.

\subsubsection{Application to Mass-Metallicity Relation}
\label{subsubsec:baryon_scalings}

\begin{figure*}
    \centering
    \includegraphics[width=\linewidth]{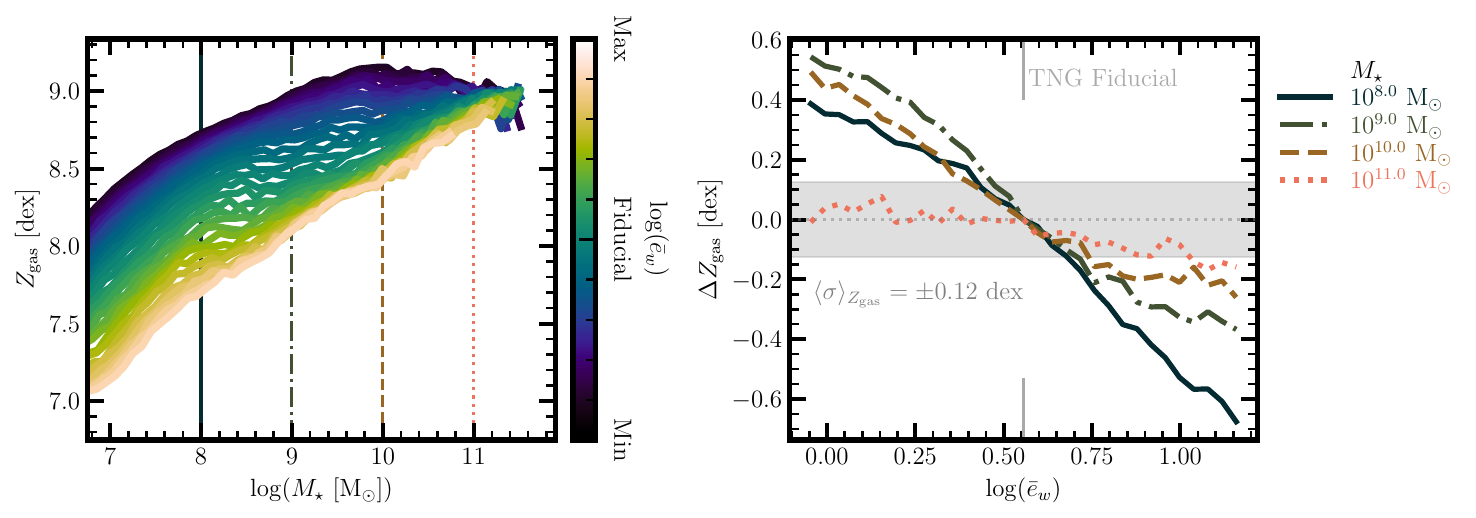}
    \caption{{\bf Response of MZR to Supernova Wind Energy.}
    % Emulation of the median gas-phase metallicity-stellar mass relation as a function of $\log(\bar{e}_w)$.
    {\it Left:} Emulation of the median gas-phase metallicity--stellar mass relation.
    Each line is color-coded according to the emulated supernova feedback strength
    % as a function of $\log(\bar{e}_w)$.~(with the wind speed and thermal AGN feedback parameters shown in Appendix~\ref{appendix:other_scaling_relations}).
    We follow the same emulation scheme as in Figure~\ref{fig:stellar_mass_halo_mass} using $31$ logarithmically spaced physics variation bins.
    {\it Right:} The dependence of MZR in four thin stellar mass bins~($10^8~{\rm M}_\odot$, dark solid line, $10^9~{\rm M}_\odot$, green dot-dashed line; $10^{10}~{\rm M}_\odot$, brown dashed line, and $10^{11}~{\rm M}_\odot$, orange dotted line).
    The shaded region is the average one sigma scatter~($\langle\sigma_{Z_{\rm gas}}\rangle$) in the scaling relation for resolved~($M_\star>10^7$) systems.
    }
    \label{fig:raw_scaling_relations_MZR}
\end{figure*}

To further demonstrate the power of this new emulation framework, we briefly investigate how the MZR depends on variations to the TNG physics.
We highlight the MZR as it is particularly sensitive to variations in the supernova feedback wind energy and because we can compare the results to the body of literature aiming to understand the role of feedback on its properties~\citep[e.g.,][]{Finlator_2008,Dave_2011,Lilly_2013,DeRossi_2015,Torrey_2018,Garcia_2024,Garcia_2024_stellar_metallicities,Garcia_2025_FMR2}.
Of course, this framework can be used to study the feedback dependence of other scaling relations as well---see 
Appendix~\ref{appendix:other_scaling_relations} for some more examples.

We show the median scaling relations from the one-at-a-time physics variations color coded by strength of feedback in the left panel of Figure~\ref{fig:raw_scaling_relations_MZR}~(using the same $31$ one-at-a-time variation scheme as the previous section).
The right panel of Figure~\ref{fig:raw_scaling_relations_MZR} shows the difference from the fiducial physics implementation as a function of $\log(\bar{e}_w)$ in four thin mass bins~(which are also marked in the left panel).
This analysis restricts to systems with $\gtrsim100$ emulated star particles~($M_\star \gtrsim 10^7~{\rm M}_\odot$).  
We also note that, despite the MZR not being amongst the set of calibration scaling relations, the fiducial TNG model's MZR compares very favorably to local~\citep[][see also their Appendix~A]{Carnevale_2026} and high-redshift~\citep{Jain_2026,Khostovan_2026} observations.

The left panel of Figure~\ref{fig:raw_scaling_relations_MZR} shows the scaling of the median MZR with respect to the supernova wind energy. 
Stronger supernova winds tend to produce more metal-poor systems within the TNG model.
This finding is in good agreement with~\cite{Finlator_2008}, who construct a simple analytic model showing that the equilibrium metallicity of a galaxy scales as $Z_{\rm gas}\propto(1+\eta_w)^{-1}$, where $\eta_{w}$ is the mass-loading factor of the winds.
Within the TNG model, increases to $\bar{e}_w$ lead directly to increases in the mass loading factors of the winds~(via Equation~\ref{eqn:mass_loading}).
In more detail, the right-hand panel of Figure~\ref{fig:raw_scaling_relations_MZR} shows that the metallicity of galaxies scales inversely with $\log(\bar{e}_w)$ with some mass dependence: the weakest winds increase the normalization by $0.2$--$0.4~{\rm dex}$ and the strongest winds decrease it by $0.1$--$0.5~{\rm dex}$ for masses $M_\star<10^{11}~{\rm M}_\odot$, relative to fiducial.
Overall, this behavior confirms the basic analytic equilibrium picture where mass loading regulates the gas-phase metallicity~\citep{Finlator_2008}, while highlighting the importance of a fully self-consistent treatment of the ISM present in hydrodynamic simulations.

While there is a roughly monotonic relationship between metallicity and $\log(\bar{e}_w)$ at all masses $M_\star\lesssim10^{11}~{\rm M}_\odot$, there is a weaker scaling with increasing wind energy at the highest masses.
This decreased efficacy is likely due to the increased potential wells in which these systems exist.
There has been a recent debate as to whether the stellar mass of the galaxy or gravitational potential is the causal link to the metal enrichment of galaxies~\citep{Baker_2023_b,Sanchez_Menguiano_2024,Koller_2026}.
The weak scaling of the mass loading factors (by proxy of $\bar{e}_w$ variations) in only the highest-mass bins suggests that the gravitational potential may be more important above a particular mass.\ignorespaces
\footnote{\ignorespaces
This picture is slightly complicated by galaxies at fixed stellar mass occupying more massive halos in stronger feedback scenarios; Figure~\ref{fig:stellar_mass_halo_mass}).
}

It is also worth noting that the shape of the MZR depends on supernova feedback energy, with stronger feedback producing steeper relations.
Moreover, the strongest feedback-energy relations seem to be a strict power-law, whereas the weaker feedback relations have a pronounced turn-over.
One common explanation for the high-mass turnover in the MZR is AGN feedback~\citep[e.g.,][]{Torrey_2019,Sharda_2026}.
The one-parameter feedback variations here imply that the chemical saturation of the high-mass MZR can also be regulated by the efficacy of stellar-driven winds~\citep[see also][]{Lilly_2013,Zahid_2014}.

Overall, these emulated results demonstrate how our framework enables high-resolution, continuous exploration of galaxy formation physics.
Rather than treating subgrid feedback parameters as fixed choices in a single fiducial run, we can map out how individual physical mechanisms impact galaxy scaling relations.
This approach can be extended to develop hydrodynamic-informed semi-analytic models of galaxy evolution~\citep[see, e.g.,][but especially \citeauthor{Perez_2023}~\citeyear{Perez_2023} who use the CAMELS simulations to gain extra information about the impact of feedback variations]{Stringer_2010,Neistein_2012,Mitchell_2022,Omoruyi_2026}.

\section{Discussion}
\label{sec:discussion}

\subsection{Empirical Scaling with Number of Simulations}
\label{appendix:nf_nsims}

% \begin{figure}
%     \centering
%     \includegraphics[width=\linewidth]{figures/appendix_size.pdf}
%     \caption{{\bf Predictions from Normalizing Flow Emulator with Sample Size Variations.}
%     Median scaling relations with variations in the number of simulations in the training set.
%     We vary the samples by downsampling the number of halos in each $0.1~{\rm dex}$ halo mass bin for this plot.
%     }
%     \label{fig:appendix_size}
% \end{figure}

This subsection explores the impact of the training sample size on our normalizing flows emulator as a test of whether or not the  results are converged with the sample of $\sim800$ halos.
To gauge this, we downsample the training set by selecting halos with a roughly uniform distribution in halo mass.
As shown in the top panel of Figure~\ref{fig:halo_mass_distribution}, there are approximately 20--25 halos per $0.1~{\rm dex}$ in halo mass in the full Mass-Varied suite.
% We downsample in three different ways to obtain a roughly continuous distribution of halos in each mass bin.
We subsample halos with three different bin widths: $0.1~{\rm dex}$, $0.25~{\rm dex}$, and $0.5~{\rm dex}$.
We sample between two halos per bin (minimum of $19$ total simulations) to $20$ halos per bin~($710$ total simulations).
We randomly select halos within each mass bin strictly from $10^9\text{--}10^{13}~{\rm M}_\odot$~(omitting the few halos with $M_{\rm Halo}<10^9~{\rm M}_\odot$) until we achieve the desired number.
If a bin has fewer than $20$ halos, we do \textit{not} sample with replacement to reach the desired number, but rather use all of the available halos that are in the bin.
This subsampling method gives us $27$ new training samples that we use to train $27$ new emulators.
We perform the same hyperparameter optimization and train/validation scheme as described in Section~\ref{sec:methods:training} for each emulator at each sample size.

\begin{figure}
    \centering
    \includegraphics[width=\linewidth]{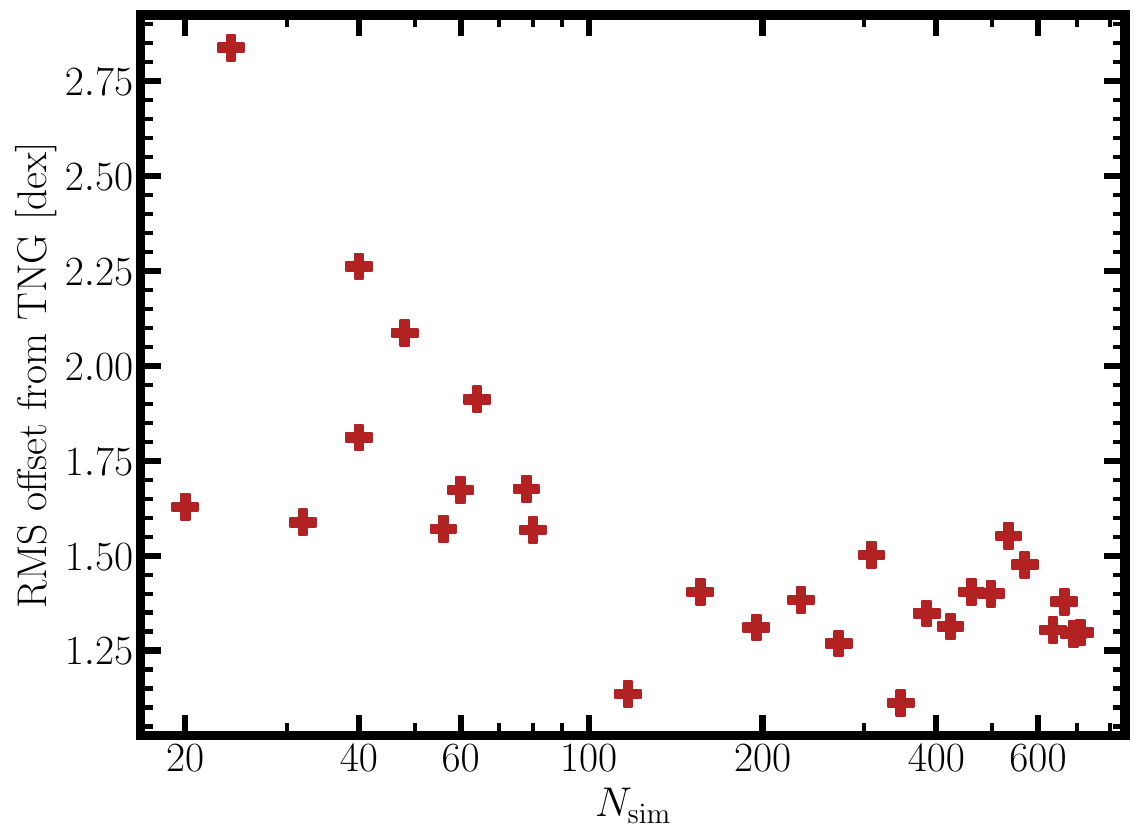}
    \caption{{\bf Empirical Scaling with Number of Simulations.}
    The RMS error with respect to TNG50 relations as a function of number of simulations used to train the emulator.
    We note that this RMS considers all four scaling relations shown in Figure~\ref{fig:dreams_tng_matched}.
    }
    \label{fig:appendix_size2}
\end{figure}

Figure~\ref{fig:appendix_size2} shows the root mean square~(RMS) offset of the median emulated DREAMS relations~(stellar mass--halo mass, gas mass--stellar mass, size-mass, and MZR) to the TNG50 relations as a function of the number of training simulations.
Note that this test uses the fiducial TNG physics parameters for the emulators.
There is a decrease in RMS offset with increasing number of simulations up to $\sim100$ simulations.
After $\sim100$ simulations, there is only minimal improvement in the RMS.
These results suggest that our recovery of the fiducial TNG50 scaling relations is converged with respect to the number of zoom-in simulations we run.
The relatively small number of simulations (compared to the full dataset) is perhaps unsurprising given previous work showing that the bulk galaxy scaling relations of hydrodynamical simulations can be emulated with only a few underlying parameters~\citep[e.g.,][]{Neistein_2012,Mitchell_2022}.

\subsection{Future Extensions of this Approach}
\label{subsec:extensions}

% In this work, we demonstrate the power of systematically constructed zoom-in simulations in the era of machine learning methods.
There are a number of avenues upon which this Mass-Varied zoom-in suite approach can be expanded and improved.
For the purposes of this discussion, we break this down into three categories: (i) more careful considerations of galaxy environment, (ii) extensions beyond global properties of the galaxies, and (iii) the opportunity to apply the framework to alternative dark matter, additional feedback prescriptions, and other numerical parameters of the simulations.

\subsubsection{Environmental Sampling}
\label{subsubsec:applications_and_enhancements}

% As mentioned in Section~\ref{subsubsec:baryon_scalings}, we do not present the cosmology variations in this work.
% One of the main reasons for this is that we are sampling the halo masses from the TNG50 hydrodynamic simulation, which was run using $\Omega_{\rm M}=0.31$ and $\sigma_8=0.8159$.
% The halo mass function itself is sensitive to variations in the cosmology~\citep[e.g.,][]{Lovell_2026}.
% Drawing the halo masses from TNG50 while varying $\Omega_{\rm M}$ is therefore inconsistent.
% In order to more carefully account for these cosmology variations, we would need to either:~(i)~draw halos from volumes run with different cosmologies or~(ii)~learn the dependence of the halo mass function on cosmology.
% The former could easily be achieved using a combination of DMO simulations with varied cosmology and a method by which we can map the DMO halo properties to those of the baryonic halos~\citep[similar to methods employed in, e.g.,][]{Lovell_2022}.
% The latter could be accomplished in a similar manner, but instead with a multi-emulator approach which first makes a prediction for the halo mass function and then draws halo masses consistent with that mass function~\citep[similar to, e.g.,][]{Lovell_2023}.
% Regardless of the methodology, the ability to directly populate the DMO simulations with the properties of the physics varied zoom-in hydrodynamic simulations would provide an extremely powerful tool and is a natural application of this work with the combined hydrodynamic and zoom-in halo approach.

One consideration not fully accounted for in this work is the environment in which the targets reside~(see also Appendix~\ref{appendix:environments}).
With the existing simulations, one could add the environment of the halo as an additional conditioning criteria.
An additional overdensity criteria, similar to, e.g., First Light And Reionisation Epoch Simulations~\citep[FLARES;][]{Vijayan_2020,Lovell2021}, could help alleviate this problem.
One could construct a simulation suite that targets particular masses in particular environments to more fairly sample and emulate the role of environment from just zoom-in simulations.
Moreover, the halo masses sampled in this work do not represent some of the most extreme overdense regions in the observed universe.
For example, in the TNG100 and TNG300 volumes, there exist substantial populations of halos at $10^{14}~{\rm M}_\odot$ and $10^{15}~{\rm M}_\odot$~(indeed, even if TNG50 there are a few $>10^{13}~{\rm M}_\odot$ halos, which we do not emulate).
The required computational effort would be more significant to target halos of this mass at our fiducial DREAMS resolutions.
Nevertheless, extending to these more massive halos represents an interesting area of future exploration, particularly for populating much larger volumes, comparing to stage IV surveys, and generating suites of Local Group analogs.

\subsubsection{Beyond Global Properties}

While this work focuses on integrated galaxy quantities, recent studies have shown that machine learning models can actually learn higher-dimensional representations of these galaxies/halos.
In particular, the DREAMS CDM Milky Way suite has been used to learn 1D dark matter speed distributions~\citep{Lilie_2026}, radial density/circular velocity profiles~(Barry et al., in preparation), and mappings from 2D stellar to 2D dark matter images~\citep{Ou_2026}.
Extending the analysis within the DREAMS Mass-Varied suite to other higher-dimensional quantities that have sensitivities to their input galaxy physics, e.g., metallicity gradients~\citep[][]{Garcia_2023,Garcia_2025_gradientsI,Garcia_2026b,Kewley_2026}, is another natural application of the data products of this suite.
Another potential avenue is investigating galaxy clustering.
Emulating galaxy positions and satellite counts with a point cloud~\citep[like that of][]{Nguyen2024}, could allow for a 3D distribution of systems, which could allow for, e.g., correlation functions.

It is unclear to what extent the results of higher-dimensional representations will scale when including mixed halo masses or if additional simulations would be required.
The success~(or lack thereof) of emulation frameworks for these higher-dimensional summary statistics could be strong constraints on the number of simulations needed for future simulation campaigns.

\subsubsection{Additional Physics and Extension to Numerics Parameters}
\label{subsubsec:dark_sector}

A key goal of the DREAMS collaboration is to jointly constrain the role of dark matter physics and astrophysics on galactic scales.
The DREAMS Mass-Varied suite adds to the set of ``control'' simulations in CDM~\citep[see also Milky Way-mass CDM suite;][]{Rose_2025_CDM_centrals}.
However, the DREAMS framework has already been applied to Warm Dark Matter~(WDM;~e.g.,~\citeauthor{Bode_2001}~\citeyear{Bode_2001}) models for both cosmological volumes and Milky Way-mass halos~\citep[][respectively]{Rose_2024,Rose2025} and demonstrated the ability for machine learning emulators to also learn the impact of dark sector physics on hydrodynamical simulations~\citep[see also;][]{Lin_2024,Nguyen2024,Costanza_2025,Silvestrini_2026,Leisher_2026}.
A natural extension of this framework would be to run halos from the Mass-Varied Suite suite with alternative dark matter microphysics models~(WDM, the Effective Theory of Structure Formation models, \citeauthor{Cyr-Racine_2016}~\citeyear{Cyr-Racine_2016}, self-interacting dark matter, \citeauthor{Spergel_2000}~\citeyear{Spergel_2000}, etc.).
Implementing these alternative dark matter scenarios into the REM Cycle is an obvious application, which will accelerate the DREAMS efforts in understanding the impact of dark matter physics at all scales~\citep[see also COZMIC simulations;][]{An_2025_Cozmic_II,Nadler_2025_Cozmic_I,Nadler_2025_Cozmic_III}.

In addition to varying the dark matter physics, future simulations can extend the number of parameters within the TNG50 model, or be generated with an entirely different galaxy formation model or hydrodynamic solver using the REM Cycle approach. 
It is also worth appreciating that the DREAMS emulation framework can also easily extend to numerical parameters of the models~(mass resolution, force softening lengths, error tolerances, etc.).
Numerical resolution, in particular, is often treated as a nuisance parameter in our simulations and varied only in factors of a few.
Recent work with the PRIYA simulations~\citep{Bird_2023} has shown that multi-fidelity emulators can learn the resolution dependence for the Lyman-$\alpha$ forest.
With a DREAMS zoom-in framework, numerical resolution can be incorporated directly as a Sobol sequence parameter.

\section{Conclusions}
\label{sec:conclusions}

This work introduces the new DREAMS Mass-Varied suite, which includes $790$ zoom-in simulations of halos ranging from $\sim10^{9}\text{--}10^{13.0}~{\rm M}_\odot$ run with the IllustrisTNG galaxy formation model~(illustrated in Figure~\ref{fig:pretty}).
To execute these zoom-in simulations, we use an overhauled version of the DREAMS simulation pipeline: the Running Every Model~(REM) Cycle~(Figure~\ref{fig:pipeline}).

In accordance with previous DREAMS suites, we also make systematic variations to the cosmology and astrophysics.
Specifically, we vary $\Omega_{\rm M}$ and $\sigma_8$ as well as two supernova feedback parameters, $\bar{e}_w$~(the energy normalization of winds) and $\kappa_w$~(the supernova wind speed), and one AGN feedback parameter, $\epsilon_{f,\,{\rm high}}$~(the normalization of thermal feedback).
We use normalizing flow emulators to learn the dependence of the halos on these parameter variations.
The advantage of the normalizing flow is that it is generative; we can sample the latent space conditioned on specific cosmology/physics/halo masses to make predictions for scaling relations one parameter at a time.

Our conclusions are as follows:

\begin{itemize}[leftmargin=10pt]

    \item The normalizing flows emulator is able to reproduce four scaling relations of the TNG50 simulation: the stellar mass--halo mass relation, gas mass--stellar mass relation, size-mass relation, and mass-metallicity relation~(Section~\ref{subsec:reconstruction_of_TNG} and  Figure~\ref{fig:dreams_tng_matched}).
    In particular, the emulator reproduces these relations within $\sim0.25~{\rm dex}$ at virtually all masses~(with a significant portion within $\sim0.1~{\rm dex}$).
    The emulated results also faithfully reproduce the one sigma scatter about the relations~(although, in regions of particularly low resolution, the predictions for the scatter sometimes diverge from the TNG relations).
    % , although there are detailed differences.

    % \item We validate our emulator's ability to faithfully recreate the sampled physics variations by comparing to the TNG calibration boxes~(Section~\ref{subsec:non_fiducial} and Figure~\ref{fig:stellar_mass_function}).
    % We reconstruct the stellar mass functions of these small, low resolution volumes by sampling over their halo mass function.
    % We find that the emulator is able to reasonably reproduce the behavior of the one-at-a-time feedback variations for the supernova feedback as well as models that simultaneously vary two feedback parameters.
    % We note that, since these parameter studies are fundamentally not possible at the resolutions of TNG50, the agreement between the emulated DREAMS sample and the calibration boxes is qualitative.
    % We refer the reader to Appendix A of~\cite{Pillepich2018a} for a deeper discussion of the resolution convergence of the TNG model.

    \item We use our normalizing flows emulator to make predictions for the stellar mass--halo mass relation in a TNG50-like box under alternative feedback scenarios~(Figure~\ref{fig:stellar_mass_halo_mass}).
    This relation is severely impacted by the strength of supernova winds~($\bar{e}_w$) for halo masses $\lesssim10^{11.5}~{\rm M}_\odot$ and moderately by supernova wind speeds at $\gtrsim10^{11.5}~{\rm M}_\odot$ in the TNG model.

    \item We further extend the predictions of the TNG model variations to the stellar mass--gas-phase metallicity relation~(Section~\ref{subsubsec:baryon_scalings} and Figure~\ref{fig:raw_scaling_relations_MZR}; see also Appendix~\ref{appendix:other_scaling_relations} for additional scaling relations). 
    The increased supernova wind energies~(which subsequently scales the mass loading of the winds) of the TNG model lead to qualitatively similar behavior to the equilibrium metallicity models of~\cite{Finlator_2008,Lilly_2013}.
    Moreover, the mass dependence of the impact of increased wind energies suggest that both stellar mass and gravitational potential are important drivers of MZR evolution~\citep[similar to findings from][]{Koller_2026}.
    % We find that the size-mass relation and gas-phase metallicity-mass relation are highly sensitive to supernova wind energy variations, while the gas mass-stellar mass relation and star formation main sequence show only weak trends with $\bar{e}_w$.
    % Moreover, we find that none of the size-mass, mass-metallicity, gas mass-stellar mass, and star formation main sequence relations show strong trends with either supernova wind energies or thermal AGN feedback strength in the TNG model.

    \item Finally, we show the empirical scaling of our normalizing flow emulators with the number of training simulations~(Section~\ref{appendix:nf_nsims} and Figure~\ref{fig:appendix_size2}).
    We find that the RMS difference between the TNG model and our emulator prediction is converged with $\gtrsim100$ simulations.
    This suggests that $790$ simulations is a reasonable sample size for the main comparisons presented here and puts a prior on the number of simulations needed in future DREAMS project efforts.
    % \red{Scaling with number of simulations}

    % \item We detail a notable discrepancy between the black hole masses in the DREAMS and TNG simulations~(Section~\ref{appendix:bh_masses} and Figure~\ref{fig:bh_masses}).
    % We find that the black hole masses in DREAMS are $\sim0.5~{\rm dex}$ less massive at fixed stellar mass than in TNG50.
    % This disagreement is driven by the numerical parameter \verb|DesNumNgbBlackHole|, which sets the accretion radius for the black holes.
    % This value is inadvertently set lower in DREAMS than in TNG50.

    % \item Finally, we discuss potential future extensions and applications of this simulation framework~(Section~\ref{subsec:extensions}).
    % We first note that we do not present the variations with respect to the input cosmology in this work as sampling a fixed halo mass function at varied cosmology presents a counterfactual prediction and discuss ways to potentially alleviate this in the future.
    % We further discuss the potential for including the environment in which the halos live as a conditioning feature of the simulations in the future.
    % We next discuss extensions of this framework beyond just the global properties of the halos/galaxies.
    % We finally consider the potential for including variations to the dark sector to efficiently obtain a systematic understanding of dark matter microphysics across a wide range of halo mass scales.
\end{itemize}

When the TNG50 simulation was released~$\sim10$ years ago, it was unique for its combination of a large volume at high resolution.
It therefore serves as an important measuring stick for all subsequent simulation efforts.
However, the computational burden for such a simulation is substantial; \cite{Nelson_2019_TNG50} quote $130$ million CPUh~(their Table~1).
Performing the detailed parameter studies shown in Figures~\ref{fig:stellar_mass_halo_mass}~and~\ref{fig:raw_scaling_relations_MZR} would therefore not be feasible at this target resolution.
A na\"{\i}ve estimate of resimulating the TNG50 volume at each of the $31$ physics variations we emulate in Figures~\ref{fig:stellar_mass_halo_mass}~and~\ref{fig:raw_scaling_relations_MZR} yields an estimated computational cost of $\sim4+$ billion CPUh.
The necessity of the DREAMS-like approach is clear.
We can sample the TNG model at the TNG50 resolution at a fraction of the computational effort~($\sim13$ MCPUh; bottom panel of Figure~\ref{fig:halo_mass_distribution}), giving us a detailed laboratory for exploration of high-resolution TNG galaxies without the heavy computational burden.
Extending this approach more broadly can potentially usher in an unprecedented scale of exploration of the systematic uncertainties associated with cosmological simulations.

\section*{Data Availability}

The raw data products from the DREAMS Mass-Varied Suite are publicly available for download via Globus via the DREAMS project website~\href{https://dreams-project.readthedocs.io/en/latest/data_access.html}{dreams-project.readthedocs.io}.
In addition, all of the data generation, analysis, and plotting scripts are made publicly available at \href{https://github.com/AlexGarcia623/Mass-Varied-Suite-Intro-Paper}{github.com/AlexGarcia623/Mass-Varied-Suite-Intro-Paper} repository.

\section*{Acknowledgements}

The authors acknowledge Research Computing at The University of Virginia and Max Planck Computing and Data Facility for providing computational resources and technical support that have contributed to the results reported within this publication.
AMG acknowledges Carol, Kate, and Kelly Garcia for help in the design of Figures~\ref{fig:pretty}~and~\ref{fig:pipeline}.
AI tools were used in the ideation and implementation of Figure~\ref{appendix:NF_validation_fig}, small design elements of Figure~\ref{fig:pretty}~and~\ref{fig:pipeline}, as well as minor text/visualization edits throughout the manuscript.
The tools used were Gemini 3 Flash and Claude Sonnet 5.5.
Responsibility for the final manuscript and its contents lies entirely with the authors.

AMG, PT, EF, JK, DR, NA, AB, AP, AF, NK, and ZL acknowledge support from the National Science Foundation under Cooperative Agreement 2421782 and the Simons Foundation grant MPS-AI-00010515 awarded to NSF-Simons AI Institute for Cosmic Origins--CosmicAI, \href{https://www.cosmicai.org/}{https://www.cosmicai.org/}. 
ML is supported by the Simons Investigator in Physics Award and grant SFI-FI-CCA-RESEARCH-00019731 from the Simons Foundation. 

\appendix

\renewcommand{\theequation}{\thesection\arabic{equation}}
\renewcommand{\thefigure}{\thesection\arabic{figure}}
\renewcommand{\thetable}{\thesection\arabic{table}}

\section{Additional Simulation Details}
\label{appendix:additional_sim_information}

\setcounter{equation}{0}
\setcounter{figure}{0} 
\setcounter{table}{0}

\subsection{Targeted versus Simulated Halo Masses}

% \subsection{Realized Halo Masses}
\label{appendix:masses_and_environment}

% \begin{figure}
%     \centering
%     \includegraphics[width=\linewidth]{./figures/mass_matches.pdf}
%     \caption{{\bf Halo Mass Targeted versus Simulation Mass.}
%     Each point shows the Sobol-sequenced target halo mass on the abscissa and the actual simulated mass on the ordinate.
%     The one-to-one line is shown in dashed red.
%     The inset shows the distribution of $\log(M_{\rm Sim}/M_{\rm Target})$, where the dashed red line represents a perfect match between simulated and target mass.
%     }
%     \label{fig:mass_offset}
% \end{figure}

\begin{figure*}
    \centering
    \includegraphics[width=\linewidth]{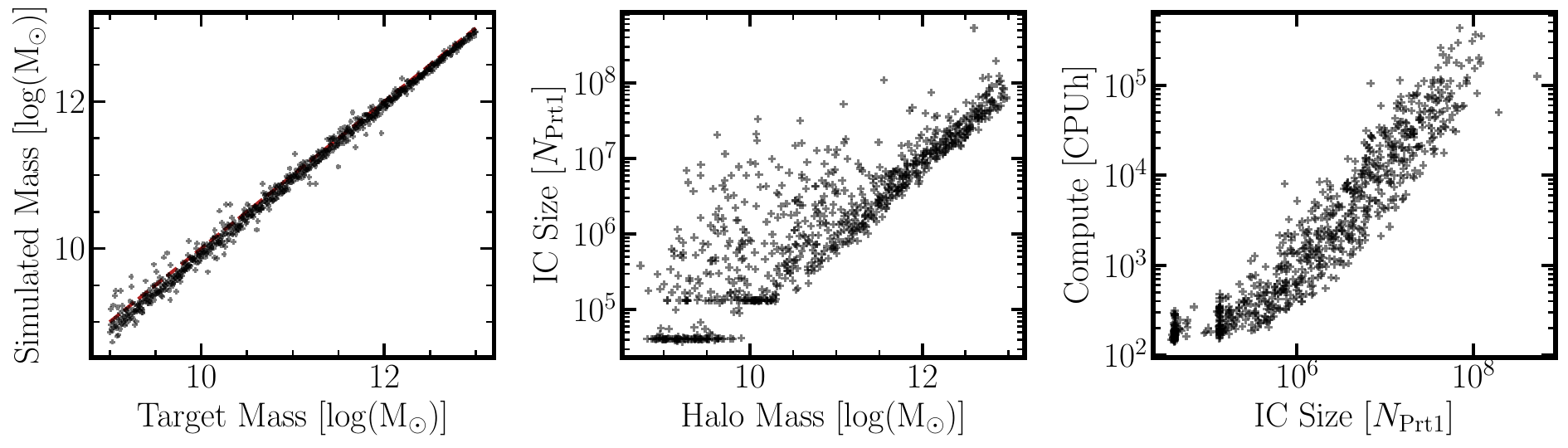}
    \caption{{\bf Summary of Computational Resources and Initial Condition Sizes.}
    {\it Left}: The compute for each of the final hydrodynamic simulations~(measured in CPUh) as a function of the simulated halo mass~(i.e., not the Sobol sequence target).
    The total compute for all of the hydrodynamic simulations is $\sim13.2~{\rm MCPUh}$.
    {\it Center}: Initial Condition~(IC) size as a function of simulation halo mass.
    We measure the IC size as the number of high-resolution~(\texttt{PartType1}) dark matter particles.
    {\it Right}: Combination of previous two panels---computation time as a function of IC size.
    }
    \label{fig:compute_and_ics}
\end{figure*}

As mentioned in Section~\ref{subsec:iterative_zoom_procedure}, the REM Cycle selection procedure by halo mass is imperfect.
The combination of mixed-resolution simulations in the REM Cycle and of DMO and hydrodynamic simulations yields a final halo mass that oftentimes varies from the initial target.
The left panel of Figure~\ref{fig:compute_and_ics} quantifies the extent to which the REM Cycle matches the targeted halo mass.
% There is qualitatively excellent agreement between the simulated halo mass and target halo mass, with some scatter.
% The inset panel of Figure~\ref{fig:mass_offset} shows the ratio of simulated mass to target mass~($\log(M_{\rm Sim}/M_{\rm Target})$).
The pipeline recovers the target halo mass for all simulations within $0.4~{\rm dex}$.
The mass match is biased towards slightly lower halo masses~(median of $-0.06~{\rm dex}$).
This shift towards lower values likely reflects the fact that the halo mass function of our uniform boxes is a negative power-law relation.
As such, within some tolerance of the target mass, there will be more halos with lower masses than higher ones.
%Randomly sampling from this distribution will thus bias one towards slightly lower masses.
Nevertheless, by construction, no halo is more than $\pm0.4~{\rm dex}$~(factor of $\sim2.5$) offset from the target halo mass.

\subsection{IC size and Computation Time}
\label{appendix:ics_and_compute}

The central panel of Figure~\ref{fig:compute_and_ics} shows the initial condition~(IC) size~(measured by the number of high-resolution dark matter particles) as a function of halo mass.
Similar to compute time, there is a roughly monotonic relationship between IC size and halo mass between $\sim10^{10}~{\rm M}_\odot$ to $10^{13}~{\rm M}_\odot$.
Interestingly, there does not seem to be any significant break in this relation above $10^{12}~{\rm M}_\odot$, despite there being a decrease in the zoom target region from $5\times R_{200}$ to $3\times R_{200}$.
At lower masses~($\sim10^{9}\text{--}10^{10}~{\rm M}_\odot$), there is a much wider diversity in the sizes of the ICs, ranging from $\sim3\times10^5$ to $\sim10^7$ particles.
Note that there is an effective floor of $\sim3\times10^5$ particles associated with the minimum region size of $50~{\rm kpc}$.

Finally, the right panel of Figure~\ref{fig:compute_and_ics} shows the compute as a function of IC size.
There is a roughly monotonic relationship between the size of the ICs and the computational cost, corresponding to a factor of $\sim 10$ increase in compute with a factor of $10$ increase in the number of particles.
The relationship flattens at lower IC sizes, likely due to the~(roughly) fixed computational cost of simulating the low-resolution background grid.

\subsection{Halo Environments}
\label{appendix:environments}

% \red{change in plot changes this a bit}

An additional consideration is the environment in which each halo lives.
Recall that the Mass-Varied suite makes no explicit cut on the halo environments.
This appendix compares the environments in which the DREAMS halos live to those in TNG50.
We quantify the environment using the mean overdensity parameter
\begin{equation}
    \label{eqn:overdensity}
    \delta = \frac{\rho_i - \bar{\rho}}{\bar{\rho}} \, ,
\end{equation}
where $\rho_i$ is the average density within $i~{\rm Mpc}$ of the halo center, and $\bar{\rho}$ is the average density within the cosmological box.
We consider the overdensity within $1~{\rm Mpc}$, $2~{\rm Mpc}$, and $5~{\rm Mpc}$ apertures.

\begin{figure}
    \centering
    \includegraphics[width=\linewidth]{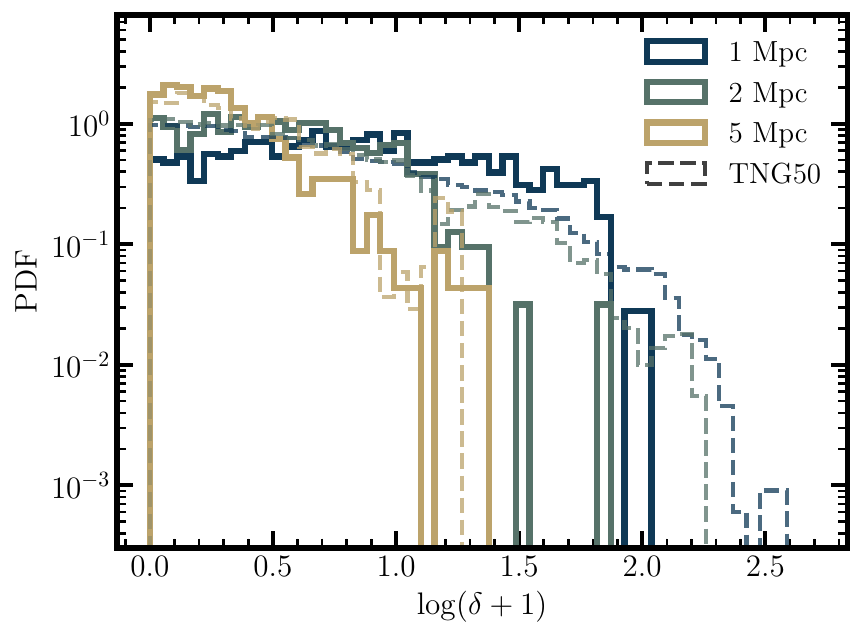}
    \caption{{\bf Environmental Proxy for DREAMS Mass-Varied Suite.}
    Probability density of overdensity values~(Equation~\ref{eqn:overdensity}) sampled across the Mass-Varied suite.
    We compute the average overdensity in radii of $1~{\rm Mpc}$, $2~{\rm Mpc}$, and $5~{\rm Mpc}$ for each simulation set.
    As a point of reference, we also plot the distribution of overdensities on the same physical scales in TNG50 in the dashed lines.
    }
    \label{fig:env_dist}
\end{figure}

Figure~\ref{fig:env_dist} shows the distribution of environments in DREAMS~(solid lines) and TNG50~(dashed lines).
In $1~{\rm Mpc}$ apertures, the DREAMS distribution is in good agreement with TNG50, up to overdensities of $\sim75$, beyond which the DREAMS sample has very few halos.
The agreement is likely just a reflection of the halo mass selection we impose on our sample, while the disagreement at the highest overdensities reflects the lack of very massive~($M_{\rm Halo}>10^{13}~{\rm M}_\odot$) halos in our sample.
In $2~{\rm Mpc}$ apertures, on the other hand, the DREAMS halos tend to live in substantially less-dense environments than TNG50, with only two DREAMS halos having $\delta_2 > 25$.
This $2~{\rm Mpc}$ overdensity disparity may suggest an implicit selection criteria on the halos.
While running the simulations, we occasionally disregarded and resampled ICs that had an unusually large number of particles given the halo mass~(see, e.g., Figure~\ref{fig:compute_and_ics}).
This was done for purely computational efficiency reasons, but could potentially omit halos in busy environments.
Finally, the overdensities in $5~{\rm Mpc}$ apertures again agree fairly well with the TNG50 distribution.
The agreement at $5~{\rm Mpc}$, compared to $2~{\rm Mpc}$, is a reflection that these apertures are significantly larger than the high-resolution region. 
The existence of more-massive halos in these regions therefore does not add any substantial compute time, thus more-overdense regions on these scales are easier to simulate.
% \red{something about $2~{\rm Mpc}$ apertures}

In all, the DREAMS Mass-Varied halos are in comparably overdense regions on $1~{\rm Mpc}$ and $5~{\rm Mpc}$ apertures, but underdense on $2~{\rm Mpc}$ apertures.
Simulating more dense $2~{\rm Mpc}$ regions presents a significant computational challenge, but could be an important feature of further-improved emulators.

\subsection{Low-Resolution Particle Contamination}
\label{appendix:contamination}

\begin{figure}
    \centering
    \includegraphics[width=\linewidth]{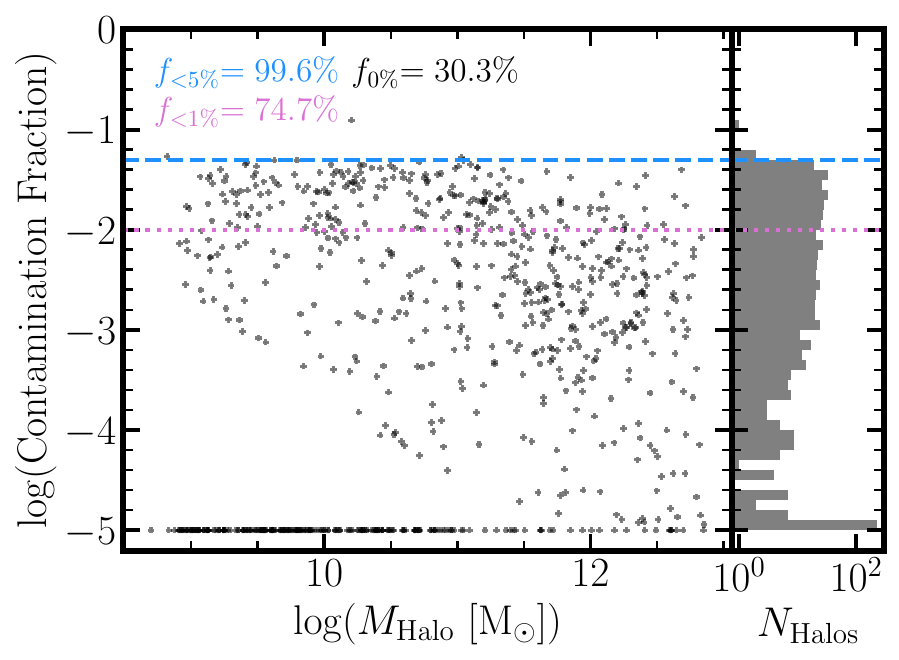}
    \caption{{\bf Low-Resolution Particle Contamination.}
    {\it Left:} 
    Low-mass dark matter particle~(\texttt{PartType2}) contamination in the central {\sc subfind} halos as a function of simulated halo mass.
    {\it Right:}
    Histogram of the number of halos in each contamination bin.
    We measure the contamination as the mass ratio of low-mass particles to the total halo mass of the system.
    The dashed blue line represents a $5\%$ contamination fraction and the dotted purple line represents a $1\%$ contamination fraction.
    We add a floor of $10^{-5}$ for the halos with no low-resolution particles.
    }
    \label{fig:contamination}
\end{figure}

We next quantify the contamination of the dark matter halos.
Contamination here refers to the existence of low-resolution~(\texttt{PartType2}) particles within the friends-of-friends group.
These low-resolution dark matter particles fill the cosmological volume outside the region of interest and can potentially cause systematic impacts on, e.g., the local density of the halos because the particles are more massive then the high-resolution ones~\citep[e.g.,][]{Onorbe_2014}.

% Katz & White 1993, Navarro & White 1994, Tormen, Bouchet, & White 1997, Onorbe et al. 2014.

We define the contamination fraction as the mass fraction of \texttt{PartType2} particles relative to the total mass of the particles bound to subhalo.
Figure~\ref{fig:contamination} shows the mass faction of contaminating particles as a function of halo mass.
All but two of our simulations~($99.6\%$) have contamination less than $5\%$, $74.7\%$ have contamination less than $1\%$, and $30.3\%$ have contamination of $0\%$.
% The minimum contamination floor is slightly higher than other comparable zoom-in simulation efforts~(see, e.g., \red{other simulations}).
These contamination values are not a design choice of the simulation setup and can be improved with future iterations of the REM Cycle implementation.
However, the wide range of contamination offers a unique opportunity to study the impact of resolution on the simulations~\citep[see also discussion in][]{Maion_2026}.

\begin{figure}
    \centering

    \includegraphics[clip,trim={0cm 0cm 12cm 0cm},width=\linewidth]{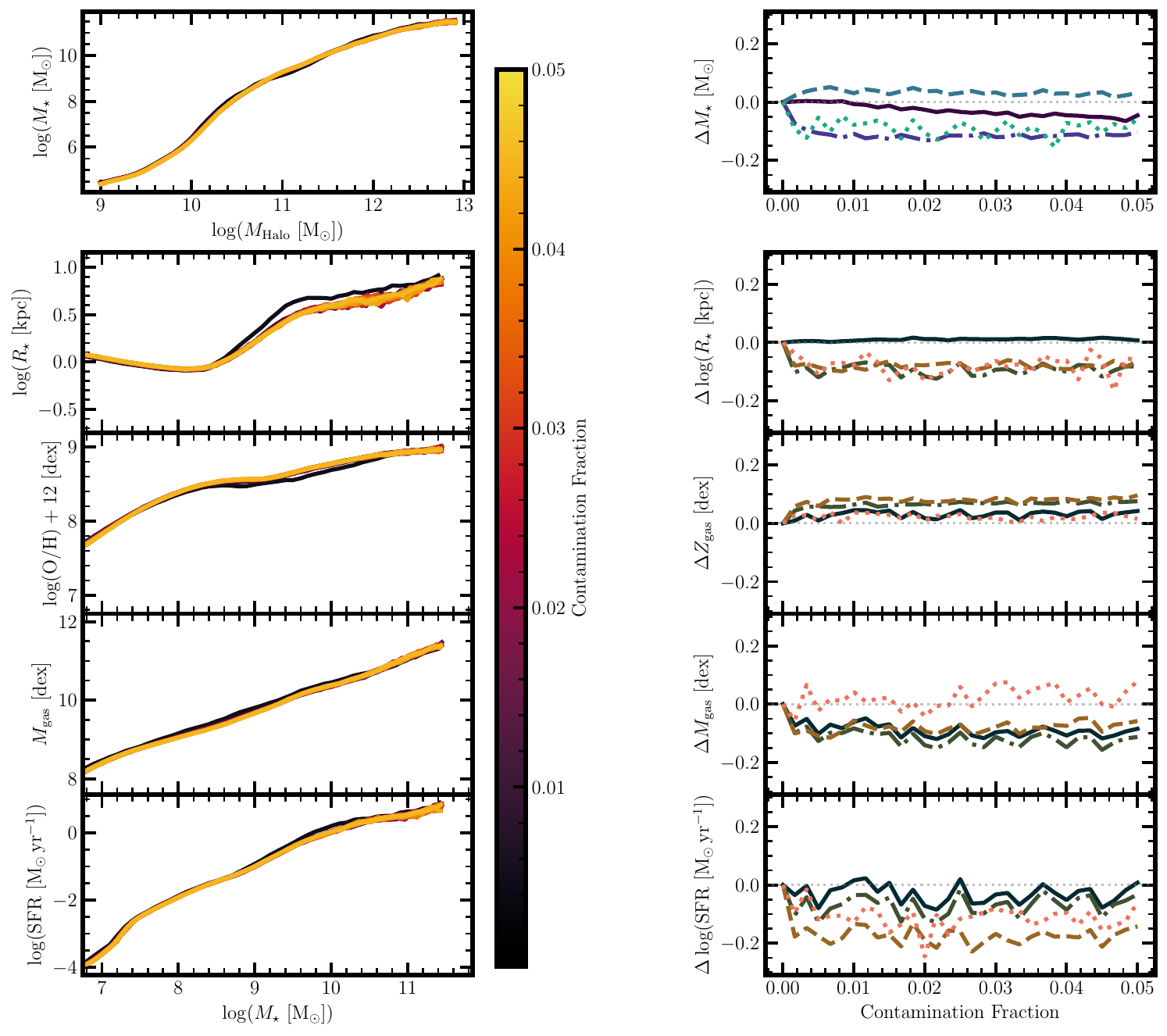}
    \caption{{\bf Average Impact of Low-Resolution Contamination on Quantities of Interest.}
    % \alex{still workshopping exactly what this looks like}
    % {\it Left:} 
    Median relations emulated at different contamination levels for stellar mass--halo mass~(top), size-mass relation~(second row), mass-metallicity relation~(third row), gas mass--stellar mass relation~(fourth row), and star-formation main sequence~(bottom row).
    We assume the fiducial TNG model parameters for each contamination variation.
    % {\it Right:} Change in quantities in fixed halo mass~(top row) or stellar mass~(rest of rows) bins with respect to emulated contamination fractions~(similar to feedback variations in, e.g., Figure~\ref{fig:raw_scaling_relations}).
    }
    \label{fig:appendix_contam}
\end{figure}

Figure~\ref{fig:appendix_contam} shows the median emulated scaling relations~(assuming fiducial TNG parameters) sampled at different contamination levels. We sample $31$ logarithmically spaced bins between $0\%$ contamination to $5\%$ contamination.
Contamination has only very mild impacts on the stellar mass--halo mass relation, gas mass--stellar mass relation, and star formation main sequence~(top and bottom two panels, respectively).
There is a weak dependence on contamination for the metallicity relation, for galaxies with stellar mass $M_\star=10^9$--$10^{10}~{\rm M}_\odot$.  The impact is even stronger for galaxy sizes at a similar mass range.
It is not immediately clear why the presence of low-resolution dark matter leads to differences in the metallicities or sizes, but the subtle perturbations to the inner gravitational potential by massive, low-resolution dark matter particles may alter the central gas concentration, thereby modifying stellar feedback efficiency, outflows (which govern metal retention), and/or the spatial distribution of star formation.
% but may be correlated with the presence of low resolution gas cells in the halo, which may impact, e.g., the accretion flows or recycling in the circum-galacictic medium.

The conclusion here is that low-resolution contamination can play a non-negligible role on the results of the zoom-in simulations~(particularly for galaxy sizes).
It is therefore generally advised that future zoom-in efforts attempt to directly quantify the role of contamination and, if possible, emulate samples consistent with $0\%$ contamination to circumvent its systematic impact.

\subsection{A note on Black Hole Masses in this Suite}
\label{appendix:bh_masses}

\begin{figure}
    \centering
    \includegraphics[width=\linewidth]{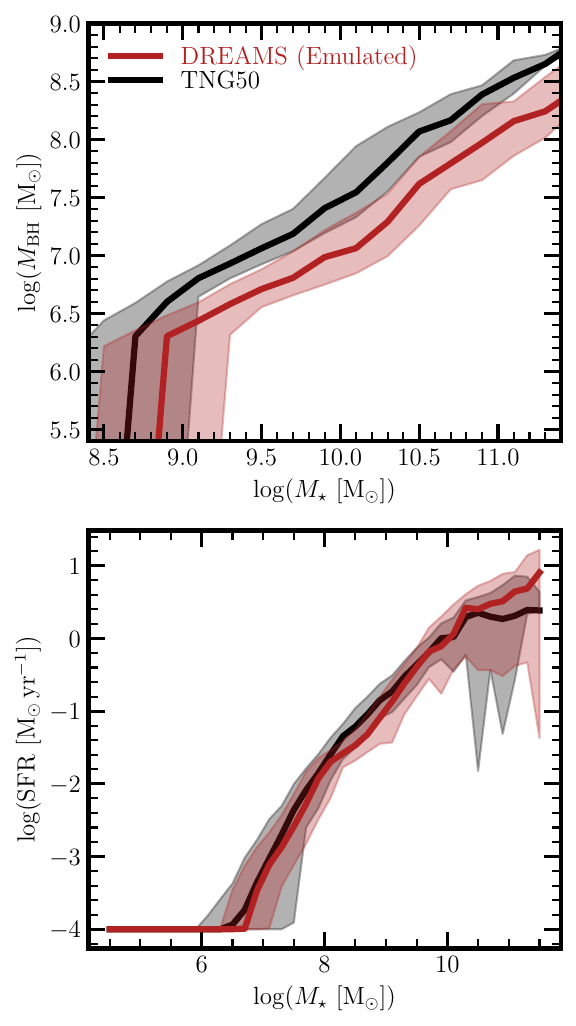}
    \caption{{\bf Black Hole Masses and Star Formation Rates.}
    {\it Top:}
    Black hole masses as a function of stellar mass for the emulated DREAMS sample~(solid red line and shaded region) and TNG50~(dashed black line and shaded region).
    The lines represent the rolling median of the distributions while the shaded regions are the $16{\rm th}$ and $84{\rm th}$ percentiles of the distributions.
    The DREAMS emulation is done at the fiducial TNG physics, yet it disagrees with the TNG50 relation.
    This disagreement arises from an altered parameter file value~(\texttt{DesNumNgbBlackHole}) which is smaller in DREAMS than in TNG50, leading to systematically smaller black hole masses in DREAMS.
    {\it Bottom:}
    Same for star formation rates~(note the different $x$-axis ranges between the two panels).
    The lowered black hole masses tend to produce higher star formation rates in the highest mass bins.
    }
    \label{fig:bh_masses}
\end{figure}

As mentioned in footnote~\ref{footnote:BH_masses}, there is a minor~(and unintentional) inconsistency in the parameter files of the DREAMS simulations presented here and those of the TNG50 simulation.
The TNG model has a parameter associated with the number of nearest neighbors over which the black hole can accrete from.
In the flagship TNG boxes, this value is resolution dependent, with higher-resolution runs having a larger number of neighbors.
Physically, the resolution variations of the parameter can be thought of as the black holes accreting over a similar effective volume; when the resolution increases, so too does the number of neighbors in a fixed volume.
Since the TNG50 run is the highest resolution, this parameter, \texttt{DesNumNgbBlackHole}, is set to a fairly large value of $646$ neighbors.
However, in this suite, we inadvertently adopted a fiducial value of $128$ neighbors.
As a result, the black holes accrete over a factor of $\sim5$ fewer neighbors in the DREAMS suite than their TNG50 counterparts.
Figure~\ref{fig:bh_masses} shows the median black hole mass--stellar mass relation in the TNG50 volume~(black dashed line) and an emulated relation using the fiducial TNG physics parameters using DREAMS~(solid red line).
The shaded region about both lines is the $16{\rm th}\text{--}84{\rm th}$ percentiles of the distributions.

The parameter discrepancy described above leads to a systematically depressed black hole mass at fixed stellar mass by $\sim0.5~{\rm dex}$.
The masses of the black holes have important implications for galaxy quenching.
The kinetic mode AGN feedback, which quenches massive galaxies in the TNG model~\citep{Weinberger2017}, injects energy into the surrounding gas according to
\begin{equation}
    \dot{E}_{\rm kinetic} = \epsilon_{\rm kinetic}  \operatorname{min}\left[\frac{\rho}{0.05\rho_{\rm SF,\,thres}}, 0.2\right]\dot{M}_{\rm BH} c^2~,
\end{equation}
where $\epsilon_{\rm kinetic}$ is a dimensionless scaling, $\rho$ is the gas density, $\rho_{\rm SF,\,thres}$ is the density at which gas turns into stars in the TNG model~($\sim0.1~{\rm cm}^{-3}$), $\dot{M}_{\rm BH}$ is the black hole accretion rate, and $c$ is the speed of light.
The integrated lifetime energy output of the kinetic mode AGN are therefore directly proportional to the total black hole mass.
As such, the black holes in the DREAMS Mass-Varied suite are less effective at quenching galaxies than their TNG50 counterparts.
This is demonstrated in the bottom panel of Figure~\ref{fig:bh_masses}, which shows the star formation main sequence~(SFMS) of our emulated DREAMS sample and TNG50.
At the highest stellar masses~($\gtrsim10^{10}~{\rm M}_\odot$), where the kinetic mode becomes most effective, the DREAMS emulated sample systematically overpredicts the star formation rate of galaxies.

We therefore urge caution in the direct comparison of the black hole masses and star formation rates between the DREAMS Mass-Varied suite and the TNG50 volume.

\section{Normalizing Flows Emulator}
\label{appendix:nf_full_section}

\setcounter{equation}{0}
\setcounter{figure}{0} 
\setcounter{table}{0}

\subsection{Validation on DREAMS Data}
\label{appendix:nf_validation}

\begin{figure*}
    \centering
    \includegraphics[width=0.9\linewidth]{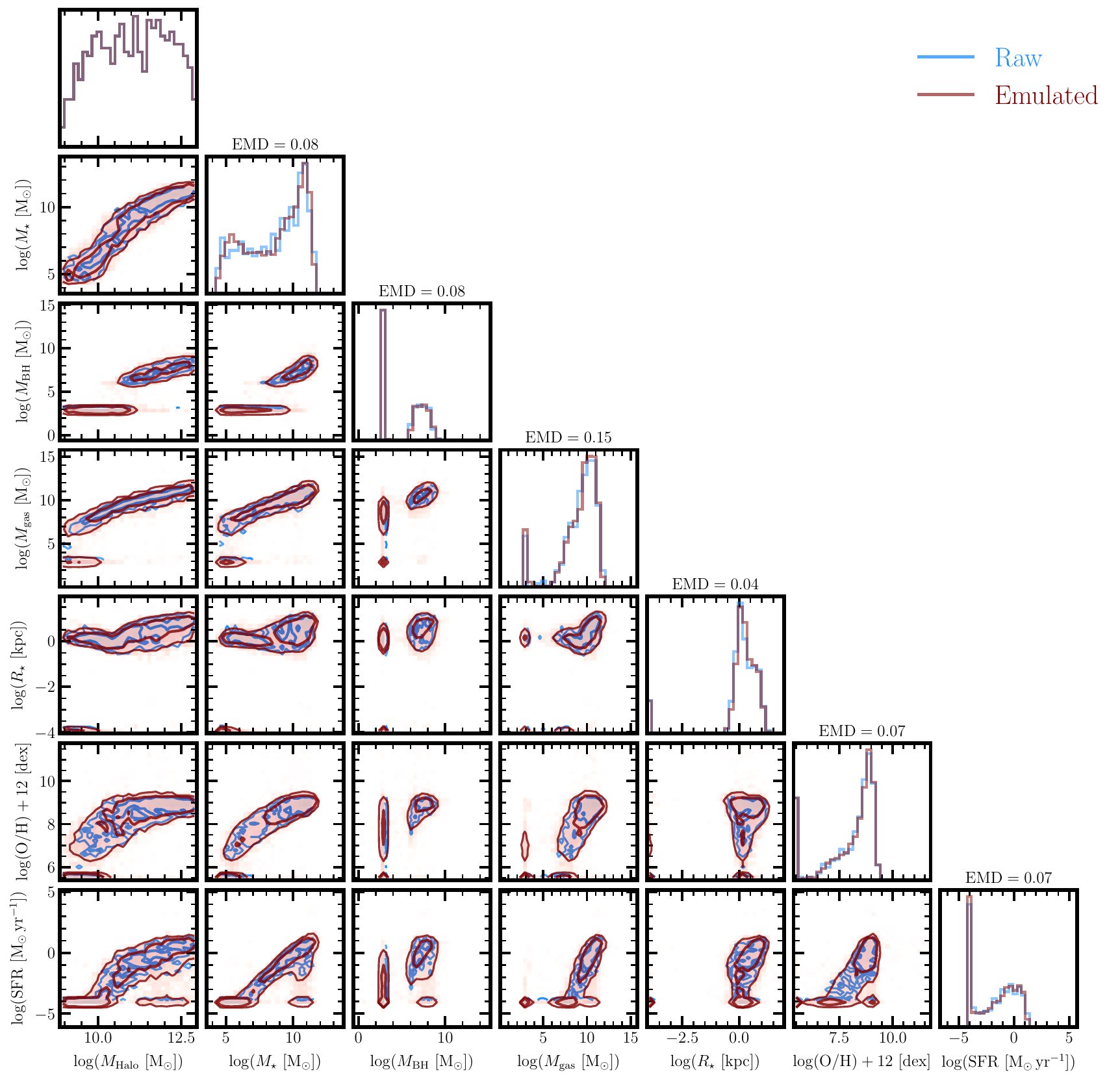}
    \caption{{\bf Normalizing Flows Emulator Validation on DREAMS Data with Parameter Variations.}
    Corner plot showing the distribution of galaxy properties emulated in this work in the raw DREAMS data~(blue) and an emulated distribution~(red).
    The diagonals show probability distributions of the 1D distributions of the galaxy properties.
    The off-diagonal distributions show the 2D scaling relations of each property, with the background histogram being the emulated dataset and the contours showing $68\%$ and $95\%$ coverage for both the raw and emulated distributions.
    The first column, $M_{\rm Halo}$, is an input feature of the model; it is shown here for completeness.
    }
    \label{appendix:NF_validation_fig}
\end{figure*}

This Appendix briefly details the validation of the normalizing flows emulator used throughout this work.  
Figure~\ref{appendix:NF_validation_fig} shows a corner plot of the distributions of simulated and emulated properties considered in the main text.  The first column, halo mass, is not a quantity predicted by the emulators, but we include it here for visualization purposes. 
We generate this plot by sampling the emulator $10^4$ times with draws consistent with the DREAMS physics parameters.
Overall, there is very strong agreement between the raw DREAMS simulations and the emulator predictions. 

In addition, we also quote the Wasserstein distance~\citep[from the {\sc scipy} python package][]{Scipy_2020} along the diagonal of the corner plot.
% As outlined in Section~\ref{sec:methods:evaluation},
The Wasserstein distance represents the total ``energy'' required to transform one distribution into another.
We compare the raw DREAMS probability distribution to that of the emulated distribution.
The Wasserstein distance for the emulated datasets are all $\lesssim 0.1~{\rm dex}$, which is much less than the typical scatter about these scaling relations~(see, e.g., Figures~\ref{fig:stellar_mass_halo_mass}).
Combined with the qualitatively excellent agreement between the 2D distributions in the off-diagonal panels of Figure~\ref{appendix:NF_validation_fig}, we therefore conclude that the normalizing flows emulator faithfully reproduces the DREAMS simulation distribution.

\subsection{Epistemic Uncertainty From Emulator Construction and Sampling}
\label{appendix:nf_epistemic}

\begin{figure}
    \centering
    \includegraphics[width=0.9\linewidth]{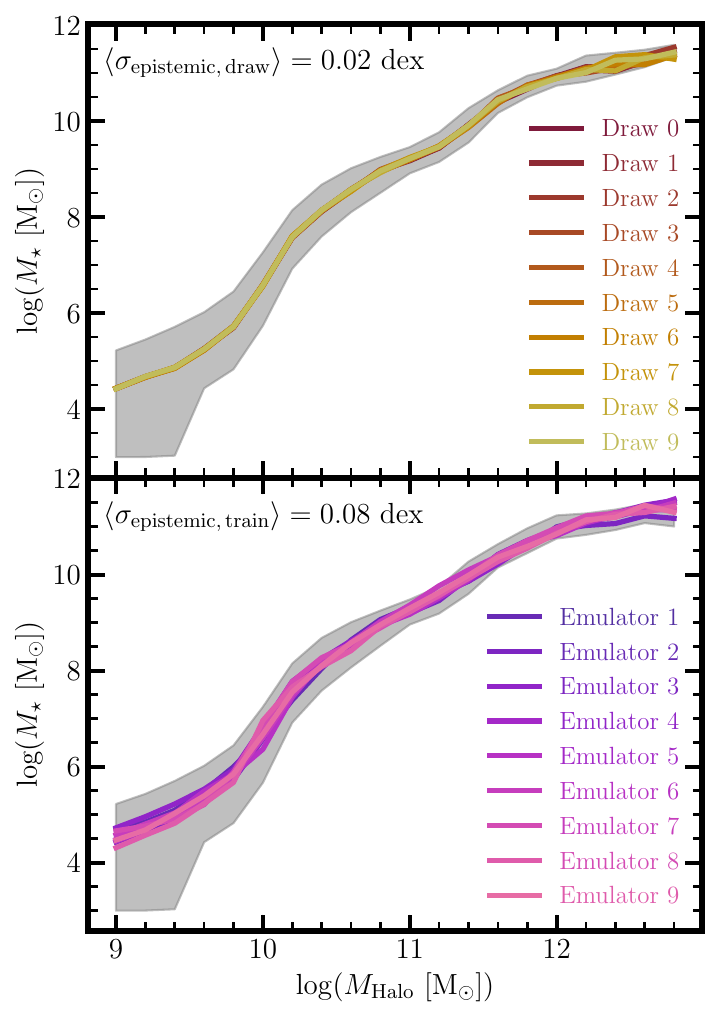}
    \caption{{\bf Epistemic Uncertainty Associated with Emulator Predictions for Stellar Mass--Halo Mass Relation.}
    {\it Top:} Ten different draws from the baseline emulator for the median stellar mass--halo mass relation~(assuming the fiducial TNG physics parameters).
    The background gray distribution is the one sigma scatter as reported in Figure~\ref{fig:dreams_tng_matched}.
    {\it Bottom:} The median stellar mass--halo mass relation from an ensemble of nine individually trained and hyperparameter optimized normalizing flows emulators~(the one labeled Emulator 2 is the fiducial choice of emulator in this work).
    The background gray distribution is the same as in the top panel.
    }
    \label{fig:appendix_epistemic_uncertainty}
\end{figure}

Next, we investigate the sensitivity of the scaling relations explored in the main text to the emulator's epistemic uncertainty. To evaluate the robustness of the results, we first sample the baseline emulator multiple times to test internal variance and then independently train eight additional emulators to assess sensitivity to the training and hyperparameter optimization process.

Figure~\ref{fig:appendix_epistemic_uncertainty} shows the results of these two tests.
The top panel shows the median stellar mass--halo mass relation from a sample of 10 draws of the fiducial emulator.
We note that each of these draws represents its own unique draw of the TNG50 halo masses and is fixed at the fiducial cosmology and astrophysics values.
There is good agreement, especially at masses~$M_{\rm Halo}\lesssim10^{12}~{\rm M}_\odot$.
% At the higher masses, there is wider variation from the emulators, which is comparable to the one sigma scatter from Figure~\ref{fig:dreams_tng_matched}.
% This mass range is more sparsely sampled in the TNG50 volume~(e.g., Figure~\ref{fig:halo_mass_distribution}), so it makes sense that the variation in draws from the emulator is more comparable to the intrinsic galaxy-to-galaxy scatter than the more well-sampled low-mass systems.
We quantify this with the value $\langle\sigma_{\rm epistemic,\,draw}\rangle$, the difference between the $84{\rm th}$ and $16{\rm th}$ percentiles.
The average epistemic uncertainty due to the random draws from our emulators is $0.02~{\rm dex}$.
In terms of the variation in the aleatoric one sigma scatter, we also find good agreement between the different draws, with a maximum average one sigma scatter of $0.532~{\rm dex}$ and minimum of $0.520~{\rm dex}$.

The bottom panel of Figure~\ref{fig:appendix_epistemic_uncertainty} shows the median stellar mass--halo mass relation from a series of nine independently trained emulators.
Each individual emulator undergoes its own hyperparameter optimization with {\sc optuna}~(see Section~\ref{sec:methods:emulator} for details) and has its own unique train/validation split.
This test therefore quantifies the impact of the hyperparameter optimization process and detailed data split.
The emulator used in the majority of this work is labeled as Emulator~2; it is selected as the baseline example for its lowest validation loss.
There is reasonable agreement in the predictions of the independently trained emulators.
We again quantify the agreement with $\langle\sigma_{\rm epistemic,\,train}\rangle$~(analogous to $\langle\sigma_{\rm epistemic,\,draw}\rangle$ above) and find that the average epistemic uncertainty associated with the hyperparameter and training process is $0.08~{\rm dex}$.
This is a few times larger than the epistemic uncertainty associated with the random draws from the emulator, but still a factor of $\sim6$ less than the average one sigma scatter about the stellar mass halo mass relation.
Similarly, we find that the average predicted one sigma scatter is more impacted by the choice of emulators, ranging from a maximum of $0.61~{\rm dex}$ to a minimum of $0.45~{\rm dex}$.

While not explicitly shown in Figure~\ref{fig:appendix_epistemic_uncertainty}, we find comparable levels of epistemic uncertainties for the other scaling relations.
For the gas mass--stellar mass relation, $\langle\sigma_{\rm epistemic,\,draw}\rangle=0.03~{\rm dex}$ and $\langle\sigma_{\rm epistemic,\,train}\rangle=0.12~{\rm dex}$, both substantially lower than the $0.97~{\rm dex}$ aleatoric uncertainties.
For the size-mass relation, $\langle\sigma_{\rm epistemic,\,draw}\rangle=0.01~{\rm dex}$ and $\langle\sigma_{\rm epistemic,\,train}\rangle=0.09~{\rm dex}$.
For the mass-metallicity relation, $\langle\sigma_{\rm epistemic,\,draw}\rangle=0.01~{\rm dex}$ and $\langle\sigma_{\rm epistemic,\,train}\rangle=0.08~{\rm dex}$.
For the star-formation main sequence, we find $\langle\sigma_{\rm epistemic,\,draw}\rangle=0.02~{\rm dex}$ and $\langle\sigma_{\rm epistemic,\,train}\rangle=0.07~{\rm dex}$.

For each of these relations, the aleatoric uncertainty is substantially larger than the epistemic uncertainties.
We therefore conclude that the main results of this paper are qualitatively not impacted by the sampling epistemic uncertainty and hyperparameter optimization epistemic uncertainty.

\subsection{Sensitivity to Adopted Floor Values}
\label{appendix:nf_floor}

As mentioned in Section~\ref{sec:methods:training}, some of the quantities of interest in this work are effectively ``zero'' values.
A prime example is a dark matter halo with no stellar mass.
This system would consequently have $M_\star=0.0~{\rm M}_\odot$ and an ill-defined stellar half-mass radius.
It is also possible that a system has no gas mass~(whether this be numerical stripping, environmental stripping, AGN feedback quenching the galaxy, etc.) and therefore $M_{\rm gas}=0.0~{\rm M}_\odot$, ${\rm SFR}=0.0~{\rm M}_\odot\,{\rm yr}^{-1}$, and an ill-posed gas-phase metallicity.
These systems with zero values could potentially be resolution dependent~(especially in the low-mass regimes) and are not where we expect the TNG model to be well-calibrated for making physical predictions of observed galaxies.
Nevertheless, regardless of their physical veracity, these systems exist within the TNG50 volume.
As the spirit of this work is to demonstrate that we can recreate the sampling of these large volumes with only zoom-in simulations, we aim to reproduce such systems with the emulator.
One simplifying assumption we make for both TNG and the raw DREAMS data is what to assign for systems with these zero values.
This Appendix details the choices made and investigates the dependence of the core results on these assumptions.

\begin{figure}
    \centering
    \includegraphics[width=\linewidth]{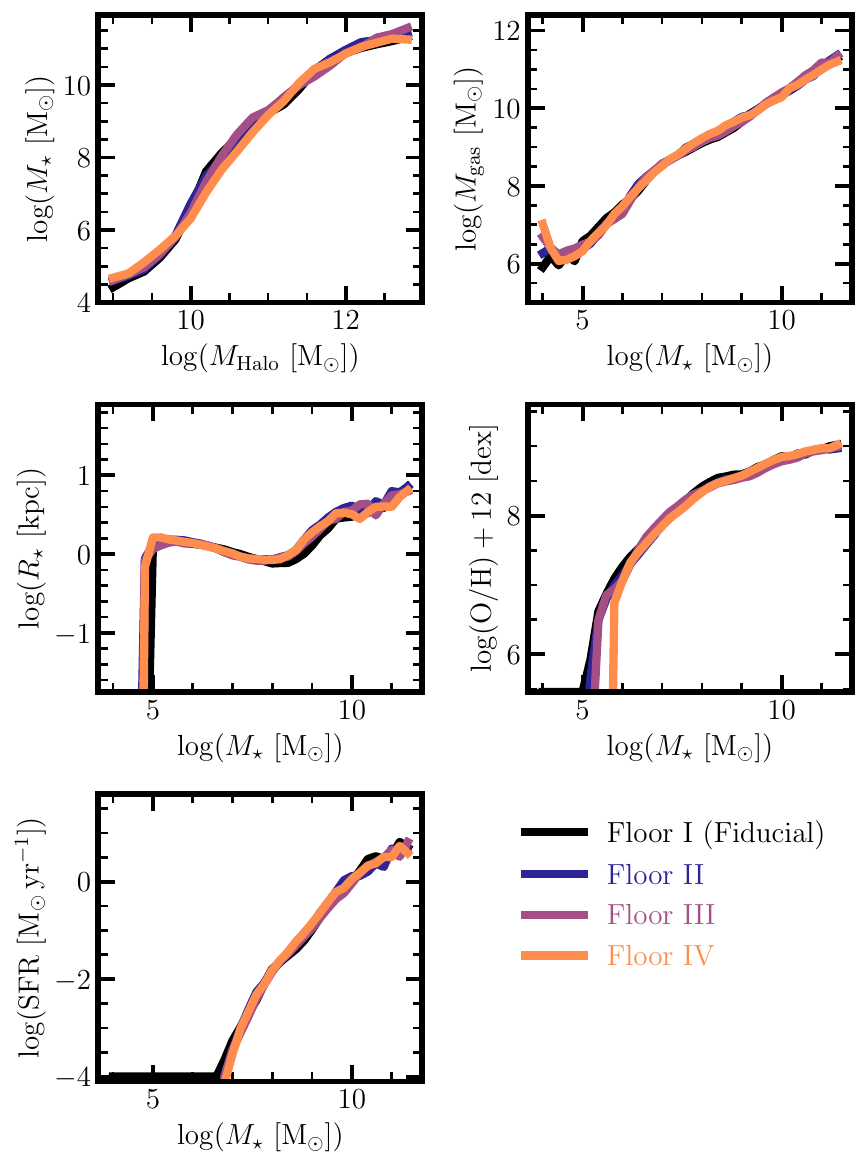}
    \caption{{\bf Sensitivity to Adopted Floor Values.}
    Four trained emulators with variations to the minimum values associated with each property of the galaxy.
    See Table~\ref{tab:floors} for definitions.
    }
    \label{fig:appendix_floor}
\end{figure}

Figure~\ref{fig:appendix_floor} shows the median scaling relations for four different choices of a minimum floor~(analogous to Figure~\ref{fig:dreams_tng_matched}).
The four different floors are listed in Table~\ref{tab:floors}.
For each choice, we retrain and hyperparameter optimize a separate emulator, to allow for maximum flexibility.
There is very little difference in the median scaling relations when changing the floor values.
In particular, the variation between the different choices is comparable to the epistemic uncertainty associated with re-optimizing the model for the stellar mass--halo mass relation~($0.08~{\rm dex}$) and for the gas mass--stellar mass relation~($0.05~{\rm dex}$).
For the size mass, MZR, and SFMS, the variations are $0.31~{\rm dex}$, $0.50~{\rm dex}$, and $0.87~{\rm dex}$, respectively.
These raw variations are significantly larger than the $\langle\sigma_{\rm epistemic,\,train}\rangle$ values on their face.
However, virtually all of the variation is from the lowest stellar mass bins where the floor is most prominent.
Removing the bins where the median is the floor value we instead obtain values of $0.03~{\rm dex}$, $0.02~{\rm dex}$, and $0.05~{\rm dex}$.
This suggests that reasonable floor values are better than arbitrarily low floor values.

\begin{table}
    \centering
    \begin{tabular}{lllll}
        \toprule
        Quantity  & {\bf Floor I} & {\bf II} & {\bf III} & {\bf IV} \\\midrule
        
        $M_\star~[{\rm M}_\odot]$     & $10^3$    & $10^2$    & $10^{0}$  & $10^{-1}$  \\
        $M_{\rm gas}~[{\rm M}_\odot]$ & $10^4$    & $10^2$    & $10^{0}$  & $10^{-1}$  \\
        $R_{\star}~[{\rm kpc}]$       & $10^{-4}$ & $10^{-5}$ & $10^{-8}$ & $10^{-11}$  \\
        ${\rm SFR}~[{\rm M}_\odot\,{\rm yr}^{-1}]$ & $10^{-4}$ & $10^{-5}$ & $10^{-8}$ & $10^{-11}$  \\
        $\log({\rm O/H})+12~[{\rm dex}]$ & $5.5$ & $4.5$ & $2.5$ & $-1.5$  \\
        \bottomrule
    \end{tabular}
    \caption{{\bf Adopted Floor Values.}
    Choices for the minimum values fed into the emulators.
    The column ``Floor I'' represents the fiducial choice made in the main text, while Floor II, III, and IV are variations we present in Appendix~\ref{appendix:nf_floor} and show in Figure~\ref{fig:appendix_floor}.
    }
    \label{tab:floors}
\end{table}

\subsection{Recovery of Non-Fiducial TNG Model}
\label{subsec:non_fiducial}

As a test of non-fiducial TNG physics, we also employ seven of the TNG calibration boxes~\citep{Pillepich2018a}.
These are smaller~$(25\,h^{-1}\,{\rm Mpc})^{3}$ boxes run at lower resolution~(dark matter resolution of $6\times10^6~h^{-1}~{\rm M}_\odot$), which were used to calibrate the TNG model.
Because the resolution of the simulations is known to impact the results of the TNG model~\citep[see, e.g., Figure A2 of][]{Pillepich2018a}, the comparisons we make with the calibration boxes are therefore more qualitative in nature.
We use {\tt L25n512TNG\_0000}, which is the fiducial model at this lower resolution, {\tt L25n512TNG\_0401}, which has $\bar{e}_w$ increased by a factor of two, {\tt L25n512TNG\_0402}, which has $\bar{e}_w$ decreased by a factor of two, {\tt L25n512TNG\_0501}, which has $\kappa_w$ increased by a factor of two, {\tt L25n512TNG\_0502}, which has $\kappa_w$ decreased by a factor of two, {\tt L25n512TNG\_0503}, which has $\kappa_w$ increased by a factor of two and $\bar{e}_w$ decreased by a factor of four, and finally {\tt L25n512TNG\_0504}, which has $\kappa_w$ decreased by a factor of two and $\bar{e}_w$ increased by a factor of four.
These represent one parameter tests of the extrema of the supernova wind speeds and energies as well as a dual parameter test of the supernova feedback simultaneously.

% # 0401    stronger winds
% # 0402    weaker winds
% # 0403    even stronger winds
% # 0501    faster winds
% # 0502    slower winds
% # 0503    faster winds with fixed loading
% # 0504    slower winds with fixed loading

\begin{figure*}
    \centering
    \includegraphics[width=0.9\linewidth]{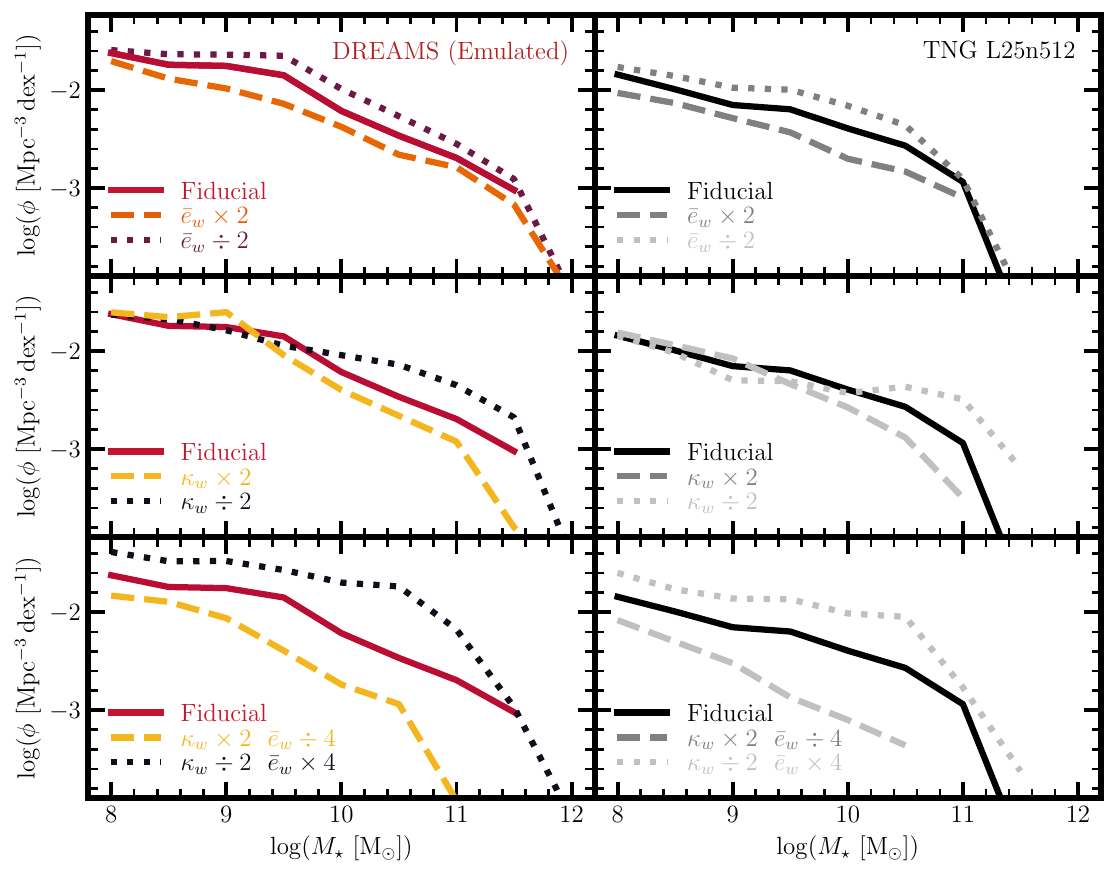}
    \caption{{\bf Comparison of TNG Calibration Boxes and Emulated DREAMS Stellar Mass Functions.}
    Comparison of the stellar mass function with supernova wind energy variations~(top row), wind speed variations~(middle row), and combined wind energy and speed variations~(bottom row) between the emulated DREAMS sample~(left column) and the TNG calibration boxes~(right column;~\citeauthor{Pillepich2018a}~\citeyear{Pillepich2018a}).
    Note that the calibration L25n512 boxes are run at a lower resolution than the DREAMS simulations and TNG50.
    The absolute normalization of the stellar mass function is therefore expected to be different~(see, e.g., Figure A2 of~\protect\citeauthor{Pillepich2018a}~\citeyear{Pillepich2018a}) and we caution against a direct comparison.
    Rather, here we emphasize the qualitative aspects of the different stellar mass functions.
    }
    \label{fig:stellar_mass_function}
\end{figure*}

% In addition to validating the emulators at the location of the fiducial TNG physics, we do an additional test of the emulators with physics variations of the TNG model.
% In order to make these comparisons, we use the TNG calibration boxes presented in~\cite{Pillepich2018a}.
% As mentioned in Section~\ref{sec:tng50}, we make specific use of two boxes that represent the midpoints of our $\bar{e}_w$ variations, two boxes that represent the extrema of $\kappa_w$ variations, and two boxes that combined parameter variations of both $\bar{e}_w$ and $\kappa_w$~(in addition to the calibration box run using the fiducial model at the same resolution).

To best connect with the results presented in~\cite{Pillepich2018a}, we validate the physics variations using the stellar mass function.
We are able to construct a stellar mass function self-consistently using only the zoom-in simulations since we are taking the halo mass function from the full-box simulation~(in this case the \texttt{L25n512} boxes).
We therefore sample the halo masses from the $(25~h^{-1}\,{\rm Mpc})^3$ calibration boxes between $10^9$--$10^{13}~{\rm M}_\odot$~(leaving us with a total of $31,295$ halos).
We compute all stellar mass functions in stellar mass bins of $0.5~{\rm dex}$.
We caution against too strict an interpretation of the normalization of the stellar mass functions as the TNG calibration boxes are run at lower resolution than the DREAMS simulations~\citep[see][their Figure A2 for detailed resolution convergence of the model]{Pillepich2018a}.

Figure~\ref{fig:stellar_mass_function} shows the stellar mass functions from the DREAMS emulated physics variations~(left) and TNG calibration boxes~(right).
The top row of Figure~\ref{fig:stellar_mass_function} shows the variations with respect to the supernova wind energy with the dashed lines being stronger winds and the dotted lines being weaker winds~(each by a factor of two).
There is qualitatively good agreement between the stellar mass functions of DREAMS and the TNG calibration boxes.
The stronger winds tend to decrease the number density of galaxies at fixed stellar mass, whereas the weaker winds increase the number density.
The enhancement/decrease in the number density of galaxies is approximately~$\sim0.25~{\rm dex}$ at all masses $M_\star \lesssim 10^{11.5}~{\rm M}_\odot$ in both the TNG calibration boxes and the emulated DREAMS samples.
At $M_\star\sim10^{11.5}~{\rm M}_\odot$, the three physics variations appear to converge and decrease sharply in both models~(although this happens at slightly lower masses in the calibration boxes; see previous caveats about resolution convergence of the TNG model).

The second row of Figure~\ref{fig:stellar_mass_function} shows the feedback variations of the supernova wind speeds, with the dashed lines being faster winds and the dotted lines being slower winds.
For low-mass systems~($M_\star \lesssim 10^9~{\rm M}_\odot$), there is not a large difference between the models in either DREAMS or the TNG calibration boxes.
This is due to the minimum wind floor in the TNG model, which has a mass scaling with it.
In systems with masses larger than that corresponding to the minimum wind floor, however, the stronger winds tend to have fewer galaxies at fixed stellar mass than their weaker wind counterparts.

Finally, the bottom row of Figure~\ref{fig:stellar_mass_function} shows the so-called ``fixed loading'' variations of TNG.\ignorespaces
\footnote{\ignorespaces
These runs are called ``fixed loading'' as the mass loading factors in TNG scale as $\eta\propto v_w^{-2}e_w$, where $v_w$ is the wind speed~(proportional to $\kappa_w$) and $e_w$ is the wind energy~(proportional to~$\bar{e}_w$).
The mass loading factors are therefore fixed with variations of factors of two in wind speeds and factors of four in the wind energies.
}
These fixed loading variations represent a more difficult test of the emulators as they need to capture the full covariance associated with both the supernova wind speed and energy variations.
Nevertheless, we find qualitatively good agreement between the feedback variations in the TNG calibration boxes and the emulated DREAMS sample.
The fast, weak winds tend to dramatically suppress the number density of galaxies at fixed stellar mass at all masses.
On the other hand, there is an enhancement of galaxies with the slow, strong winds.

In all, the emulator is able to capture the sampled astrophysics variations of the TNG model.
While there are quantitative differences in these stellar mass functions, it is worth appreciating that the general understanding gained in doing the calibration boxes of TNG is preserved using a DREAMS-like approach.
We further emphasize that the physics variations chosen here are the most stringent possible tests of the emulator to learn the behavior of the model at the edge of the prior distribution.
The ``fixed loading'' variations, in particular, exist in the most extreme corners of the sampled supernova parameters, yet the emulator is able to reproduce these feedback variations.

\section{Supplementary Figures}
\label{appendix:other_scaling_relations}

\setcounter{equation}{0}
\setcounter{figure}{0} 
\setcounter{table}{0}

For completeness, this appendix provides supplementary figures, similar to Figures~\ref{fig:stellar_mass_halo_mass} and \ref{fig:raw_scaling_relations_MZR}, that further explore the dependence of the different scaling relations on the varied astrophysical parameters of the model.
For ease of presentation, we don't discuss the detailed physics driving each relation and parameter combination in as much depth as Section~\ref{subsubsec:baryon_scalings}.
However, future efforts with a DREAMS-like approach could easily characterize these~(or any other) scaling relations to better understand the model sensitivity.
%two equivalent versions of Figure~\ref{fig:raw_scaling_relations} for the supernova wind speed variations~(Figure~\ref{fig:sn2_appendix}) and thermal AGN variations~(Figure~\ref{fig:agn_appendix}).
%We briefly go through each of the scaling relations and their dependence on both the supernova wind speeds and thermal AGN feedback.

\begin{figure*}
    \centering
    \includegraphics[width=0.9\linewidth]{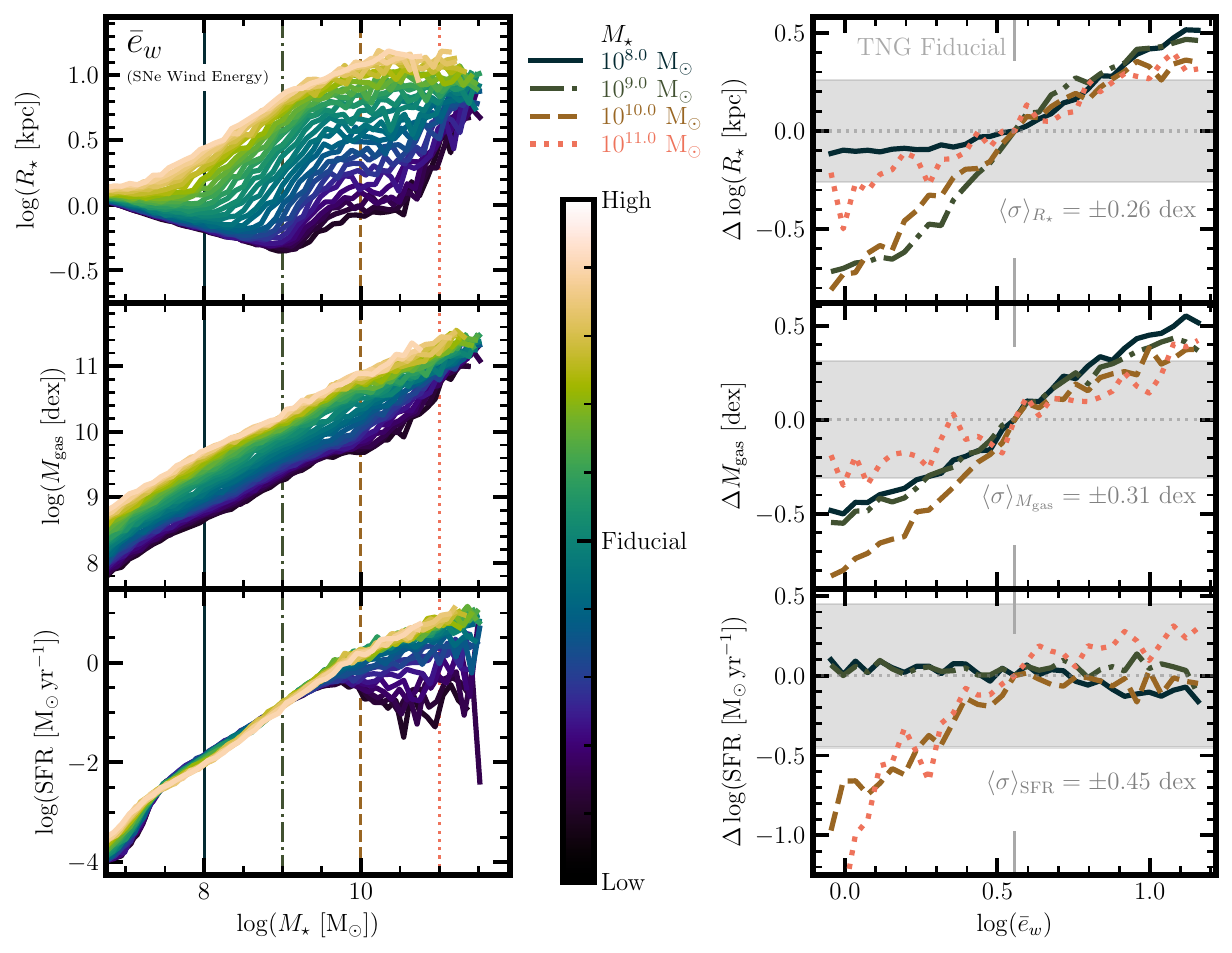}
    \caption{{\bf Astrophysics Scaling of Several Baryon Scaling Relations from TNG50.}
    Emulation of the median: (i)~stellar size-mass relation (top row), (ii)~gas mass--stellar mass relation (second row), and (iii)~star formation main sequence~(bottom row).
    {\it Left:} Each panel shows how the median relation varies with respect to the supernova wind energy.
    We follow the same emulation scheme as in Figure~\ref{fig:stellar_mass_halo_mass} using $31$ logarithmically spaced physics variation bins.
    {\it Right:} Each panel shows the dependence of the relation in four thin stellar mass bins~($10^8~{\rm M}_\odot$, dark solid line, $10^9~{\rm M}_\odot$, green dot-dashed line; $10^{10}~{\rm M}_\odot$, brown dashed line, and $10^{11}~{\rm M}_\odot$, orange dotted line).
    The shaded region is the one sigma scatter in the scaling relation for resolved~($M_\star>10^7$) systems.
    % (which is why these values are different than those of Figure~\ref{fig:dreams_tng_matched}).
    }
    \label{fig:raw_scaling_relations}
\end{figure*}

\begin{figure*}
    \centering
    \includegraphics[width=\linewidth]{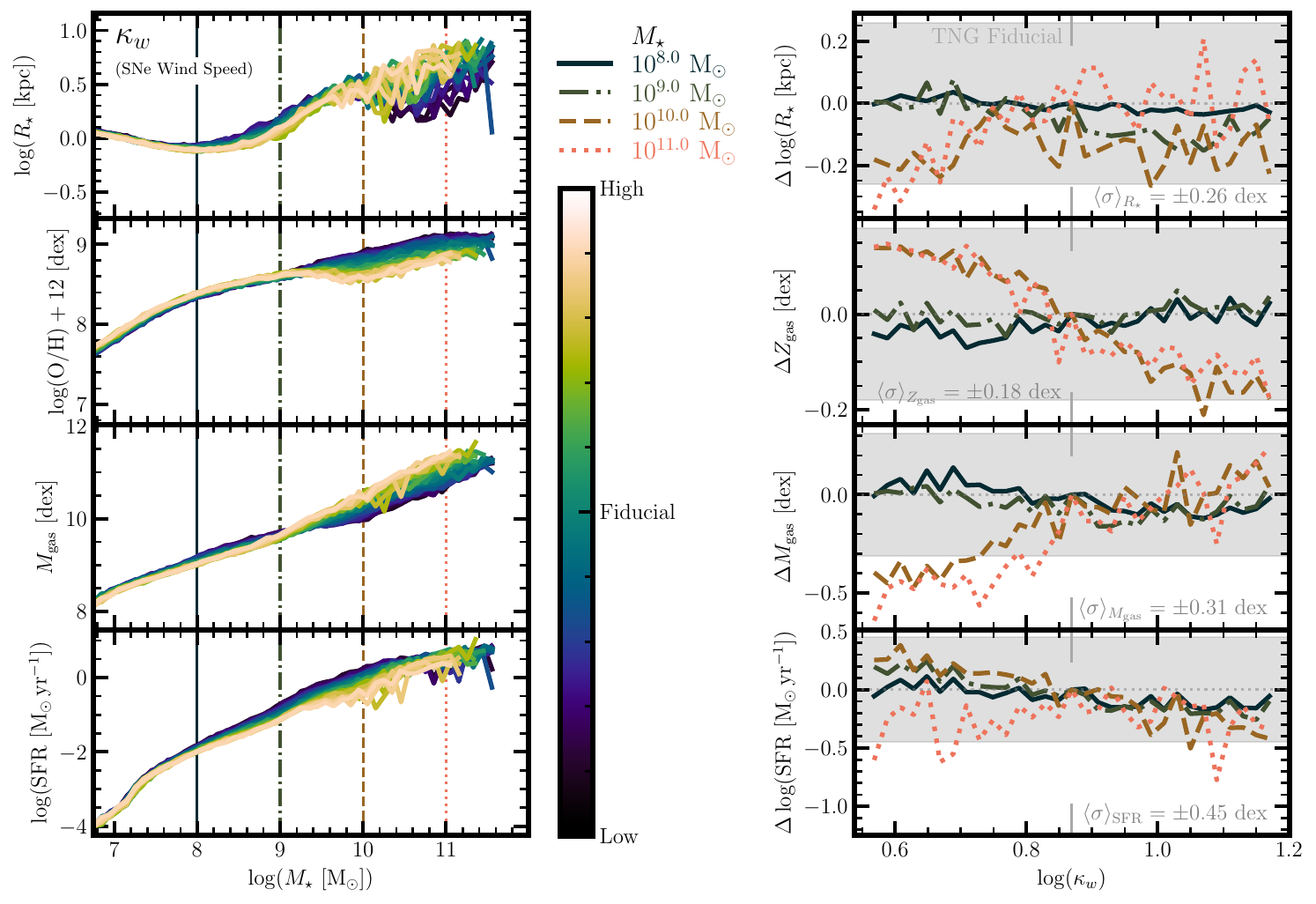}
    \caption{{\bf Same as Figure~\ref{fig:raw_scaling_relations}, but for supernova wind speed variations.}
    We note that this now includes the MZR in the second row.
    }
    \label{fig:sn2_appendix}
\end{figure*}

\begin{figure*}
    \centering
    \includegraphics[width=\linewidth]{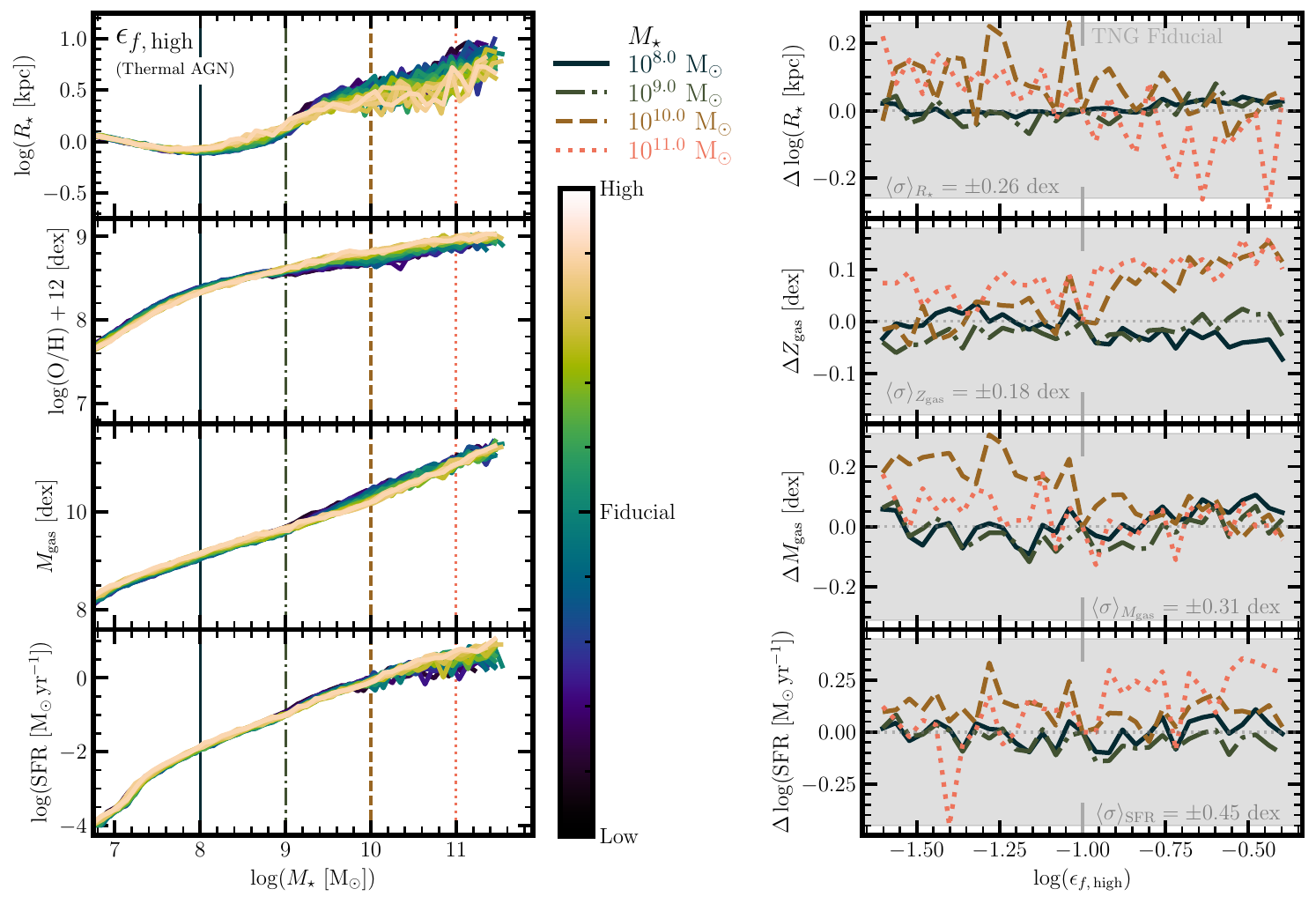}
    \caption{{\bf Same as Figure~\ref{fig:raw_scaling_relations}, but for thermal AGN feedback variations.}
    We note that this now includes the MZR in the second row.
    }
    \label{fig:agn_appendix}
\end{figure*}

\clearpage
\bibliography{references}{}

@ARTICLE{Vogelsberger2014a,
       author = {{Vogelsberger}, Mark and {Genel}, Shy and {Springel}, Volker and {Torrey}, Paul and {Sijacki}, Debora and {Xu}, Dandan and {Snyder}, Greg and {Nelson}, Dylan and {Hernquist}, Lars},
        title = "{Introducing the Illustris Project: simulating the coevolution of dark and visible matter in the Universe}",
      journal = {\mnras},
         year = 2014,
        month = oct,
       volume = {444},
       number = {2},
        pages = {1518-1547},
          doi = {10.1093/mnras/stu1536},
archivePrefix = {arXiv},
       eprint = {1405.2921},
 primaryClass = {astro-ph.CO},
       adsurl = {https://ui.adsabs.harvard.edu/abs/2014MNRAS.444.1518V}
}

@ARTICLE{Vogelsberger2014b,
       author = {{Vogelsberger}, M. and {Genel}, S. and {Springel}, V. and {Torrey}, P. and {Sijacki}, D. and {Xu}, D. and {Snyder}, G. and {Bird}, S. and {Nelson}, D. and {Hernquist}, L.},
        title = "{Properties of galaxies reproduced by a hydrodynamic simulation}",
      journal = {\nat},
         year = 2014,
        month = may,
       volume = {509},
       number = {7499},
        pages = {177-182},
          doi = {10.1038/nature13316},
archivePrefix = {arXiv},
       eprint = {1405.1418},
 primaryClass = {astro-ph.CO},
       adsurl = {https://ui.adsabs.harvard.edu/abs/2014Natur.509..177V}
}

@ARTICLE{Schaye2015,
       author = {{Schaye}, Joop and {Crain}, Robert A. and {Bower}, Richard G. and {Furlong}, Michelle and {Schaller}, Matthieu and {Theuns}, Tom and {Dalla Vecchia}, Claudio and {Frenk}, Carlos S. and {McCarthy}, I.~G. and {Helly}, John C. and {Jenkins}, Adrian and {Rosas-Guevara}, Y.~M. and {White}, Simon D.~M. and {Baes}, Maarten and {Booth}, C.~M. and {Camps}, Peter and {Navarro}, Julio F. and {Qu}, Yan and {Rahmati}, Alireza and {Sawala}, Till and {Thomas}, Peter A. and {Trayford}, James},
        title = "{The EAGLE project: simulating the evolution and assembly of galaxies and their environments}",
      journal = {\mnras},
         year = 2015,
        month = jan,
       volume = {446},
       number = {1},
        pages = {521-554},
          doi = {10.1093/mnras/stu2058},
archivePrefix = {arXiv},
       eprint = {1407.7040},
 primaryClass = {astro-ph.GA},
       adsurl = {https://ui.adsabs.harvard.edu/abs/2015MNRAS.446..521S}
}

@ARTICLE{Dave2019,
       author = {{Dav{\'e}}, Romeel and {Angl{\'e}s-Alc{\'a}zar}, Daniel and {Narayanan}, Desika and {Li}, Qi and {Rafieferantsoa}, Mika H. and {Appleby}, Sarah},
        title = "{SIMBA: Cosmological simulations with black hole growth and feedback}",
      journal = {\mnras},
         year = 2019,
        month = jun,
       volume = {486},
       number = {2},
        pages = {2827-2849},
          doi = {10.1093/mnras/stz937},
archivePrefix = {arXiv},
       eprint = {1901.10203},
 primaryClass = {astro-ph.GA},
       adsurl = {https://ui.adsabs.harvard.edu/abs/2019MNRAS.486.2827D}
}

@ARTICLE{Springel2018,
       author = {{Springel}, Volker and {Pakmor}, R{\"u}diger and {Pillepich}, Annalisa and {Weinberger}, Rainer and {Nelson}, Dylan and {Hernquist}, Lars and {Vogelsberger}, Mark and {Genel}, Shy and {Torrey}, Paul and {Marinacci}, Federico and {Naiman}, Jill},
        title = "{First results from the IllustrisTNG simulations: matter and galaxy clustering}",
      journal = {\mnras},
         year = 2018,
        month = mar,
       volume = {475},
       number = {1},
        pages = {676-698},
          doi = {10.1093/mnras/stx3304},
archivePrefix = {arXiv},
       eprint = {1707.03397},
 primaryClass = {astro-ph.GA},
       adsurl = {https://ui.adsabs.harvard.edu/abs/2018MNRAS.475..676S}
}

@ARTICLE{Pillepich2018a,
       author = {{Pillepich}, Annalisa and {Springel}, Volker and {Nelson}, Dylan and {Genel}, Shy and {Naiman}, Jill and {Pakmor}, R{\"u}diger and {Hernquist}, Lars and {Torrey}, Paul and {Vogelsberger}, Mark and {Weinberger}, Rainer and {Marinacci}, Federico},
        title = "{Simulating galaxy formation with the IllustrisTNG model}",
      journal = {\mnras},
         year = 2018,
        month = jan,
       volume = {473},
       number = {3},
        pages = {4077-4106},
          doi = {10.1093/mnras/stx2656},
archivePrefix = {arXiv},
       eprint = {1703.02970},
 primaryClass = {astro-ph.GA},
       adsurl = {https://ui.adsabs.harvard.edu/abs/2018MNRAS.473.4077P}
}

@ARTICLE{Pillepich2018b,
       author = {{Pillepich}, Annalisa and {Nelson}, Dylan and {Hernquist}, Lars and {Springel}, Volker and {Pakmor}, R{\"u}diger and {Torrey}, Paul and {Weinberger}, Rainer and {Genel}, Shy and {Naiman}, Jill P. and {Marinacci}, Federico and {Vogelsberger}, Mark},
        title = "{First results from the IllustrisTNG simulations: the stellar mass content of groups and clusters of galaxies}",
      journal = {\mnras},
         year = 2018,
        month = mar,
       volume = {475},
       number = {1},
        pages = {648-675},
          doi = {10.1093/mnras/stx3112},
archivePrefix = {arXiv},
       eprint = {1707.03406},
 primaryClass = {astro-ph.GA},
       adsurl = {https://ui.adsabs.harvard.edu/abs/2018MNRAS.475..648P}
}

@ARTICLE{Weinberger2017,
       author = {{Weinberger}, Rainer and {Springel}, Volker and {Hernquist}, Lars and {Pillepich}, Annalisa and {Marinacci}, Federico and {Pakmor}, R{\"u}diger and {Nelson}, Dylan and {Genel}, Shy and {Vogelsberger}, Mark and {Naiman}, Jill and {Torrey}, Paul},
        title = "{Simulating galaxy formation with black hole driven thermal and kinetic feedback}",
      journal = {\mnras},
         year = 2017,
        month = mar,
       volume = {465},
       number = {3},
        pages = {3291-3308},
          doi = {10.1093/mnras/stw2944},
archivePrefix = {arXiv},
       eprint = {1607.03486},
 primaryClass = {astro-ph.GA},
       adsurl = {https://ui.adsabs.harvard.edu/abs/2017MNRAS.465.3291W}
}

@ARTICLE{Hahn_2011,
       author = {{Hahn}, Oliver and {Abel}, Tom},
        title = "{Multi-scale initial conditions for cosmological simulations}",
      journal = {\mnras},
         year = 2011,
        month = aug,
       volume = {415},
       number = {3},
        pages = {2101-2121},
          doi = {10.1111/j.1365-2966.2011.18820.x},
archivePrefix = {arXiv},
       eprint = {1103.6031},
 primaryClass = {astro-ph.CO},
       adsurl = {https://ui.adsabs.harvard.edu/abs/2011MNRAS.415.2101H}
}

@ARTICLE{Nelson2019,
       author = {{Nelson}, Dylan and {Springel}, Volker and {Pillepich}, Annalisa and {Rodriguez-Gomez}, Vicente and {Torrey}, Paul and {Genel}, Shy and {Vogelsberger}, Mark and {Pakmor}, Ruediger and {Marinacci}, Federico and {Weinberger}, Rainer and {Kelley}, Luke and {Lovell}, Mark and {Diemer}, Benedikt and {Hernquist}, Lars},
        title = "{The IllustrisTNG simulations: public data release}",
      journal = {Computational Astrophysics and Cosmology},
         year = 2019,
        month = may,
       volume = {6},
       number = {1},
          eid = {2},
        pages = {2},
          doi = {10.1186/s40668-019-0028-x},
archivePrefix = {arXiv},
       eprint = {1812.05609},
 primaryClass = {astro-ph.GA},
       adsurl = {https://ui.adsabs.harvard.edu/abs/2019ComAC...6....2N}
}

@ARTICLE{Katz1992,
       author = {{Katz}, Neal and {Hernquist}, Lars and {Weinberg}, David H.},
        title = "{Galaxies and Gas in a Cold Dark Matter Universe}",
      journal = {\apjl},
         year = 1992,
        month = nov,
       volume = {399},
        pages = {L109},
          doi = {10.1086/186619},
       adsurl = {https://ui.adsabs.harvard.edu/abs/1992ApJ...399L.109K}
}

@ARTICLE{Springel2003,
       author = {{Springel}, Volker and {Hernquist}, Lars},
        title = "{Cosmological smoothed particle hydrodynamics simulations: a hybrid multiphase model for star formation}",
      journal = {\mnras},
         year = 2003,
        month = feb,
       volume = {339},
       number = {2},
        pages = {289-311},
          doi = {10.1046/j.1365-8711.2003.06206.x},
archivePrefix = {arXiv},
       eprint = {astro-ph/0206393},
 primaryClass = {astro-ph},
       adsurl = {https://ui.adsabs.harvard.edu/abs/2003MNRAS.339..289S}
}

@ARTICLE{Vogelsberger2013,
       author = {{Vogelsberger}, Mark and {Genel}, Shy and {Sijacki}, Debora and {Torrey}, Paul and {Springel}, Volker and {Hernquist}, Lars},
        title = "{A model for cosmological simulations of galaxy formation physics}",
      journal = {\mnras},
         year = 2013,
        month = dec,
       volume = {436},
       number = {4},
        pages = {3031-3067},
          doi = {10.1093/mnras/stt1789},
archivePrefix = {arXiv},
       eprint = {1305.2913},
 primaryClass = {astro-ph.CO},
       adsurl = {https://ui.adsabs.harvard.edu/abs/2013MNRAS.436.3031V}
}

@ARTICLE{Torrey2014,
       author = {{Torrey}, Paul and {Vogelsberger}, Mark and {Genel}, Shy and {Sijacki}, Debora and {Springel}, Volker and {Hernquist}, Lars},
        title = "{A model for cosmological simulations of galaxy formation physics: multi-epoch validation}",
      journal = {\mnras},
         year = 2014,
        month = mar,
       volume = {438},
       number = {3},
        pages = {1985-2004},
          doi = {10.1093/mnras/stt2295},
archivePrefix = {arXiv},
       eprint = {1305.4931},
 primaryClass = {astro-ph.CO},
       adsurl = {https://ui.adsabs.harvard.edu/abs/2014MNRAS.438.1985T}
}

@ARTICLE{Sijacki2015,
       author = {{Sijacki}, Debora and {Vogelsberger}, Mark and {Genel}, Shy and {Springel}, Volker and {Torrey}, Paul and {Snyder}, Gregory F. and {Nelson}, Dylan and {Hernquist}, Lars},
        title = "{The Illustris simulation: the evolving population of black holes across cosmic time}",
      journal = {\mnras},
         year = 2015,
        month = sep,
       volume = {452},
       number = {1},
        pages = {575-596},
          doi = {10.1093/mnras/stv1340},
archivePrefix = {arXiv},
       eprint = {1408.6842},
 primaryClass = {astro-ph.GA},
       adsurl = {https://ui.adsabs.harvard.edu/abs/2015MNRAS.452..575S}
}

@ARTICLE{Dolag2009,
       author = {{Dolag}, K. and {Borgani}, S. and {Murante}, G. and {Springel}, V.},
        title = "{Substructures in hydrodynamical cluster simulations}",
      journal = {\mnras},
         year = 2009,
        month = oct,
       volume = {399},
       number = {2},
        pages = {497-514},
          doi = {10.1111/j.1365-2966.2009.15034.x},
archivePrefix = {arXiv},
       eprint = {0808.3401},
 primaryClass = {astro-ph},
       adsurl = {https://ui.adsabs.harvard.edu/abs/2009MNRAS.399..497D}
}

@ARTICLE{Behroozi2013,
       author = {{Behroozi}, Peter S. and {Wechsler}, Risa H. and {Wu}, Hao-Yi},
        title = "{The ROCKSTAR Phase-space Temporal Halo Finder and the Velocity Offsets of Cluster Cores}",
      journal = {\apj},
         year = 2013,
        month = jan,
       volume = {762},
       number = {2},
          eid = {109},
        pages = {109},
          doi = {10.1088/0004-637X/762/2/109},
archivePrefix = {arXiv},
       eprint = {1110.4372},
 primaryClass = {astro-ph.CO},
       adsurl = {https://ui.adsabs.harvard.edu/abs/2013ApJ...762..109B}
}

@ARTICLE{RodriguezGomez2015,
       author = {{Rodriguez-Gomez}, Vicente and {Genel}, Shy and {Vogelsberger}, Mark and {Sijacki}, Debora and {Pillepich}, Annalisa and {Sales}, Laura V. and {Torrey}, Paul and {Snyder}, Greg and {Nelson}, Dylan and {Springel}, Volker and {Ma}, Chung-Pei and {Hernquist}, Lars},
        title = "{The merger rate of galaxies in the Illustris simulation: a comparison with observations and semi-empirical models}",
      journal = {\mnras},
         year = 2015,
        month = may,
       volume = {449},
       number = {1},
        pages = {49-64},
          doi = {10.1093/mnras/stv264},
archivePrefix = {arXiv},
       eprint = {1502.01339},
 primaryClass = {astro-ph.GA},
       adsurl = {https://ui.adsabs.harvard.edu/abs/2015MNRAS.449...49R}
}

@ARTICLE{Behroozi2013b,
       author = {{Behroozi}, Peter S. and {Wechsler}, Risa H. and {Wu}, Hao-Yi and {Busha}, Michael T. and {Klypin}, Anatoly A. and {Primack}, Joel R.},
        title = "{Gravitationally Consistent Halo Catalogs and Merger Trees for Precision Cosmology}",
      journal = {\apj},
         year = 2013,
        month = jan,
       volume = {763},
       number = {1},
          eid = {18},
        pages = {18},
          doi = {10.1088/0004-637X/763/1/18},
archivePrefix = {arXiv},
       eprint = {1110.4370},
 primaryClass = {astro-ph.CO},
       adsurl = {https://ui.adsabs.harvard.edu/abs/2013ApJ...763...18B}
}

@ARTICLE{Nelson2018,
       author = {{Nelson}, Dylan and {Pillepich}, Annalisa and {Springel}, Volker and {Weinberger}, Rainer and {Hernquist}, Lars and {Pakmor}, R{\"u}diger and {Genel}, Shy and {Torrey}, Paul and {Vogelsberger}, Mark and {Kauffmann}, Guinevere and {Marinacci}, Federico and {Naiman}, Jill},
        title = "{First results from the IllustrisTNG simulations: the galaxy colour bimodality}",
      journal = {\mnras},
         year = 2018,
        month = mar,
       volume = {475},
       number = {1},
        pages = {624-647},
          doi = {10.1093/mnras/stx3040},
archivePrefix = {arXiv},
       eprint = {1707.03395},
 primaryClass = {astro-ph.GA},
       adsurl = {https://ui.adsabs.harvard.edu/abs/2018MNRAS.475..624N}
}

@ARTICLE{Marinacci2018,
       author = {{Marinacci}, Federico and {Vogelsberger}, Mark and {Pakmor}, R{\"u}diger and {Torrey}, Paul and {Springel}, Volker and {Hernquist}, Lars and {Nelson}, Dylan and {Weinberger}, Rainer and {Pillepich}, Annalisa and {Naiman}, Jill and {Genel}, Shy},
        title = "{First results from the IllustrisTNG simulations: radio haloes and magnetic fields}",
      journal = {\mnras},
         year = 2018,
        month = nov,
       volume = {480},
       number = {4},
        pages = {5113-5139},
          doi = {10.1093/mnras/sty2206},
archivePrefix = {arXiv},
       eprint = {1707.03396},
 primaryClass = {astro-ph.CO},
       adsurl = {https://ui.adsabs.harvard.edu/abs/2018MNRAS.480.5113M}
}

@ARTICLE{Naiman2018,
       author = {{Naiman}, Jill P. and {Pillepich}, Annalisa and {Springel}, Volker and {Ramirez-Ruiz}, Enrico and {Torrey}, Paul and {Vogelsberger}, Mark and {Pakmor}, R{\"u}diger and {Nelson}, Dylan and {Marinacci}, Federico and {Hernquist}, Lars and {Weinberger}, Rainer and {Genel}, Shy},
        title = "{First results from the IllustrisTNG simulations: a tale of two elements - chemical evolution of magnesium and europium}",
      journal = {\mnras},
         year = 2018,
        month = jun,
       volume = {477},
       number = {1},
        pages = {1206-1224},
          doi = {10.1093/mnras/sty618},
archivePrefix = {arXiv},
       eprint = {1707.03401},
 primaryClass = {astro-ph.GA},
       adsurl = {https://ui.adsabs.harvard.edu/abs/2018MNRAS.477.1206N}
}

@ARTICLE{Hopkins2014,
       author = {{Hopkins}, Philip F. and {Kere{\v{s}}}, Du{\v{s}}an and {O{\~n}orbe}, Jos{\'e} and {Faucher-Gigu{\`e}re}, Claude-Andr{\'e} and {Quataert}, Eliot and {Murray}, Norman and {Bullock}, James S.},
        title = "{Galaxies on FIRE (Feedback In Realistic Environments): stellar feedback explains cosmologically inefficient star formation}",
      journal = {\mnras},
         year = 2014,
        month = nov,
       volume = {445},
       number = {1},
        pages = {581-603},
          doi = {10.1093/mnras/stu1738},
archivePrefix = {arXiv},
       eprint = {1311.2073},
 primaryClass = {astro-ph.CO},
       adsurl = {https://ui.adsabs.harvard.edu/abs/2014MNRAS.445..581H}
}

@ARTICLE{Planck2018,
       author = {{Planck Collaboration} and {Aghanim}, N. and {Akrami}, Y. and {Ashdown}, M. and {Aumont}, J. and {Baccigalupi}, C. and {Ballardini}, M. and {Banday}, A.~J. and {Barreiro}, R.~B. and {Bartolo}, N. and {Basak}, S. and {Battye}, R. and {Benabed}, K. and {Bernard}, J.-P. and {Bersanelli}, M. and {Bielewicz}, P. and {Bock}, J.~J. and {Bond}, J.~R. and {Borrill}, J. and {Bouchet}, F.~R. and {Boulanger}, F. and {Bucher}, M. and {Burigana}, C. and {Butler}, R.~C. and {Calabrese}, E. and {Cardoso}, J.-F. and {Carron}, J. and {Challinor}, A. and {Chiang}, H.~C. and {Chluba}, J. and {Colombo}, L.~P.~L. and {Combet}, C. and {Contreras}, D. and {Crill}, B.~P. and {Cuttaia}, F. and {de Bernardis}, P. and {de Zotti}, G. and {Delabrouille}, J. and {Delouis}, J.-M. and {Di Valentino}, E. and {Diego}, J.~M. and {Dor{\'e}}, O. and {Douspis}, M. and {Ducout}, A. and {Dupac}, X. and {Dusini}, S. and {Efstathiou}, G. and {Elsner}, F. and {En{\ss}lin}, T.~A. and {Eriksen}, H.~K. and {Fantaye}, Y. and {Farhang}, M. and {Fergusson}, J. and {Fernandez-Cobos}, R. and {Finelli}, F. and {Forastieri}, F. and {Frailis}, M. and {Fraisse}, A.~A. and {Franceschi}, E. and {Frolov}, A. and {Galeotta}, S. and {Galli}, S. and {Ganga}, K. and {G{\'e}nova-Santos}, R.~T. and {Gerbino}, M. and {Ghosh}, T. and {Gonz{\'a}lez-Nuevo}, J. and {G{\'o}rski}, K.~M. and {Gratton}, S. and {Gruppuso}, A. and {Gudmundsson}, J.~E. and {Hamann}, J. and {Handley}, W. and {Hansen}, F.~K. and {Herranz}, D. and {Hildebrandt}, S.~R. and {Hivon}, E. and {Huang}, Z. and {Jaffe}, A.~H. and {Jones}, W.~C. and {Karakci}, A. and {Keih{\"a}nen}, E. and {Keskitalo}, R. and {Kiiveri}, K. and {Kim}, J. and {Kisner}, T.~S. and {Knox}, L. and {Krachmalnicoff}, N. and {Kunz}, M. and {Kurki-Suonio}, H. and {Lagache}, G. and {Lamarre}, J.-M. and {Lasenby}, A. and {Lattanzi}, M. and {Lawrence}, C.~R. and {Le Jeune}, M. and {Lemos}, P. and {Lesgourgues}, J. and {Levrier}, F. and {Lewis}, A. and {Liguori}, M. and {Lilje}, P.~B. and {Lilley}, M. and {Lindholm}, V. and {L{\'o}pez-Caniego}, M. and {Lubin}, P.~M. and {Ma}, Y.-Z. and {Mac{\'\i}as-P{\'e}rez}, J.~F. and {Maggio}, G. and {Maino}, D. and {Mandolesi}, N. and {Mangilli}, A. and {Marcos-Caballero}, A. and {Maris}, M. and {Martin}, P.~G. and {Martinelli}, M. and {Mart{\'\i}nez-Gonz{\'a}lez}, E. and {Matarrese}, S. and {Mauri}, N. and {McEwen}, J.~D. and {Meinhold}, P.~R. and {Melchiorri}, A. and {Mennella}, A. and {Migliaccio}, M. and {Millea}, M. and {Mitra}, S. and {Miville-Desch{\^e}nes}, M.-A. and {Molinari}, D. and {Montier}, L. and {Morgante}, G. and {Moss}, A. and {Natoli}, P. and {N{\o}rgaard-Nielsen}, H.~U. and {Pagano}, L. and {Paoletti}, D. and {Partridge}, B. and {Patanchon}, G. and {Peiris}, H.~V. and {Perrotta}, F. and {Pettorino}, V. and {Piacentini}, F. and {Polastri}, L. and {Polenta}, G. and {Puget}, J.-L. and {Rachen}, J.~P. and {Reinecke}, M. and {Remazeilles}, M. and {Renzi}, A. and {Rocha}, G. and {Rosset}, C. and {Roudier}, G. and {Rubi{\~n}o-Mart{\'\i}n}, J.~A. and {Ruiz-Granados}, B. and {Salvati}, L. and {Sandri}, M. and {Savelainen}, M. and {Scott}, D. and {Shellard}, E.~P.~S. and {Sirignano}, C. and {Sirri}, G. and {Spencer}, L.~D. and {Sunyaev}, R. and {Suur-Uski}, A.-S. and {Tauber}, J.~A. and {Tavagnacco}, D. and {Tenti}, M. and {Toffolatti}, L. and {Tomasi}, M. and {Trombetti}, T. and {Valenziano}, L. and {Valiviita}, J. and {Van Tent}, B. and {Vibert}, L. and {Vielva}, P. and {Villa}, F. and {Vittorio}, N. and {Wandelt}, B.~D. and {Wehus}, I.~K. and {White}, M. and {White}, S.~D.~M. and {Zacchei}, A. and {Zonca}, A.},
        title = "{Planck 2018 results. VI. Cosmological parameters}",
      journal = {\aap},
         year = 2020,
        month = sep,
       volume = {641},
          eid = {A6},
        pages = {A6},
          doi = {10.1051/0004-6361/201833910},
archivePrefix = {arXiv},
       eprint = {1807.06209},
 primaryClass = {astro-ph.CO},
       adsurl = {https://ui.adsabs.harvard.edu/abs/2020A&A...641A...6P}
}

@ARTICLE{Hopkins2018,
       author = {{Hopkins}, Philip F. and {Wetzel}, Andrew and {Kere{\v{s}}}, Du{\v{s}}an and {Faucher-Gigu{\`e}re}, Claude-Andr{\'e} and {Quataert}, Eliot and {Boylan-Kolchin}, Michael and {Murray}, Norman and {Hayward}, Christopher C. and {Garrison-Kimmel}, Shea and {Hummels}, Cameron and {Feldmann}, Robert and {Torrey}, Paul and {Ma}, Xiangcheng and {Angl{\'e}s-Alc{\'a}zar}, Daniel and {Su}, Kung-Yi and {Orr}, Matthew and {Schmitz}, Denise and {Escala}, Ivanna and {Sanderson}, Robyn and {Grudi{\'c}}, Michael Y. and {Hafen}, Zachary and {Kim}, Ji-Hoon and {Fitts}, Alex and {Bullock}, James S. and {Wheeler}, Coral and {Chan}, T.~K. and {Elbert}, Oliver D. and {Narayanan}, Desika},
        title = "{FIRE-2 simulations: physics versus numerics in galaxy formation}",
      journal = {\mnras},
         year = 2018,
        month = oct,
       volume = {480},
       number = {1},
        pages = {800-863},
          doi = {10.1093/mnras/sty1690},
archivePrefix = {arXiv},
       eprint = {1702.06148},
 primaryClass = {astro-ph.GA},
       adsurl = {https://ui.adsabs.harvard.edu/abs/2018MNRAS.480..800H}
}

@ARTICLE{Wang2015,
       author = {{Wang}, Liang and {Dutton}, Aaron A. and {Stinson}, Gregory S. and {Macci{\`o}}, Andrea V. and {Penzo}, Camilla and {Kang}, Xi and {Keller}, Ben W. and {Wadsley}, James},
        title = "{NIHAO project - I. Reproducing the inefficiency of galaxy formation across cosmic time with a large sample of cosmological hydrodynamical simulations}",
      journal = {\mnras},
         year = 2015,
        month = nov,
       volume = {454},
       number = {1},
        pages = {83-94},
          doi = {10.1093/mnras/stv1937},
archivePrefix = {arXiv},
       eprint = {1503.04818},
 primaryClass = {astro-ph.GA},
       adsurl = {https://ui.adsabs.harvard.edu/abs/2015MNRAS.454...83W}
}

@ARTICLE{Rose2025,
       author = {{Rose}, Jonah C. and {Torrey}, Paul and {Villaescusa-Navarro}, Francisco and {Lisanti}, Mariangela and {Nguyen}, Tri and {Roy}, Sandip and {Kollmann}, Kassidy E. and {Vogelsberger}, Mark and {Cyr-Racine}, Francis-Yan and {Medvedev}, Mikhail V. and {Genel}, Shy and {Angl{\'e}s-Alc{\'a}zar}, Daniel and {Kallivayalil}, Nitya and {Wang}, Bonny Y. and {Costanza}, Bel{\'e}n and {O'Neil}, Stephanie and {Roche}, Cian and {Karmakar}, Soumyodipta and {Garcia}, Alex M. and {Low}, Ryan and {Lin}, Shurui and {Mostow}, Olivia and {Cruz}, Akaxia and {Caputo}, Andrea and {Farahi}, Arya and {Mu{\~n}oz}, Julian B. and {Necib}, Lina and {Teyssier}, Romain and {Dalcanton}, Julianne J. and {Spergel}, David},
        title = "{Introducing the DREAMS Project: DaRk mattEr and Astrophysics with Machine Learning and Simulations}",
      journal = {\apj},
         year = 2025,
        month = apr,
       volume = {982},
       number = {2},
          eid = {68},
        pages = {68},
          doi = {10.3847/1538-4357/adb8e5},
archivePrefix = {arXiv},
       eprint = {2405.00766},
 primaryClass = {astro-ph.GA},
       adsurl = {https://ui.adsabs.harvard.edu/abs/2025ApJ...982...68R}
}

@ARTICLE{Nguyen2024,
       author = {{Nguyen}, Tri and {Villaescusa-Navarro}, Francisco and {Mishra-Sharma}, Siddharth and {Cuesta-Lazaro}, Carolina and {Torrey}, Paul and {Farahi}, Arya and {Garcia}, Alex M. and {Rose}, Jonah C. and {O'Neil}, Stephanie and {Vogelsberger}, Mark and {Shen}, Xuejian and {Roche}, Cian and {Angl{\'e}s-Alc{\'a}zar}, Daniel and {Kallivayalil}, Nitya and {Mu{\~n}oz}, Julian B. and {Cyr-Racine}, Francis-Yan and {Roy}, Sandip and {Necib}, Lina and {Kollmann}, Kassidy E.},
        title = "{How DREAMS are made: Emulating Satellite Galaxy and Subhalo Populations with Diffusion Models and Point Clouds}",
      journal = {arXiv e-prints},
         year = 2024,
        month = sep,
          eid = {arXiv:2409.02980},
        pages = {arXiv:2409.02980},
          doi = {10.48550/arXiv.2409.02980},
archivePrefix = {arXiv},
       eprint = {2409.02980},
 primaryClass = {astro-ph.GA},
       adsurl = {https://ui.adsabs.harvard.edu/abs/2024arXiv240902980N}
}

@ARTICLE{Villaescusa-Navarro2021,
       author = {{Villaescusa-Navarro}, Francisco and {Angl{\'e}s-Alc{\'a}zar}, Daniel and {Genel}, Shy and {Spergel}, David N. and {Somerville}, Rachel S. and {Dave}, Romeel and {Pillepich}, Annalisa and {Hernquist}, Lars and {Nelson}, Dylan and {Torrey}, Paul and {Narayanan}, Desika and {Li}, Yin and {Philcox}, Oliver and {La Torre}, Valentina and {Maria Delgado}, Ana and {Ho}, Shirley and {Hassan}, Sultan and {Burkhart}, Blakesley and {Wadekar}, Digvijay and {Battaglia}, Nicholas and {Contardo}, Gabriella and {Bryan}, Greg L.},
        title = "{The CAMELS Project: Cosmology and Astrophysics with Machine-learning Simulations}",
      journal = {\apj},
         year = 2021,
        month = jul,
       volume = {915},
       number = {1},
          eid = {71},
        pages = {71},
          doi = {10.3847/1538-4357/abf7ba},
archivePrefix = {arXiv},
       eprint = {2010.00619},
 primaryClass = {astro-ph.CO},
       adsurl = {https://ui.adsabs.harvard.edu/abs/2021ApJ...915...71V}
}

@ARTICLE{Lovell2021,
       author = {{Lovell}, Christopher C. and {Vijayan}, Aswin P. and {Thomas}, Peter A. and {Wilkins}, Stephen M. and {Barnes}, David J. and {Irodotou}, Dimitrios and {Roper}, Will},
        title = "{First Light And Reionization Epoch Simulations (FLARES) - I. Environmental dependence of high-redshift galaxy evolution}",
      journal = {\mnras},
         year = 2021,
        month = jan,
       volume = {500},
       number = {2},
        pages = {2127-2145},
          doi = {10.1093/mnras/staa3360},
archivePrefix = {arXiv},
       eprint = {2004.07283},
 primaryClass = {astro-ph.GA},
       adsurl = {https://ui.adsabs.harvard.edu/abs/2021MNRAS.500.2127L}
}

@ARTICLE{Springel2010,
       author = {{Springel}, Volker},
        title = "{E pur si muove: Galilean-invariant cosmological hydrodynamical simulations on a moving mesh}",
      journal = {\mnras},
         year = 2010,
        month = jan,
       volume = {401},
       number = {2},
        pages = {791-851},
          doi = {10.1111/j.1365-2966.2009.15715.x},
archivePrefix = {arXiv},
       eprint = {0901.4107},
 primaryClass = {astro-ph.CO},
       adsurl = {https://ui.adsabs.harvard.edu/abs/2010MNRAS.401..791S}
}

@ARTICLE{Weinberger2020,
       author = {{Weinberger}, Rainer and {Springel}, Volker and {Pakmor}, R{\"u}diger},
        title = "{The AREPO Public Code Release}",
      journal = {\apjs},
         year = 2020,
        month = jun,
       volume = {248},
       number = {2},
          eid = {32},
        pages = {32},
          doi = {10.3847/1538-4365/ab908c},
archivePrefix = {arXiv},
       eprint = {1909.04667},
 primaryClass = {astro-ph.IM},
       adsurl = {https://ui.adsabs.harvard.edu/abs/2020ApJS..248...32W}
}

@ARTICLE{Vogelsberger_2020,
       author = {{Vogelsberger}, Mark and {Marinacci}, Federico and {Torrey}, Paul and {Puchwein}, Ewald},
        title = "{Cosmological simulations of galaxy formation}",
      journal = {Nature Reviews Physics},
         year = 2020,
        month = jan,
       volume = {2},
       number = {1},
        pages = {42-66},
          doi = {10.1038/s42254-019-0127-2},
archivePrefix = {arXiv},
       eprint = {1909.07976},
 primaryClass = {astro-ph.GA},
       adsurl = {https://ui.adsabs.harvard.edu/abs/2020NatRP...2...42V}
}

@ARTICLE{Crain_2023,
       author = {{Crain}, Robert A. and {van de Voort}, Freeke},
        title = "{Hydrodynamical Simulations of the Galaxy Population: Enduring Successes and Outstanding Challenges}",
      journal = {\araa},
         year = 2023,
        month = aug,
       volume = {61},
        pages = {473-515},
          doi = {10.1146/annurev-astro-041923-043618},
archivePrefix = {arXiv},
       eprint = {2309.17075},
 primaryClass = {astro-ph.GA},
       adsurl = {https://ui.adsabs.harvard.edu/abs/2023ARA&A..61..473C}
}

@INPROCEEDINGS{Feldmann_2026,
       author = {{Feldmann}, Robert and {Bieri}, Rebekka},
        title = "{Cosmological simulations of galaxies}",
    booktitle = {Encyclopedia of Astrophysics, Volume 4},
         year = 2026,
       volume = {4},
        month = jan,
        pages = {576-599},
          doi = {10.1016/B978-0-443-21439-4.00111-5},
archivePrefix = {arXiv},
       eprint = {2507.08925},
 primaryClass = {astro-ph.GA},
       adsurl = {https://ui.adsabs.harvard.edu/abs/2026enap....4..576F}
}

@ARTICLE{Pillepich_2019,
       author = {{Pillepich}, Annalisa and {Nelson}, Dylan and {Springel}, Volker and {Pakmor}, R{\"u}diger and {Torrey}, Paul and {Weinberger}, Rainer and {Vogelsberger}, Mark and {Marinacci}, Federico and {Genel}, Shy and {van der Wel}, Arjen and {Hernquist}, Lars},
        title = "{First results from the TNG50 simulation: the evolution of stellar and gaseous discs across cosmic time}",
      journal = {\mnras},
         year = 2019,
        month = dec,
       volume = {490},
       number = {3},
        pages = {3196-3233},
          doi = {10.1093/mnras/stz2338},
archivePrefix = {arXiv},
       eprint = {1902.05553},
 primaryClass = {astro-ph.GA},
       adsurl = {https://ui.adsabs.harvard.edu/abs/2019MNRAS.490.3196P}
}

@ARTICLE{Rose_2025_CDM_centrals,
       author = {{Rose}, Jonah C. and {Lisanti}, Mariangela and {Torrey}, Paul and {Villaescusa-Navarro}, Francisco and {Garcia}, Alex M. and {Farahi}, Arya and {Filion}, Carrie and {Brooks}, Alyson M. and {Kallivayalil}, Nitya and {Kollmann}, Kassidy E. and {Lilie}, Ethan and {Wang}, Bonny Y. and {Cruz}, Akaxia and {Roy}, Sandip and {Pace}, Andrew B. and {Ahvazi}, Niusha and {O'Neil}, Stephanie and {Roche}, Cian and {Shen}, Xuejian and {Vogelsberger}, Mark},
        title = "{The DREAMS Project: A New Suite of 1,024 Simulations to Contextualize the Milky Way and Assess Physics Uncertainties}",
      journal = {arXiv e-prints},
         year = 2025,
        month = nov,
          eid = {arXiv:2512.00148},
        pages = {arXiv:2512.00148},
          doi = {10.48550/arXiv.2512.00148},
archivePrefix = {arXiv},
       eprint = {2512.00148},
 primaryClass = {astro-ph.GA},
       adsurl = {https://ui.adsabs.harvard.edu/abs/2025arXiv251200148R}
}

@article{sobol,
  title={On the distribution of points in a cube and the approximate evaluation of integrals},
  author={Sobol', Il'ya Meerovich},
  journal={Zhurnal Vychislitel'noi Matematiki i Matematicheskoi Fiziki},
  volume={7},
  number={4},
  pages={784--802},
  year={1967},
  publisher={Russian Academy of Sciences, Branch of Mathematical Sciences}
}

@ARTICLE{Kugel_2023,
       author = {{Kugel}, Roi and {Schaye}, Joop and {Schaller}, Matthieu and {Helly}, John C. and {Braspenning}, Joey and {Elbers}, Willem and {Frenk}, Carlos S. and {McCarthy}, Ian G. and {Kwan}, Juliana and {Salcido}, Jaime and {van Daalen}, Marcel P. and {Vandenbroucke}, Bert and {Bah{\'e}}, Yannick M. and {Borrow}, Josh and {Chaikin}, Evgenii and {Hu{\v{s}}ko}, Filip and {Jenkins}, Adrian and {Lacey}, Cedric G. and {Nobels}, Folkert S.~J. and {Vernon}, Ian},
        title = "{FLAMINGO: calibrating large cosmological hydrodynamical simulations with machine learning}",
      journal = {\mnras},
         year = 2023,
        month = dec,
       volume = {526},
       number = {4},
        pages = {6103-6127},
          doi = {10.1093/mnras/stad2540},
archivePrefix = {arXiv},
       eprint = {2306.05492},
 primaryClass = {astro-ph.CO},
       adsurl = {https://ui.adsabs.harvard.edu/abs/2023MNRAS.526.6103K}
}

@ARTICLE{Chaikin_2026,
       author = {{Chaikin}, Evgenii and {Schaye}, Joop and {Schaller}, Matthieu and {Ploeckinger}, Sylvia and {Bah{\'e}}, Yannick M. and {Ben{\'\i}tez-Llambay}, Alejandro and {Correa}, Camila and {Forouhar Moreno}, Victor J. and {Frenk}, Carlos S. and {Hu{\v{s}}ko}, Filip and {Kugel}, Roi and {McGibbon}, Robert and {Richings}, Alexander J. and {Trayford}, James W. and {Borrow}, Josh and {Crain}, Robert A. and {Helly}, John C. and {Lacey}, Cedric G. and {Ludlow}, Aaron and {Nobels}, Folkert S.~J.},
        title = "{COLIBRE: calibrating subgrid feedback in cosmological simulations that include a cold gas phase}",
      journal = {\mnras},
         year = 2026,
        month = may,
       volume = {548},
       number = {1},
          eid = {stag300},
        pages = {stag300},
          doi = {10.1093/mnras/stag300},
archivePrefix = {arXiv},
       eprint = {2509.04067},
 primaryClass = {astro-ph.GA},
       adsurl = {https://ui.adsabs.harvard.edu/abs/2026MNRAS.548ag300C}
}

@ARTICLE{Rose_2026_CDM_satellites,
       author = {{Rose}, Jonah C. and {Lisanti}, Mariangela and {Torrey}, Paul and {Navarro}, Francisco Villaescusa- and {Garcia}, Alex M. and {Farahi}, Arya and {Filion}, Carrie and {Brooks}, Alyson M. and {Kallivayalil}, Nitya and {Kollmann}, Kassidy E. and {Lilie}, Ethan and {Li}, Jiaxuan and {Mostow}, Olivia and {Cruz}, Akaxia and {Nguyen}, Tri and {Roy}, Sandip and {Pace}, Andrew B. and {Ahvazi}, Niusha and {O'Neil}, Stephanie and {Shen}, Xuejian and {Cyr-Racine}, Francis-Yan and {Price-Whelan}, Adrian M. and {Geha}, Marla and {Necib}, Lina and {Vogelsberger}, Mark and {Mu{\~n}oz}, Julian B. and {Dalcanton}, Julianne J.},
        title = "{The DREAMS Project: Disentangling the Impact of Halo-to-halo Variance and Baryonic Feedback on Milky Way Satellite Galaxies}",
      journal = {\apj},
         year = 2026,
        month = aug,
       volume = {1006},
       number = {2},
          eid = {244},
        pages = {244},
          doi = {10.3847/1538-4357/ae82f8},
archivePrefix = {arXiv},
       eprint = {2512.02095},
 primaryClass = {astro-ph.GA},
       adsurl = {https://ui.adsabs.harvard.edu/abs/2026ApJ..1006..244R}
}

@ARTICLE{Lilie_2026,
       author = {{Lilie}, Ethan and {Rose}, Jonah C. and {Lisanti}, Mariangela and {Garcia}, Alex M. and {Torrey}, Paul and {Kollmann}, Kassidy E. and {Li}, Jiaxuan and {Mostow}, Olivia and {Wang}, Bonny Y. and {O'Neil}, Stephanie and {Shen}, Xuejian and {Brooks}, Alyson M. and {Farahi}, Arya and {Kallivayalil}, Nitya and {Necib}, Lina and {Pace}, Andrew B. and {Vogelsberger}, Mark},
        title = "{The DREAMS Project: Disentangling the Impact of Halo-to-Halo Variance and Baryonic Feedback on Milky Way Dark Matter Speed Distributions}",
      journal = {\apj},
         year = 2026,
        month = may,
       volume = {1002},
       number = {2},
          eid = {168},
        pages = {168},
          doi = {10.3847/1538-4357/ae5c9b},
archivePrefix = {arXiv},
       eprint = {2512.04157},
 primaryClass = {astro-ph.GA},
       adsurl = {https://ui.adsabs.harvard.edu/abs/2026ApJ..1002..168L}
}

@ARTICLE{Garcia_2026,
       author = {{Garcia}, Alex M. and {Rose}, Jonah C. and {Torrey}, Paul and {Caputo}, Andrea and {Lisanti}, Mariangela and {Pace}, Andrew B. and {Liu}, Hongwan and {Hussein}, Abdelaziz and {Liu}, Haozhe and {Villaescusa-Navarro}, Francisco and {Barry}, John and {Leisher}, Ilem and {Costanza}, Bel{\'e}n and {Kho}, Jonathan and {Lilie}, Ethan and {Li}, Jiaxuan and {Ahvazi}, Niusha and {Bhowmick}, Aklant and {Nguyen}, Tri and {O'Neil}, Stephanie and {Ou}, Xiaowei and {Shen}, Xuejian and {Farahi}, Arya and {Kallivayalil}, Nitya and {Necib}, Lina and {Vogelsberger}, Mark},
        title = "{The DREAMS Project: Disentangling the Impact of Halo-to-halo Variance and Baryonic Feedback on Milky Way Dark Matter Density Profiles}",
      journal = {\apj},
         year = 2026,
        month = may,
       volume = {1002},
       number = {1},
          eid = {8},
        pages = {8},
          doi = {10.3847/1538-4357/ae5938},
archivePrefix = {arXiv},
       eprint = {2512.03132},
 primaryClass = {astro-ph.GA},
       adsurl = {https://ui.adsabs.harvard.edu/abs/2026ApJ..1002....8G}
}

@ARTICLE{Papamakarios_2019,
       author = {{Papamakarios}, George and {Nalisnick}, Eric and {Jimenez Rezende}, Danilo and {Mohamed}, Shakir and {Lakshminarayanan}, Balaji},
        title = "{Normalizing Flows for Probabilistic Modeling and Inference}",
      journal = {arXiv e-prints},
         year = 2019,
        month = dec,
          eid = {arXiv:1912.02762},
        pages = {arXiv:1912.02762},
          doi = {10.48550/arXiv.1912.02762},
archivePrefix = {arXiv},
       eprint = {1912.02762},
 primaryClass = {stat.ML},
       adsurl = {https://ui.adsabs.harvard.edu/abs/2019arXiv191202762P}
}

@inproceedings{Optuna,
author = {Akiba, Takuya and Sano, Shotaro and Yanase, Toshihiko and Ohta, Takeru and Koyama, Masanori},
title = {Optuna: A Next-generation Hyperparameter Optimization Framework},
year = {2019},
isbn = {9781450362016},
publisher = {Association for Computing Machinery},
address = {New York, NY, USA},
url = {https://doi.org/10.1145/3292500.3330701},
doi = {10.1145/3292500.3330701},
booktitle = {Proceedings of the 25th ACM SIGKDD International Conference on Knowledge Discovery \& Data Mining},
pages = {2623–2631},
numpages = {9},
location = {Anchorage, AK, USA},
series = {KDD '19}
}

@ARTICLE{Mostow_2025,
       author = {{Mostow}, Olivia and {Torrey}, Paul and {Rose}, Jonah C. and {Garcia}, Alex M. and {Ahvazi}, Niusha and {Lisanti}, Mariangela and {Kallivayalil}, Nitya},
        title = "{How Many Bursts Does It Take to Form a Core at the Center of a Galaxy?}",
      journal = {\apj},
         year = 2025,
        month = dec,
       volume = {995},
       number = {1},
          eid = {25},
        pages = {25},
          doi = {10.3847/1538-4357/ae1027},
archivePrefix = {arXiv},
       eprint = {2412.09566},
 primaryClass = {astro-ph.GA},
       adsurl = {https://ui.adsabs.harvard.edu/abs/2025ApJ...995...25M}
}

@ARTICLE{Gnedin_2004,
       author = {{Gnedin}, Oleg Y. and {Kravtsov}, Andrey V. and {Klypin}, Anatoly A. and {Nagai}, Daisuke},
        title = "{Response of Dark Matter Halos to Condensation of Baryons: Cosmological Simulations and Improved Adiabatic Contraction Model}",
      journal = {\apj},
         year = 2004,
        month = nov,
       volume = {616},
       number = {1},
        pages = {16-26},
          doi = {10.1086/424914},
archivePrefix = {arXiv},
       eprint = {astro-ph/0406247},
 primaryClass = {astro-ph},
       adsurl = {https://ui.adsabs.harvard.edu/abs/2004ApJ...616...16G}
}

@ARTICLE{Maion_2026,
       author = {{Maion}, Francisco and {Angulo}, Raul E. and {Springel}, Volker and {Genel}, Shy and {Bryan}, Greg L.},
        title = "{Evaluating the flexibility of the MillenniumTNG galaxy formation model with multi-zoom re-simulations}",
      journal = {arXiv e-prints},
         year = 2026,
        month = jul,
          eid = {arXiv:2607.13151},
        pages = {arXiv:2607.13151},
          doi = {10.48550/arXiv.2607.13151},
archivePrefix = {arXiv},
       eprint = {2607.13151},
 primaryClass = {astro-ph.GA},
       adsurl = {https://ui.adsabs.harvard.edu/abs/2026arXiv260713151M}
}

@ARTICLE{Onorbe_2014,
       author = {{O{\~n}orbe}, Jose and {Garrison-Kimmel}, Shea and {Maller}, Ariyeh H. and {Bullock}, James S. and {Rocha}, Miguel and {Hahn}, Oliver},
        title = "{How to zoom: bias, contamination and Lagrange volumes in multimass cosmological simulations}",
      journal = {\mnras},
         year = 2014,
        month = jan,
       volume = {437},
       number = {2},
        pages = {1894-1908},
          doi = {10.1093/mnras/stt2020},
archivePrefix = {arXiv},
       eprint = {1305.6923},
 primaryClass = {astro-ph.CO},
       adsurl = {https://ui.adsabs.harvard.edu/abs/2014MNRAS.437.1894O}
}

@ARTICLE{Garcia_2025,
       author = {{Garcia}, Alex M. and {Torrey}, Paul and {Ellison}, Sara L. and {Grasha}, Kathryn and {Chen}, Qian-Hui and {Hemler}, Z.~S. and {Zimmerman}, Dhruv T. and {Wright}, Ruby J. and {Zovaro}, Henry R.~M. and {Nelson}, Erica J. and {Sanders}, Ryan L. and {Kewley}, Lisa J. and {Hernquist}, Lars},
        title = "{Does the fundamental metallicity relation evolve with redshift? - II. The evolution in normalization of the mass-metallicity relation}",
      journal = {\mnras},
         year = 2025,
        month = jan,
       volume = {536},
       number = {1},
        pages = {119-144},
          doi = {10.1093/mnras/stae2587},
archivePrefix = {arXiv},
       eprint = {2407.06254},
 primaryClass = {astro-ph.GA},
       adsurl = {https://ui.adsabs.harvard.edu/abs/2025MNRAS.536..119G}
}

@ARTICLE{Garcia_2024,
       author = {{Garcia}, Alex M. and {Torrey}, Paul and {Ellison}, Sara and {Grasha}, Kathryn and {Hernquist}, Lars and {Zovaro}, Henry R.~M. and {Chen}, Qian-Hui and {Hemler}, Z.~S. and {Kewley}, Lisa J. and {Nelson}, Erica J. and {Wright}, Ruby J.},
        title = "{Does the fundamental metallicity relation evolve with redshift? I: the correlation between offsets from the mass-metallicity relation and star formation rate}",
      journal = {\mnras},
         year = 2024,
        month = jun,
       volume = {531},
       number = {1},
        pages = {1398-1408},
          doi = {10.1093/mnras/stae1252},
archivePrefix = {arXiv},
       eprint = {2403.08856},
 primaryClass = {astro-ph.GA},
       adsurl = {https://ui.adsabs.harvard.edu/abs/2024MNRAS.531.1398G}
}

@ARTICLE{Planck_2016,
       author = {{Planck Collaboration} and {Ade}, P.~A.~R. and {Aghanim}, N. and {Arnaud}, M. and {Ashdown}, M. and {Aumont}, J. and {Baccigalupi}, C. and {Banday}, A.~J. and {Barreiro}, R.~B. and {Bartlett}, J.~G. and {Bartolo}, N. and {Battaner}, E. and {Battye}, R. and {Benabed}, K. and {Beno{\^\i}t}, A. and {Benoit-L{\'e}vy}, A. and {Bernard}, J.-P. and {Bersanelli}, M. and {Bielewicz}, P. and {Bock}, J.~J. and {Bonaldi}, A. and {Bonavera}, L. and {Bond}, J.~R. and {Borrill}, J. and {Bouchet}, F.~R. and {Boulanger}, F. and {Bucher}, M. and {Burigana}, C. and {Butler}, R.~C. and {Calabrese}, E. and {Cardoso}, J.-F. and {Catalano}, A. and {Challinor}, A. and {Chamballu}, A. and {Chary}, R.-R. and {Chiang}, H.~C. and {Chluba}, J. and {Christensen}, P.~R. and {Church}, S. and {Clements}, D.~L. and {Colombi}, S. and {Colombo}, L.~P.~L. and {Combet}, C. and {Coulais}, A. and {Crill}, B.~P. and {Curto}, A. and {Cuttaia}, F. and {Danese}, L. and {Davies}, R.~D. and {Davis}, R.~J. and {de Bernardis}, P. and {de Rosa}, A. and {de Zotti}, G. and {Delabrouille}, J. and {D{\'e}sert}, F.-X. and {Di Valentino}, E. and {Dickinson}, C. and {Diego}, J.~M. and {Dolag}, K. and {Dole}, H. and {Donzelli}, S. and {Dor{\'e}}, O. and {Douspis}, M. and {Ducout}, A. and {Dunkley}, J. and {Dupac}, X. and {Efstathiou}, G. and {Elsner}, F. and {En{\ss}lin}, T.~A. and {Eriksen}, H.~K. and {Farhang}, M. and {Fergusson}, J. and {Finelli}, F. and {Forni}, O. and {Frailis}, M. and {Fraisse}, A.~A. and {Franceschi}, E. and {Frejsel}, A. and {Galeotta}, S. and {Galli}, S. and {Ganga}, K. and {Gauthier}, C. and {Gerbino}, M. and {Ghosh}, T. and {Giard}, M. and {Giraud-H{\'e}raud}, Y. and {Giusarma}, E. and {Gjerl{\o}w}, E. and {Gonz{\'a}lez-Nuevo}, J. and {G{\'o}rski}, K.~M. and {Gratton}, S. and {Gregorio}, A. and {Gruppuso}, A. and {Gudmundsson}, J.~E. and {Hamann}, J. and {Hansen}, F.~K. and {Hanson}, D. and {Harrison}, D.~L. and {Helou}, G. and {Henrot-Versill{\'e}}, S. and {Hern{\'a}ndez-Monteagudo}, C. and {Herranz}, D. and {Hildebrandt}, S.~R. and {Hivon}, E. and {Hobson}, M. and {Holmes}, W.~A. and {Hornstrup}, A. and {Hovest}, W. and {Huang}, Z. and {Huffenberger}, K.~M. and {Hurier}, G. and {Jaffe}, A.~H. and {Jaffe}, T.~R. and {Jones}, W.~C. and {Juvela}, M. and {Keih{\"a}nen}, E. and {Keskitalo}, R. and {Kisner}, T.~S. and {Kneissl}, R. and {Knoche}, J. and {Knox}, L. and {Kunz}, M. and {Kurki-Suonio}, H. and {Lagache}, G. and {L{\"a}hteenm{\"a}ki}, A. and {Lamarre}, J.-M. and {Lasenby}, A. and {Lattanzi}, M. and {Lawrence}, C.~R. and {Leahy}, J.~P. and {Leonardi}, R. and {Lesgourgues}, J. and {Levrier}, F. and {Lewis}, A. and {Liguori}, M. and {Lilje}, P.~B. and {Linden-V{\o}rnle}, M. and {L{\'o}pez-Caniego}, M. and {Lubin}, P.~M. and {Mac{\'\i}as-P{\'e}rez}, J.~F. and {Maggio}, G. and {Maino}, D. and {Mandolesi}, N. and {Mangilli}, A. and {Marchini}, A. and {Maris}, M. and {Martin}, P.~G. and {Martinelli}, M. and {Mart{\'\i}nez-Gonz{\'a}lez}, E. and {Masi}, S. and {Matarrese}, S. and {McGehee}, P. and {Meinhold}, P.~R. and {Melchiorri}, A. and {Melin}, J.-B. and {Mendes}, L. and {Mennella}, A. and {Migliaccio}, M. and {Millea}, M. and {Mitra}, S. and {Miville-Desch{\^e}nes}, M.-A. and {Moneti}, A. and {Montier}, L. and {Morgante}, G. and {Mortlock}, D. and {Moss}, A. and {Munshi}, D. and {Murphy}, J.~A. and {Naselsky}, P. and {Nati}, F. and {Natoli}, P. and {Netterfield}, C.~B. and {N{\o}rgaard-Nielsen}, H.~U. and {Noviello}, F. and {Novikov}, D. and {Novikov}, I. and {Oxborrow}, C.~A. and {Paci}, F. and {Pagano}, L. and {Pajot}, F. and {Paladini}, R. and {Paoletti}, D. and {Partridge}, B. and {Pasian}, F. and {Patanchon}, G. and {Pearson}, T.~J. and {Perdereau}, O. and {Perotto}, L. and {Perrotta}, F. and {Pettorino}, V. and {Piacentini}, F. and {Piat}, M. and {Pierpaoli}, E. and {Pietrobon}, D. and {Plaszczynski}, S. and {Pointecouteau}, E. and {Polenta}, G. and {Popa}, L. and {Pratt}, G.~W. and {Pr{\'e}zeau}, G.},
        title = "{Planck 2015 results. XIII. Cosmological parameters}",
      journal = {\aap},
         year = 2016,
        month = sep,
       volume = {594},
          eid = {A13},
        pages = {A13},
          doi = {10.1051/0004-6361/201525830},
archivePrefix = {arXiv},
       eprint = {1502.01589},
 primaryClass = {astro-ph.CO},
       adsurl = {https://ui.adsabs.harvard.edu/abs/2016A&A...594A..13P}
}

@ARTICLE{Grand_2017,
       author = {{Grand}, Robert J.~J. and {G{\'o}mez}, Facundo A. and {Marinacci}, Federico and {Pakmor}, R{\"u}diger and {Springel}, Volker and {Campbell}, David J.~R. and {Frenk}, Carlos S. and {Jenkins}, Adrian and {White}, Simon D.~M.},
        title = "{The Auriga Project: the properties and formation mechanisms of disc galaxies across cosmic time}",
      journal = {\mnras},
         year = 2017,
        month = may,
       volume = {467},
       number = {1},
        pages = {179-207},
          doi = {10.1093/mnras/stx071},
archivePrefix = {arXiv},
       eprint = {1610.01159},
 primaryClass = {astro-ph.GA},
       adsurl = {https://ui.adsabs.harvard.edu/abs/2017MNRAS.467..179G}
}

@ARTICLE{Grand_2024,
       author = {{Grand}, Robert J.~J. and {Fragkoudi}, Francesca and {G{\'o}mez}, Facundo A. and {Jenkins}, Adrian and {Marinacci}, Federico and {Pakmor}, R{\"u}diger and {Springel}, Volker},
        title = "{Overview and public data release of the augmented Auriga Project: cosmological simulations of dwarf and Milky Way-mass galaxies}",
      journal = {\mnras},
         year = 2024,
        month = aug,
       volume = {532},
       number = {2},
        pages = {1814-1831},
          doi = {10.1093/mnras/stae1598},
archivePrefix = {arXiv},
       eprint = {2401.08750},
 primaryClass = {astro-ph.GA},
       adsurl = {https://ui.adsabs.harvard.edu/abs/2024MNRAS.532.1814G}
}

@ARTICLE{Wetzel_2025,
       author = {{Wetzel}, Andrew and {Samuel}, Jenna and {Gandhi}, Pratik J. and {Ponnada}, Sam B. and {Su}, Kung-Yi and {Arora}, Arpit and {Angles-Alcazar}, Daniel and {Hayward}, Christopher C. and {Sanderson}, Robyn E. and {Feldmann}, Robert and {Cochrane}, Rachel and {Nikakhtar}, Farnik and {Panithanpaisal}, Nondh and {Benavides}, Jose A. and {Pandya}, Viraj and {Grudic}, Mike and {Hummels}, Cameron and {Gurvich}, Alexander B. and {Hafen}, Zachary and {Ma}, Xiangcheng and {Garrison-Kimmel}, Shea and {Sameie}, Omid and {Chan}, T. K and {El-Badry}, Kareem and {Necib}, Lina and {Loebman}, Sarah and {Wellons}, Sarah and {Robles}, Victor H. and {Wheeler}, Coral and {Moreno}, Jorge and {Stern}, Jonathan and {Boylan-Kolchin}, Michael and {Bullock}, James S. and {Faucher-Giguere}, Claude-Andre and {Keres}, Dusan and {Quataert}, Eliot and {Hopkins}, Philip F.},
        title = "{Second public data release of the FIRE-2 cosmological zoom-in simulations of galaxy formation}",
      journal = {arXiv e-prints},
         year = 2025,
        month = aug,
          eid = {arXiv:2508.06608},
        pages = {arXiv:2508.06608},
          doi = {10.48550/arXiv.2508.06608},
archivePrefix = {arXiv},
       eprint = {2508.06608},
 primaryClass = {astro-ph.GA},
       adsurl = {https://ui.adsabs.harvard.edu/abs/2025arXiv250806608W}
}

@ARTICLE{Nelson_2019_TNG50,
       author = {{Nelson}, Dylan and {Pillepich}, Annalisa and {Springel}, Volker and {Pakmor}, R{\"u}diger and {Weinberger}, Rainer and {Genel}, Shy and {Torrey}, Paul and {Vogelsberger}, Mark and {Marinacci}, Federico and {Hernquist}, Lars},
        title = "{First results from the TNG50 simulation: galactic outflows driven by supernovae and black hole feedback}",
      journal = {\mnras},
         year = 2019,
        month = dec,
       volume = {490},
       number = {3},
        pages = {3234-3261},
          doi = {10.1093/mnras/stz2306},
archivePrefix = {arXiv},
       eprint = {1902.05554},
 primaryClass = {astro-ph.GA},
       adsurl = {https://ui.adsabs.harvard.edu/abs/2019MNRAS.490.3234N}
}

@ARTICLE{Leisher_2026,
       author = {{Leisher}, Ilem and {Torrey}, Paul and {Garcia}, Alex M. and {Rose}, Jonah C. and {Villaescusa-Navarro}, Francisco and {Lubberts}, Zachary and {Farahi}, Arya and {O'Neil}, Stephanie and {Shen}, Xuejian and {Mostow}, Olivia and {Kallivayalil}, Nitya and {Zimmerman}, Dhruv and {Narayanan}, Desika and {Vogelsberger}, Mark},
        title = "{Linking Warm Dark Matter to Merger Tree Histories via Deep Learning Networks}",
      journal = {\apj},
         year = 2026,
        month = jul,
       volume = {1005},
       number = {2},
          eid = {186},
        pages = {186},
          doi = {10.3847/1538-4357/ae7bec},
archivePrefix = {arXiv},
       eprint = {2511.05367},
 primaryClass = {astro-ph.GA},
       adsurl = {https://ui.adsabs.harvard.edu/abs/2026ApJ..1005..186L}
}

@INPROCEEDINGS{Lovell_2023,
       author = {{Lovell}, Christopher C. and {Hassan}, Sultan and {Villaescusa-Navarro}, Francisco and {Genel}, Shy and {Hahn}, ChangHoon and {Angles-Alcazar}, Daniel and {Kwon}, James and {de Santi}, Natali and {Iyer}, Kartheik and {Fabbian}, Giulio and {Bryan}, Greg},
        title = "{A Hierarchy of Normalizing Flows for Modelling the Galaxy-Halo Relationship}",
    booktitle = {Machine Learning for Astrophysics},
         year = 2023,
        month = jul,
          eid = {21},
        pages = {21},
          doi = {10.48550/arXiv.2307.06967},
archivePrefix = {arXiv},
       eprint = {2307.06967},
 primaryClass = {astro-ph.GA},
       adsurl = {https://ui.adsabs.harvard.edu/abs/2023mla..confE..21L}
}

@article{Vijayan_2020,
    author = {Vijayan, Aswin P and Lovell, Christopher C and Wilkins, Stephen M and Thomas, Peter A 
              and Barnes, David J and Irodotou, Dimitrios and Kuusisto, Jussi and Roper, William J},
    title = "{First Light And Reionization Epoch Simulations (FLARES) -- II: 
			  The photometric properties of high-redshift galaxies}",
    journal = {Monthly Notices of the Royal Astronomical Society},
    volume = {501},
    number = {3},
    pages = {3289-3308},
    year = {2020},
    month = {11},
    issn = {0035-8711},
    doi = {10.1093/mnras/staa3715},
    url = {https://doi.org/10.1093/mnras/staa3715},
    eprint = {https://academic.oup.com/mnras/article-pdf/501/3/3289/35651856/staa3715.pdf},
}

@ARTICLE{Ni_2023,
       author = {{Ni}, Yueying and {Genel}, Shy and {Angl{\'e}s-Alc{\'a}zar}, Daniel and {Villaescusa-Navarro}, Francisco and {Jo}, Yongseok and {Bird}, Simeon and {Di Matteo}, Tiziana and {Croft}, Rupert and {Chen}, Nianyi and {de Santi}, Natal{\'\i} S.~M. and {Gebhardt}, Matthew and {Shao}, Helen and {Pandey}, Shivam and {Hernquist}, Lars and {Dave}, Romeel},
        title = "{The CAMELS Project: Expanding the Galaxy Formation Model Space with New ASTRID and 28-parameter TNG and SIMBA Suites}",
      journal = {\apj},
         year = 2023,
        month = dec,
       volume = {959},
       number = {2},
          eid = {136},
        pages = {136},
          doi = {10.3847/1538-4357/ad022a},
archivePrefix = {arXiv},
       eprint = {2304.02096},
 primaryClass = {astro-ph.CO},
       adsurl = {https://ui.adsabs.harvard.edu/abs/2023ApJ...959..136N}
}

@ARTICLE{Bird_2023,
       author = {{Bird}, Simeon and {Fernandez}, Martin and {Ho}, Ming-Feng and {Qezlou}, Mahdi and {Monadi}, Reza and {Ni}, Yueying and {Chen}, Nianyi and {Croft}, Rupert and {Di Matteo}, Tiziana},
        title = "{PRIYA: a new suite of Lyman-{\ensuremath{\alpha}} forest simulations for cosmology}",
      journal = {\jcap},
         year = 2023,
        month = oct,
       volume = {2023},
       number = {10},
          eid = {037},
        pages = {037},
          doi = {10.1088/1475-7516/2023/10/037},
archivePrefix = {arXiv},
       eprint = {2306.05471},
 primaryClass = {astro-ph.CO},
       adsurl = {https://ui.adsabs.harvard.edu/abs/2023JCAP...10..037B}
}

@ARTICLE{Rose_2024,
       author = {{Rose}, Jonah C. and {Torrey}, Paul and {Villaescusa-Navarro}, Francisco and {Vogelsberger}, Mark and {O'Neil}, Stephanie and {Medvedev}, Mikhail V. and {Low}, Ryan and {Adhikari}, Rakshak and {Angl{\'e}s-Alc{\'a}zar}, Daniel},
        title = "{Inferring warm dark matter masses with deep learning}",
      journal = {\mnras},
         year = 2024,
        month = jan,
       volume = {527},
       number = {1},
        pages = {739-755},
          doi = {10.1093/mnras/stad3260},
archivePrefix = {arXiv},
       eprint = {2304.14432},
 primaryClass = {astro-ph.CO},
       adsurl = {https://ui.adsabs.harvard.edu/abs/2024MNRAS.527..739R}
}

@ARTICLE{Bode_2001,
       author = {{Bode}, Paul and {Ostriker}, Jeremiah P. and {Turok}, Neil},
        title = "{Halo Formation in Warm Dark Matter Models}",
      journal = {\apj},
         year = 2001,
        month = jul,
       volume = {556},
       number = {1},
        pages = {93-107},
          doi = {10.1086/321541},
archivePrefix = {arXiv},
       eprint = {astro-ph/0010389},
 primaryClass = {astro-ph},
       adsurl = {https://ui.adsabs.harvard.edu/abs/2001ApJ...556...93B}
}

@ARTICLE{Lin_2024,
       author = {{Lin}, Shurui and {Villaescusa-Navarro}, Francisco and {Rose}, Jonah and {Torrey}, Paul and {Farahi}, Arya and {Kollmann}, Kassidy E. and {Garcia}, Alex M. and {Roy}, Sandip and {Vogelsberger}, Mark and {Kallivayalil}, Nitya and {Cai}, Yi-Fu and {Luo}, Wentao},
        title = "{Can We Constrain Warm Dark Matter Masses with Individual Galaxies?}",
      journal = {\apj},
         year = 2024,
        month = aug,
       volume = {970},
       number = {2},
          eid = {170},
        pages = {170},
          doi = {10.3847/1538-4357/ad54b6},
archivePrefix = {arXiv},
       eprint = {2401.17940},
 primaryClass = {astro-ph.CO},
       adsurl = {https://ui.adsabs.harvard.edu/abs/2024ApJ...970..170L}
}

@ARTICLE{Costanza_2025,
       author = {{Costanza}, Bel{\'e}n and {Wang}, Bonny Y. and {Villaescusa-Navarro}, Francisco and {Garcia}, Alex M. and {Rose}, Jonah C. and {Vogelsberger}, Mark and {Torrey}, Paul and {Farahi}, Arya and {Shen}, Xuejian and {Leisher}, Ilem},
        title = "{On the Sensitivity of Different Galaxy Properties to Warm Dark Matter}",
      journal = {\apj},
         year = 2025,
        month = nov,
       volume = {994},
       number = {1},
          eid = {62},
        pages = {62},
          doi = {10.3847/1538-4357/ae0e6c},
archivePrefix = {arXiv},
       eprint = {2510.05037},
 primaryClass = {astro-ph.CO},
       adsurl = {https://ui.adsabs.harvard.edu/abs/2025ApJ...994...62C}
}

@ARTICLE{Silvestrini_2026,
       author = {{Silvestrini}, M. and {Tortora}, C. and {Busillo}, V. and {Brooks}, Alyson M. and {Farahi}, A. and {Garcia}, A.~M. and {Kallivayalil}, N. and {Napolitano}, N.~R. and {Rose}, J.~C. and {Torrey}, P. and {Villaescusa-Navarro}, F. and {Vogelsberger}, M.},
        title = "{CASCO: Cosmological and AStrophysical parameters from Cosmological simulations and Observations: IV. Testing warm dark matter cosmologies with galaxy scaling relations: A joint simulation─observation study using DREAMS simulations}",
      journal = {\aap},
         year = 2026,
        month = feb,
       volume = {706},
          eid = {A382},
        pages = {A382},
          doi = {10.1051/0004-6361/202556698},
archivePrefix = {arXiv},
       eprint = {2601.07543},
 primaryClass = {astro-ph.GA},
       adsurl = {https://ui.adsabs.harvard.edu/abs/2026A&A...706A.382S}
}

@ARTICLE{Cyr-Racine_2016,
       author = {{Cyr-Racine}, Francis-Yan and {Sigurdson}, Kris and {Zavala}, Jes{\'u}s and {Bringmann}, Torsten and {Vogelsberger}, Mark and {Pfrommer}, Christoph},
        title = "{ETHOS{\textemdash}an effective theory of structure formation: From dark particle physics to the matter distribution of the Universe}",
      journal = {\prd},
         year = 2016,
        month = jun,
       volume = {93},
       number = {12},
          eid = {123527},
        pages = {123527},
          doi = {10.1103/PhysRevD.93.123527},
archivePrefix = {arXiv},
       eprint = {1512.05344},
 primaryClass = {astro-ph.CO},
       adsurl = {https://ui.adsabs.harvard.edu/abs/2016PhRvD..93l3527C}
}

@ARTICLE{Spergel_2000,
       author = {{Spergel}, David N. and {Steinhardt}, Paul J.},
        title = "{Observational Evidence for Self-Interacting Cold Dark Matter}",
      journal = {\prl},
         year = 2000,
        month = apr,
       volume = {84},
       number = {17},
        pages = {3760-3763},
          doi = {10.1103/PhysRevLett.84.3760},
archivePrefix = {arXiv},
       eprint = {astro-ph/9909386},
 primaryClass = {astro-ph},
       adsurl = {https://ui.adsabs.harvard.edu/abs/2000PhRvL..84.3760S}
}

@ARTICLE{Scipy_2020,
  author  = {Virtanen, Pauli and Gommers, Ralf and Oliphant, Travis E. and
            Haberland, Matt and Reddy, Tyler and Cournapeau, David and
            Burovski, Evgeni and Peterson, Pearu and Weckesser, Warren and
            Bright, Jonathan and {van der Walt}, St{\'e}fan J. and
            Brett, Matthew and Wilson, Joshua and Millman, K. Jarrod and
            Mayorov, Nikolay and Nelson, Andrew R. J. and Jones, Eric and
            Kern, Robert and Larson, Eric and Carey, C J and
            Polat, {\.I}lhan and Feng, Yu and Moore, Eric W. and
            {VanderPlas}, Jake and Laxalde, Denis and Perktold, Josef and
            Cimrman, Robert and Henriksen, Ian and Quintero, E. A. and
            Harris, Charles R. and Archibald, Anne M. and
            Ribeiro, Ant{\^o}nio H. and Pedregosa, Fabian and
            {van Mulbregt}, Paul and {SciPy 1.0 Contributors}},
  title   = {{{SciPy} 1.0: Fundamental Algorithms for Scientific
            Computing in Python}},
  journal = {Nature Methods},
  year    = {2020},
  volume  = {17},
  pages   = {261--272},
  adsurl  = {https://rdcu.be/b08Wh},
  doi     = {10.1038/s41592-019-0686-2},
}

@ARTICLE{Garcia_2026b,
       author = {{Garcia}, Alex M. and {Torrey}, Paul and {Bhagwat}, Aniket and {Shen}, Xuejian and {Vogelsberger}, Mark and {McClymont}, William and {Nagarajan-Swenson}, Jaya and {Ridolfo}, Sophia G. and {Zhu}, Peixin and {Zimmerman}, Dhruv T. and {Zier}, Oliver and {Biddle}, Sarah and {Sarkar}, Arnab and {Chakraborty}, Priyanka and {Wright}, Ruby J. and {Grasha}, Kathryn and {Costa}, Tiago and {Keating}, Laura and {Kannan}, Rahul and {Smith}, Aaron and {Garaldi}, Enrico and {Puchwein}, Ewald and {Ciardi}, Benedetta and {Hernquist}, Lars and {Kewley}, Lisa J.},
        title = "{Metallicity Gradients in Modern Cosmological Simulations. II. The Role of Bursty versus Smooth Feedback at High Redshift}",
      journal = {\apj},
         year = 2026,
        month = apr,
       volume = {1001},
       number = {2},
          eid = {188},
        pages = {188},
          doi = {10.3847/1538-4357/ae561e},
archivePrefix = {arXiv},
       eprint = {2510.26877},
 primaryClass = {astro-ph.GA},
       adsurl = {https://ui.adsabs.harvard.edu/abs/2026ApJ..1001..188G}
}

@ARTICLE{Garcia_2023,
       author = {{Garcia}, Alex M. and {Torrey}, Paul and {Hemler}, Z.~S. and {Hernquist}, Lars and {Kewley}, Lisa J. and {Nelson}, Erica J. and {Grasha}, Kathryn and {Zovaro}, Henry R.~M. and {Chen}, Qian-Hui},
        title = "{Gas-phase metallicity break radii of star-forming galaxies in IllustrisTNG}",
      journal = {\mnras},
         year = 2023,
        month = mar,
       volume = {519},
       number = {3},
        pages = {4716-4734},
          doi = {10.1093/mnras/stac3749},
archivePrefix = {arXiv},
       eprint = {2212.03326},
 primaryClass = {astro-ph.GA},
       adsurl = {https://ui.adsabs.harvard.edu/abs/2023MNRAS.519.4716G}
}

@ARTICLE{Torrey_2018,
       author = {{Torrey}, Paul and {Vogelsberger}, Mark and {Hernquist}, Lars and {McKinnon}, Ryan and {Marinacci}, Federico and {Simcoe}, Robert A. and {Springel}, Volker and {Pillepich}, Annalisa and {Naiman}, Jill and {Pakmor}, R{\"u}diger and {Weinberger}, Rainer and {Nelson}, Dylan and {Genel}, Shy},
        title = "{Similar star formation rate and metallicity variability time-scales drive the fundamental metallicity relation}",
      journal = {\mnras},
         year = 2018,
        month = jun,
       volume = {477},
       number = {1},
        pages = {L16-L20},
          doi = {10.1093/mnrasl/sly031},
archivePrefix = {arXiv},
       eprint = {1711.11039},
 primaryClass = {astro-ph.GA},
       adsurl = {https://ui.adsabs.harvard.edu/abs/2018MNRAS.477L..16T}
}

@ARTICLE{Garcia_2024_stellar_metallicities,
       author = {{Garcia}, Alex M. and {Torrey}, Paul and {Grasha}, Kathryn and {Hernquist}, Lars and {Ellison}, Sara and {Zovaro}, Henry R.~M. and {Hemler}, Z.~S. and {Nelson}, Erica J. and {Kewley}, Lisa J.},
        title = "{Interplay of stellar and gas-phase metallicities: unveiling insights for stellar feedback modelling with Illustris, IllustrisTNG, and EAGLE}",
      journal = {\mnras},
         year = 2024,
        month = apr,
       volume = {529},
       number = {4},
        pages = {3342-3359},
          doi = {10.1093/mnras/stae737},
archivePrefix = {arXiv},
       eprint = {2401.12310},
 primaryClass = {astro-ph.GA},
       adsurl = {https://ui.adsabs.harvard.edu/abs/2024MNRAS.529.3342G}
}

@ARTICLE{Garcia_2025_gradientsI,
       author = {{Garcia}, Alex M. and {Torrey}, Paul and {Bhagwat}, Aniket and {Wright}, Ruby J. and {Chen}, Qian-Hui and {Grasha}, Kathryn and {Ridolfo}, Sophia and {Hemler}, Z.~S. and {Sarkar}, Arnab and {Chakraborty}, Priyanka and {Nelson}, Erica J. and {Sanders}, Ryan L. and {Costa}, Tiago and {Vogelsberger}, Mark and {Kewley}, Lisa J. and {Ellison}, Sara L. and {Hernquist}, Lars},
        title = "{Metallicity Gradients in Modern Cosmological Simulations. I. Tension between Smooth Stellar Feedback Models and Observations}",
      journal = {\apj},
         year = 2025,
        month = aug,
       volume = {989},
       number = {2},
          eid = {147},
        pages = {147},
          doi = {10.3847/1538-4357/adea51},
archivePrefix = {arXiv},
       eprint = {2503.03804},
 primaryClass = {astro-ph.GA},
       adsurl = {https://ui.adsabs.harvard.edu/abs/2025ApJ...989..147G}
}

@ARTICLE{Kewley_2026,
       author = {{Kewley}, Lisa J. and {Grasha}, Kathryn and {Garcia}, Alex and {Torrey}, Paul and {Rich}, Jeff and {Hemler}, Z.~S. and {Chen}, Qian-Hui and {Zhu}, Peixin and {Seibert}, Mark and {Hernquist}, Lars and {Madore}, Barry},
        title = "{The assembly history of NGC 1365 through chemical archaeology}",
      journal = {Nature Astronomy},
         year = 2026,
        month = jun,
       volume = {10},
        pages = {892-900},
          doi = {10.1038/s41550-026-02808-7},
       adsurl = {https://ui.adsabs.harvard.edu/abs/2026NatAs..10..892K}
}

@ARTICLE{Nadler_2025_Cozmic_I,
       author = {{Nadler}, Ethan O. and {An}, Rui and {Gluscevic}, Vera and {Benson}, Andrew and {Du}, Xiaolong},
        title = "{COZMIC. I. Cosmological Zoom-in Simulations with Initial Conditions Beyond Cold Dark Matter}",
      journal = {\apj},
         year = 2025,
        month = jun,
       volume = {986},
       number = {2},
          eid = {127},
        pages = {127},
          doi = {10.3847/1538-4357/adceef},
archivePrefix = {arXiv},
       eprint = {2410.03635},
 primaryClass = {astro-ph.CO},
       adsurl = {https://ui.adsabs.harvard.edu/abs/2025ApJ...986..127N}
}

@ARTICLE{Nadler_2025_Cozmic_III,
       author = {{Nadler}, Ethan O. and {An}, Rui and {Yang}, Daneng and {Yu}, Hai-Bo and {Benson}, Andrew and {Gluscevic}, Vera},
        title = "{COZMIC. III. Cosmological Zoom-in Simulations of Self-interacting Dark Matter with Suppressed Initial Conditions}",
      journal = {\apj},
         year = 2025,
        month = jun,
       volume = {986},
       number = {2},
          eid = {129},
        pages = {129},
          doi = {10.3847/1538-4357/adce82},
archivePrefix = {arXiv},
       eprint = {2412.13065},
 primaryClass = {astro-ph.CO},
       adsurl = {https://ui.adsabs.harvard.edu/abs/2025ApJ...986..129N}
}

@ARTICLE{An_2025_Cozmic_II,
       author = {{An}, Rui and {Nadler}, Ethan O. and {Benson}, Andrew and {Gluscevic}, Vera},
        title = "{COZMIC. II. Cosmological Zoom-in Simulations with Fractional non-CDM Initial Conditions}",
      journal = {\apj},
         year = 2025,
        month = jun,
       volume = {986},
       number = {2},
          eid = {128},
        pages = {128},
          doi = {10.3847/1538-4357/adce83},
archivePrefix = {arXiv},
       eprint = {2411.03431},
 primaryClass = {astro-ph.CO},
       adsurl = {https://ui.adsabs.harvard.edu/abs/2025ApJ...986..128A}
}

@ARTICLE{Ou_2026,
       author = {{Ou}, Xiaowei and {Necib}, Lina and {Cuesta-Lazaro}, Carolina and {Torrey}, Paul and {Ahvazi}, Niusha and {Brooks}, Alyson M. and {Feng}, Berthy T. and {Garcia}, Alex M. and {Li}, Jiaxuan and {Rose}, Jonah C. and {Shen}, Xuejian and {Vogelsberger}, Mark},
        title = "{From starlight to dark matter: a stochastic interpolation approach to map dark matter from stellar density}",
      journal = {arXiv e-prints},
         year = 2026,
        month = sep,
          eid = {arXiv:2609.27028},
        pages = {arXiv:2609.27028},
          doi = {10.48550/arXiv.2609.27028},
archivePrefix = {arXiv},
       eprint = {2609.27028},
 primaryClass = {astro-ph.GA},
       adsurl = {https://ui.adsabs.harvard.edu/abs/2026arXiv260927028O}
}

@ARTICLE{Ludlow_2019,
       author = {{Ludlow}, Aaron D. and {Schaye}, Joop and {Schaller}, Matthieu and {Richings}, Jack},
        title = "{Energy equipartition between stellar and dark matter particles in cosmological simulations results in spurious growth of galaxy sizes}",
      journal = {\mnras},
         year = 2019,
        month = sep,
       volume = {488},
       number = {1},
        pages = {L123-L128},
          doi = {10.1093/mnrasl/slz110},
archivePrefix = {arXiv},
       eprint = {1903.10110},
 primaryClass = {astro-ph.GA},
       adsurl = {https://ui.adsabs.harvard.edu/abs/2019MNRAS.488L.123L}
}

@ARTICLE{Sharda_2026,
       author = {{Sharda}, Piyush and {Schaye}, Joop and {McGibbon}, Robert J. and {Ben{\'\i}tez-Llambay}, Alejandro and {Chaikin}, Evgenii and {Frenk}, Carlos S. and {Hodge}, Jacqueline and {Hu{\v{s}}ko}, Filip and {Ploeckinger}, Sylvia and {Richings}, Alexander J. and {Schaller}, Matthieu},
        title = "{The evolution of the galaxy gas-phase mass-metallicity relation from $z=15$ to $z=0$ in the COLIBRE cosmological simulations}",
      journal = {arXiv e-prints},
         year = 2026,
        month = jun,
          eid = {arXiv:2606.25995},
        pages = {arXiv:2606.25995},
          doi = {10.48550/arXiv.2606.25995},
archivePrefix = {arXiv},
       eprint = {2606.25995},
 primaryClass = {astro-ph.GA},
       adsurl = {https://ui.adsabs.harvard.edu/abs/2026arXiv260625995S}
}

@ARTICLE{Torrey_2019,
       author = {{Torrey}, Paul and {Vogelsberger}, Mark and {Marinacci}, Federico and {Pakmor}, R{\"u}diger and {Springel}, Volker and {Nelson}, Dylan and {Naiman}, Jill and {Pillepich}, Annalisa and {Genel}, Shy and {Weinberger}, Rainer and {Hernquist}, Lars},
        title = "{The evolution of the mass-metallicity relation and its scatter in IllustrisTNG}",
      journal = {\mnras},
         year = 2019,
        month = apr,
       volume = {484},
       number = {4},
        pages = {5587-5607},
          doi = {10.1093/mnras/stz243},
archivePrefix = {arXiv},
       eprint = {1711.05261},
 primaryClass = {astro-ph.GA},
       adsurl = {https://ui.adsabs.harvard.edu/abs/2019MNRAS.484.5587T}
}

@ARTICLE{Genel_2014,
       author = {{Genel}, Shy and {Vogelsberger}, Mark and {Springel}, Volker and {Sijacki}, Debora and {Nelson}, Dylan and {Snyder}, Greg and {Rodriguez-Gomez}, Vicente and {Torrey}, Paul and {Hernquist}, Lars},
        title = "{Introducing the Illustris project: the evolution of galaxy populations across cosmic time}",
      journal = {\mnras},
         year = 2014,
        month = nov,
       volume = {445},
       number = {1},
        pages = {175-200},
          doi = {10.1093/mnras/stu1654},
archivePrefix = {arXiv},
       eprint = {1405.3749},
 primaryClass = {astro-ph.CO},
       adsurl = {https://ui.adsabs.harvard.edu/abs/2014MNRAS.445..175G}
}

@ARTICLE{Pakmor_2023,
       author = {{Pakmor}, R{\"u}diger and {Springel}, Volker and {Coles}, Jonathan P. and {Guillet}, Thomas and {Pfrommer}, Christoph and {Bose}, Sownak and {Barrera}, Monica and {Delgado}, Ana Maria and {Ferlito}, Fulvio and {Frenk}, Carlos and {Hadzhiyska}, Boryana and {Hern{\'a}ndez-Aguayo}, C{\'e}sar and {Hernquist}, Lars and {Kannan}, Rahul and {White}, Simon D.~M.},
        title = "{The MillenniumTNG Project: the hydrodynamical full physics simulation and a first look at its galaxy clusters}",
      journal = {\mnras},
         year = 2023,
        month = sep,
       volume = {524},
       number = {2},
        pages = {2539-2555},
          doi = {10.1093/mnras/stac3620},
archivePrefix = {arXiv},
       eprint = {2210.10060},
 primaryClass = {astro-ph.CO},
       adsurl = {https://ui.adsabs.harvard.edu/abs/2023MNRAS.524.2539P}
}

@ARTICLE{Zier_2026,
       author = {{Zier}, Oliver and {Smith}, Aaron and {Shen}, Xuejian and {Liu}, Rongrong and {Kannan}, Rahul and {Koehler}, Sonja M. and {Springel}, Volker and {Pakmor}, R{\"u}diger and {Vogelsberger}, Mark and {Bulichi}, Teodora-Elena and {Hernquist}, Lars},
        title = "{Introducing the LUMINA project: large-volume radiation-hydrodynamic simulations of the epochs of hydrogen and helium reionization}",
      journal = {\mnras},
         year = 2026,
        month = nov,
       volume = {552},
       number = {4},
          eid = {stag1469},
        pages = {stag1469},
          doi = {10.1093/mnras/stag1469},
archivePrefix = {arXiv},
       eprint = {2605.15310},
 primaryClass = {astro-ph.CO},
       adsurl = {https://ui.adsabs.harvard.edu/abs/2026MNRAS.552g1469Z}
}

@ARTICLE{Haussman_2026,
       author = {{Hau{\ss}mann}, Manuel and {Winterhalder}, Ramon and {Ubiali}, Maria},
        title = "{Uncertainty in Physics and AI: Taxonomy, Quantification, and Validation}",
      journal = {arXiv e-prints},
         year = 2026,
        month = may,
          eid = {arXiv:2605.10378},
        pages = {arXiv:2605.10378},
          doi = {10.48550/arXiv.2605.10378},
archivePrefix = {arXiv},
       eprint = {2605.10378},
 primaryClass = {stat.ML},
       adsurl = {https://ui.adsabs.harvard.edu/abs/2026arXiv260510378H}
}

@ARTICLE{Chabrier_2003,
       author = {{Chabrier}, Gilles},
        title = "{Galactic Stellar and Substellar Initial Mass Function}",
      journal = {\pasp},
         year = 2003,
        month = jul,
       volume = {115},
       number = {809},
        pages = {763-795},
          doi = {10.1086/376392},
archivePrefix = {arXiv},
       eprint = {astro-ph/0304382},
 primaryClass = {astro-ph},
       adsurl = {https://ui.adsabs.harvard.edu/abs/2003PASP..115..763C}
}

@ARTICLE{Planck_2014,
       author = {{Planck Collaboration} and {Ade}, P.~A.~R. and {Aghanim}, N. and {Armitage-Caplan}, C. and {Arnaud}, M. and {Ashdown}, M. and {Atrio-Barandela}, F. and {Aumont}, J. and {Baccigalupi}, C. and {Banday}, A.~J. and {Barreiro}, R.~B. and {Bartlett}, J.~G. and {Battaner}, E. and {Benabed}, K. and {Beno{\^\i}t}, A. and {Benoit-L{\'e}vy}, A. and {Bernard}, J. -P. and {Bersanelli}, M. and {Bielewicz}, P. and {Bobin}, J. and {Bock}, J.~J. and {Bonaldi}, A. and {Bond}, J.~R. and {Borrill}, J. and {Bouchet}, F.~R. and {Bridges}, M. and {Bucher}, M. and {Burigana}, C. and {Butler}, R.~C. and {Calabrese}, E. and {Cappellini}, B. and {Cardoso}, J. -F. and {Catalano}, A. and {Challinor}, A. and {Chamballu}, A. and {Chary}, R. -R. and {Chen}, X. and {Chiang}, H.~C. and {Chiang}, L. -Y. and {Christensen}, P.~R. and {Church}, S. and {Clements}, D.~L. and {Colombi}, S. and {Colombo}, L.~P.~L. and {Couchot}, F. and {Coulais}, A. and {Crill}, B.~P. and {Curto}, A. and {Cuttaia}, F. and {Danese}, L. and {Davies}, R.~D. and {Davis}, R.~J. and {de Bernardis}, P. and {de Rosa}, A. and {de Zotti}, G. and {Delabrouille}, J. and {Delouis}, J. -M. and {D{\'e}sert}, F. -X. and {Dickinson}, C. and {Diego}, J.~M. and {Dolag}, K. and {Dole}, H. and {Donzelli}, S. and {Dor{\'e}}, O. and {Douspis}, M. and {Dunkley}, J. and {Dupac}, X. and {Efstathiou}, G. and {Elsner}, F. and {En{\ss}lin}, T.~A. and {Eriksen}, H.~K. and {Finelli}, F. and {Forni}, O. and {Frailis}, M. and {Fraisse}, A.~A. and {Franceschi}, E. and {Gaier}, T.~C. and {Galeotta}, S. and {Galli}, S. and {Ganga}, K. and {Giard}, M. and {Giardino}, G. and {Giraud-H{\'e}raud}, Y. and {Gjerl{\o}w}, E. and {Gonz{\'a}lez-Nuevo}, J. and {G{\'o}rski}, K.~M. and {Gratton}, S. and {Gregorio}, A. and {Gruppuso}, A. and {Gudmundsson}, J.~E. and {Haissinski}, J. and {Hamann}, J. and {Hansen}, F.~K. and {Hanson}, D. and {Harrison}, D. and {Henrot-Versill{\'e}}, S. and {Hern{\'a}ndez-Monteagudo}, C. and {Herranz}, D. and {Hildebrandt}, S.~R. and {Hivon}, E. and {Hobson}, M. and {Holmes}, W.~A. and {Hornstrup}, A. and {Hou}, Z. and {Hovest}, W. and {Huffenberger}, K.~M. and {Jaffe}, A.~H. and {Jaffe}, T.~R. and {Jewell}, J. and {Jones}, W.~C. and {Juvela}, M. and {Keih{\"a}nen}, E. and {Keskitalo}, R. and {Kisner}, T.~S. and {Kneissl}, R. and {Knoche}, J. and {Knox}, L. and {Kunz}, M. and {Kurki-Suonio}, H. and {Lagache}, G. and {L{\"a}hteenm{\"a}ki}, A. and {Lamarre}, J. -M. and {Lasenby}, A. and {Lattanzi}, M. and {Laureijs}, R.~J. and {Lawrence}, C.~R. and {Leach}, S. and {Leahy}, J.~P. and {Leonardi}, R. and {Le{\'o}n-Tavares}, J. and {Lesgourgues}, J. and {Lewis}, A. and {Liguori}, M. and {Lilje}, P.~B. and {Linden-V{\o}rnle}, M. and {L{\'o}pez-Caniego}, M. and {Lubin}, P.~M. and {Mac{\'\i}as-P{\'e}rez}, J.~F. and {Maffei}, B. and {Maino}, D. and {Mandolesi}, N. and {Maris}, M. and {Marshall}, D.~J. and {Martin}, P.~G. and {Mart{\'\i}nez-Gonz{\'a}lez}, E. and {Masi}, S. and {Massardi}, M. and {Matarrese}, S. and {Matthai}, F. and {Mazzotta}, P. and {Meinhold}, P.~R. and {Melchiorri}, A. and {Melin}, J. -B. and {Mendes}, L. and {Menegoni}, E. and {Mennella}, A. and {Migliaccio}, M. and {Millea}, M. and {Mitra}, S. and {Miville-Desch{\^e}nes}, M. -A. and {Moneti}, A. and {Montier}, L. and {Morgante}, G. and {Mortlock}, D. and {Moss}, A. and {Munshi}, D. and {Murphy}, J.~A. and {Naselsky}, P. and {Nati}, F. and {Natoli}, P. and {Netterfield}, C.~B. and {N{\o}rgaard-Nielsen}, H.~U. and {Noviello}, F. and {Novikov}, D. and {Novikov}, I. and {O'Dwyer}, I.~J. and {Osborne}, S. and {Oxborrow}, C.~A. and {Paci}, F. and {Pagano}, L. and {Pajot}, F. and {Paladini}, R. and {Paoletti}, D. and {Partridge}, B. and {Pasian}, F. and {Patanchon}, G. and {Pearson}, D. and {Pearson}, T.~J. and {Peiris}, H.~V. and {Perdereau}, O. and {Perotto}, L. and {Perrotta}, F. and {Pettorino}, V. and {Piacentini}, F. and {Piat}, M. and {Pierpaoli}, E. and {Pietrobon}, D. and {Plaszczynski}, S. and {Platania}, P. and {Pointecouteau}, E.},
        title = "{Planck 2013 results. XVI. Cosmological parameters}",
      journal = {\aap},
         year = 2014,
        month = nov,
       volume = {571},
          eid = {A16},
        pages = {A16},
          doi = {10.1051/0004-6361/201321591},
archivePrefix = {arXiv},
       eprint = {1303.5076},
 primaryClass = {astro-ph.CO},
       adsurl = {https://ui.adsabs.harvard.edu/abs/2014A&A...571A..16P}
}

@ARTICLE{Neistein_2012,
       author = {{Neistein}, Eyal and {Khochfar}, Sadegh and {Dalla Vecchia}, Claudio and {Schaye}, Joop},
        title = "{Hydrodynamical simulations and semi-analytic models of galaxy formation: two sides of the same coin}",
      journal = {\mnras},
         year = 2012,
        month = apr,
       volume = {421},
       number = {4},
        pages = {3579-3593},
          doi = {10.1111/j.1365-2966.2012.20584.x},
archivePrefix = {arXiv},
       eprint = {1109.4635},
 primaryClass = {astro-ph.CO},
       adsurl = {https://scixplorer.org/abs/2012MNRAS.421.3579N}
}

@ARTICLE{Mitchell_2022,
       author = {{Mitchell}, Peter D. and {Schaye}, Joop},
        title = "{How gas flows shape the stellar-halo mass relation in the EAGLE simulation}",
      journal = {\mnras},
         year = 2022,
        month = apr,
       volume = {511},
       number = {2},
        pages = {2948-2967},
          doi = {10.1093/mnras/stab3339},
archivePrefix = {arXiv},
       eprint = {2103.10966},
 primaryClass = {astro-ph.GA},
       adsurl = {https://scixplorer.org/abs/2022MNRAS.511.2948M}
}

@ARTICLE{Dave_2011,
       author = {{Dav{\'e}}, Romeel and {Finlator}, Kristian and {Oppenheimer}, Benjamin D.},
        title = "{Galaxy evolution in cosmological simulations with outflows - II. Metallicities and gas fractions}",
      journal = {\mnras},
         year = 2011,
        month = sep,
       volume = {416},
       number = {2},
        pages = {1354-1376},
          doi = {10.1111/j.1365-2966.2011.19132.x},
archivePrefix = {arXiv},
       eprint = {1104.3156},
 primaryClass = {astro-ph.CO},
       adsurl = {https://ui.adsabs.harvard.edu/abs/2011MNRAS.416.1354D}
}

@ARTICLE{Lilly_2013,
       author = {{Lilly}, Simon J. and {Carollo}, C. Marcella and {Pipino}, Antonio and {Renzini}, Alvio and {Peng}, Yingjie},
        title = "{Gas Regulation of Galaxies: The Evolution of the Cosmic Specific Star Formation Rate, the Metallicity-Mass-Star-formation Rate Relation, and the Stellar Content of Halos}",
      journal = {\apj},
         year = 2013,
        month = aug,
       volume = {772},
       number = {2},
          eid = {119},
        pages = {119},
          doi = {10.1088/0004-637X/772/2/119},
archivePrefix = {arXiv},
       eprint = {1303.5059},
 primaryClass = {astro-ph.CO},
       adsurl = {https://ui.adsabs.harvard.edu/abs/2013ApJ...772..119L}
}

@ARTICLE{DeRossi_2015,
       author = {{De Rossi}, M.~E. and {Theuns}, T. and {Font}, A.~S. and {McCarthy}, I.~G.},
        title = "{The evolution of galaxy metallicity scaling relations in cosmological hydrodynamical simulations}",
      journal = {\mnras},
         year = 2015,
        month = sep,
       volume = {452},
       number = {1},
        pages = {486-501},
          doi = {10.1093/mnras/stv1287},
archivePrefix = {arXiv},
       eprint = {1506.02772},
 primaryClass = {astro-ph.GA},
       adsurl = {https://ui.adsabs.harvard.edu/abs/2015MNRAS.452..486D}
}

@ARTICLE{Garcia_2025_FMR2,
       author = {{Garcia}, Alex M. and {Torrey}, Paul and {Ellison}, Sara L. and {Grasha}, Kathryn and {Chen}, Qian-Hui and {Hemler}, Z.~S. and {Zimmerman}, Dhruv T. and {Wright}, Ruby J. and {Zovaro}, Henry R.~M. and {Nelson}, Erica J. and et al.},
        title = "{Does the fundamental metallicity relation evolve with redshift? - II. The evolution in normalization of the mass-metallicity relation}",
      journal = {\mnras},
         year = 2025,
        month = jan,
       volume = {536},
       number = {1},
        pages = {119-144},
          doi = {10.1093/mnras/stae2587},
archivePrefix = {arXiv},
       eprint = {2407.06254},
 primaryClass = {astro-ph.GA},
       adsurl = {https://scixplorer.org/abs/2025MNRAS.536..119G}
}

@ARTICLE{Finlator_2008,
       author = {{Finlator}, Kristian and {Dav{\'e}}, Romeel},
        title = "{The origin of the galaxy mass-metallicity relation and implications for galactic outflows}",
      journal = {\mnras},
         year = 2008,
        month = apr,
       volume = {385},
       number = {4},
        pages = {2181-2204},
          doi = {10.1111/j.1365-2966.2008.12991.x},
archivePrefix = {arXiv},
       eprint = {0704.3100},
 primaryClass = {astro-ph},
       adsurl = {https://scixplorer.org/abs/2008MNRAS.385.2181F}
}

@ARTICLE{Zahid_2014,
       author = {{Zahid}, H. Jabran and {Dima}, Gabriel I. and {Kudritzki}, Rolf-Peter and {Kewley}, Lisa J. and {Geller}, Margaret J. and {Hwang}, Ho Seong and {Silverman}, John D. and {Kashino}, Daichi},
        title = "{The Universal Relation of Galactic Chemical Evolution: The Origin of the Mass-Metallicity Relation}",
      journal = {\apj},
         year = 2014,
        month = aug,
       volume = {791},
       number = {2},
          eid = {130},
        pages = {130},
          doi = {10.1088/0004-637X/791/2/130},
archivePrefix = {arXiv},
       eprint = {1404.7526},
 primaryClass = {astro-ph.GA},
       adsurl = {https://ui.adsabs.harvard.edu/abs/2014ApJ...791..130Z}
}

@ARTICLE{Carnevale_2026,
       author = {{Carnevale}, Laura and {Garcia}, Alex M. and {Torrey}, Paul and {Ellison}, Sara L. and {Jain}, Shweta and {Zhu}, Peixin and {Grasha}, Kathryn and {Sanders}, Ryan L. and {Hernquist}, Lars and {Kewley}, Lisa J. and et al.},
        title = "{The Mass Dependence of the Fundamental Metallicity Relation in Observations and Simulations}",
      journal = {arXiv e-prints},
         year = 2026,
        month = aug,
          eid = {arXiv:2608.24826},
        pages = {arXiv:2608.24826},
          doi = {10.48550/arXiv.2608.24826},
archivePrefix = {arXiv},
       eprint = {2608.24826},
 primaryClass = {astro-ph.GA},
       adsurl = {https://scixplorer.org/abs/2026arXiv260824826C}
}

@ARTICLE{Jain_2026,
       author = {{Jain}, Shweta and {Sanders}, Ryan L. and {Khostovan}, Ali Ahmad and {Jones}, Tucker and {Shapley}, Alice E. and {Reddy}, Naveen A. and {Garcia}, Alex M. and {Torrey}, Paul and {Coil}, Alison},
        title = "{A Uniform Analysis of Gas-phase Metallicity Evolution with 1─3 Gyr Time Sampling over the Past 12 Gyr}",
      journal = {\apj},
         year = 2026,
        month = mar,
       volume = {1000},
       number = {1},
          eid = {109},
        pages = {109},
          doi = {10.3847/1538-4357/ae4590},
archivePrefix = {arXiv},
       eprint = {2508.18369},
 primaryClass = {astro-ph.GA},
       adsurl = {https://scixplorer.org/abs/2026ApJ..1000..109J}
}

@ARTICLE{Khostovan_2026,
       author = {{Khostovan}, Ali Ahmad and {Sanders}, Ryan L. and {Shapley}, Alice E. and {Topping}, Michael W. and {Reddy}, Naveen A. and {Garcia}, Alex M. and {Berg}, Danielle A. and {Clarke}, Leonardo and {Cullen}, Fergus and {Ellis}, Richard S. and et al.},
        title = "{The AURORA Survey: The Mass─Metallicity and Fundamental Metallicity Relations at z {\ensuremath{\sim}} 2.3 Based Purely on Direct T$_{e}$ Metallicities}",
      journal = {\apjl},
         year = 2026,
        month = jun,
       volume = {1003},
       number = {2},
          eid = {L41},
        pages = {L41},
          doi = {10.3847/2041-8213/ae63d2},
archivePrefix = {arXiv},
       eprint = {2512.16989},
 primaryClass = {astro-ph.GA},
       adsurl = {https://scixplorer.org/abs/2026ApJ..1003L..41K}
}

@ARTICLE{Sanchez_Menguiano_2024,
       author = {{S{\'a}nchez-Menguiano}, Laura and {S{\'a}nchez Almeida}, Jorge and {S{\'a}nchez}, Sebasti{\'a}n F. and {Mu{\~n}oz-Tu{\~n}{\'o}n}, Casiana},
        title = "{Stellar mass is not the best predictor of galaxy metallicity. The gravitational potential-metallicity relation {\ensuremath{\Phi}}ZR}",
      journal = {\aap},
         year = 2024,
        month = jan,
       volume = {681},
          eid = {A121},
        pages = {A121},
          doi = {10.1051/0004-6361/202346708},
archivePrefix = {arXiv},
       eprint = {2312.02046},
 primaryClass = {astro-ph.GA},
       adsurl = {https://scixplorer.org/abs/2024A&A...681A.121S}
}

@ARTICLE{Baker_2023_b,
       author = {{Baker}, William M. and {Maiolino}, Roberto and {Belfiore}, Francesco and {Curti}, Mirko and {Bluck}, Asa F.~L. and {Lin}, Lihwai and {Ellison}, Sara L. and {Thorp}, Mallory and {Pan}, Hsi-An},
        title = "{The metallicity's fundamental dependence on both local and global galactic quantities}",
      journal = {\mnras},
         year = 2023,
        month = feb,
       volume = {519},
       number = {1},
        pages = {1149-1170},
          doi = {10.1093/mnras/stac3594},
archivePrefix = {arXiv},
       eprint = {2210.03755},
 primaryClass = {astro-ph.GA},
       adsurl = {https://scixplorer.org/abs/2023MNRAS.519.1149B}
}

@ARTICLE{Koller_2026,
       author = {{Koller}, Maria and {Maiolino}, Roberto and {Baker}, William M.},
        title = "{Both stellar mass and gravitational potential shape the gas-phase metallicity}",
      journal = {\mnras},
         year = 2026,
        month = jan,
       volume = {545},
       number = {1},
          eid = {staf2011},
        pages = {staf2011},
          doi = {10.1093/mnras/staf2011},
archivePrefix = {arXiv},
       eprint = {2509.18961},
 primaryClass = {astro-ph.GA},
       adsurl = {https://scixplorer.org/abs/2026MNRAS.545f2011K}
}

@ARTICLE{Omoruyi_2026,
       author = {{Omoruyi}, Osase and {Terrazas}, Bryan and {Oren}, Yossi and {Gabrielpillai}, Austen and {Pandya}, Viraj and {Somerville}, Rachel S. and {Sternberg}, Amiel and {Hernquist}, Lars},
        title = "{TNG SAM: Bridging Hydrodynamical Complexity and Semianalytic Efficiency to Model Galaxy Formation}",
      journal = {\apj},
         year = 2026,
        month = sep,
       volume = {1008},
       number = {2},
          eid = {164},
        pages = {164},
          doi = {10.3847/1538-4357/ae879e},
archivePrefix = {arXiv},
       eprint = {2606.18352},
 primaryClass = {astro-ph.GA},
       adsurl = {https://scixplorer.org/abs/2026ApJ..1008..164O}
}

@ARTICLE{Stringer_2010,
       author = {{Stringer}, M.~J. and {Brooks}, A.~M. and {Benson}, A.~J. and {Governato}, F.},
        title = "{Analytic and numerical realizations of a disc galaxy}",
      journal = {\mnras},
         year = 2010,
        month = sep,
       volume = {407},
       number = {1},
        pages = {632-644},
          doi = {10.1111/j.1365-2966.2010.16944.x},
archivePrefix = {arXiv},
       eprint = {1001.0594},
 primaryClass = {astro-ph.GA},
       adsurl = {https://scixplorer.org/abs/2010MNRAS.407..632S}
}

@ARTICLE{Perez_2023,
       author = {{Perez}, Lucia A. and {Genel}, Shy and {Villaescusa-Navarro}, Francisco and {Somerville}, Rachel S. and {Gabrielpillai}, Austen and {Angl{\'e}s-Alc{\'a}zar}, Daniel and {Wandelt}, Benjamin D. and {Yung}, L.~Y. Aaron},
        title = "{Constraining Cosmology with Machine Learning and Galaxy Clustering: The CAMELS-SAM Suite}",
      journal = {\apj},
         year = 2023,
        month = sep,
       volume = {954},
       number = {1},
          eid = {11},
        pages = {11},
          doi = {10.3847/1538-4357/accd52},
archivePrefix = {arXiv},
       eprint = {2204.02408},
 primaryClass = {astro-ph.GA},
       adsurl = {https://scixplorer.org/abs/2023ApJ...954...11P}
}
\bibliographystyle{aasjournal}

\end{document}